\pdfoutput=1
\documentclass[10pt]{article}
\usepackage[
    top=0.75in,
    bottom=0.75in,
    left=0.8in,
    right=0.8in
]{geometry}
\usepackage{microtype}
\usepackage[font=small,labelfont=bf,labelsep=period]{caption}
\usepackage{algorithm}
\usepackage{algpseudocode}
\usepackage{amsmath, amssymb}
\usepackage{cite}
\usepackage{float}
\usepackage{booktabs}
\usepackage{multirow}
\usepackage[section]{placeins}
\usepackage{graphicx}
\usepackage{tikz}
\usetikzlibrary{arrows.meta, positioning, calc}
\usepackage[colorlinks=true,linkcolor=blue,citecolor=blue,urlcolor=blue]{hyperref}
\usepackage{dsfont}
\usepackage{enumitem}

\begin{document}

\title{\textbf{Improving Weighted Union-Find Decoding Toward MWPM for Near-Term Surface-Code Quantum Computing}}

\author{Heramb Kumar Karil, Selvagangai C., Foram P. Shingala, Natarajan Venkatachalam \\
\small Quantum Security Research Group (QSRG)\\
\small Society for Electronic Transactions and Security (SETS), Chennai, India\\
\small \texttt{herambkumarkaril@setsindia.net, selvagangi@setsindia.net, foram@setsindia.net, natarajan@setsindia.net}}
\date{7 December 2026}
\maketitle

% ============================================================================
% ABSTRACT
% ============================================================================
\begin{abstract}
\vspace{2mm}
Real-time fault-tolerant quantum error correction (QEC) on planar surface codes motivates decoders combining high accuracy with hardware-amenable operations. Weighted Union-Find (WUF) is an attractive alternative to Minimum-Weight Perfect Matching (MWPM), but suffers a persistent logical error rate (LER) gap under realistic noise. We trace this gap to (i)~\emph{boundary-sink ambiguity} in opposing-boundary bridging clusters and (ii)~\emph{premature halting (``over-locality'')} of hook-fault clusters.

We evaluate two refinements in C++ on Stim rotated surface-code circuits (odd $3 \le d \le 13$; $10^6$ near-threshold, $10^8$ deep sub-threshold shots/point). \textbf{Decoder~1 ($D_1$)} applies multi-root minimum-weight tree peeling only to bridging clusters, improving upon WUF in all regimes. To overcome over-locality, we add growth-time-deficit secondary expansion, exposing a \emph{``bliss point''} dilemma: unconditional growth helps $d \in \{3,5\}$ but over-merges for $d \ge 7$, degrading deep sub-threshold circuit-level logarithmic MWPM-gap closure ($0\% = \text{WUF}$, $100\% = \text{MWPM}$) to $-407.13\%$ at $d=13$. \textbf{Decoder~2 ($D_2$)} resolves this via dual-path selection, choosing the lighter spanning-tree chain across both forests per shot. Without $(d,p)$-retuning, $D_2$ eliminates over-merging and preserves WUF-comparable thresholds ($0.7207\%$ vs.\ $0.7186\%$ circuit-level; $3.5657\%$ vs.\ $3.5724\%$ phenomenological), closing $+14.86\%$ near threshold (up to $+19.78\%$) and $+12.38\%$ deep sub-threshold of the $d=13$ circuit-level gap ($+27.16\%$ phenomenological). Finally, $P_{99.9}$ peeling workloads ($10^7$ shots/point, $d \ge 5$) scale in detector count $N$ as $N^{0.76}, N^{0.63}$ for $D_1$ and $N^{1.06}, N^{1.12}$ for $D_2$'s extended branch (super-linear Mean), with an unoptimized serial multiplier up to $102.9\times$ at $d=13$ motivating tighter growth bounds and FPGA/ASIC synthesis.
\end{abstract}

\vspace{2mm}
\vspace{2mm}

% ============================================================================
% SECTION 1: INTRODUCTION
% ============================================================================
\section{Introduction}
\label{sec:introduction}
\vspace{1mm}
Fault-tolerant quantum computing (FTQC) relies on topological quantum error-correcting codes~\cite{preskill1998reliable, kitaev2003fault, preskill1998lecture}, notably the rotated planar surface code~\cite{dennis2002topological, fowler2012surface, google2023suppressing, google2025below}, to exponentially suppress logical error rates as the code distance $d$ increases below a physical fault-tolerance threshold ($p_{\mathrm{th}}$)~\cite{delfosse2021almost, higgott2023sparse}. Over $r = d$ syndrome extraction rounds in a fault-tolerant memory or lattice-surgery experiment~\cite{horsman2012surface}, syndrome defects must be decoded on a 3D space-time decoding graph $G = (V, E, \{w_e\})$ at the rate of syndrome generation---typically sub-microsecond per round on superconducting processors~\cite{google2023suppressing, google2025below, liyanage2024fpga}---to prevent an exponential backlog of unapplied Pauli frame corrections~\cite{fowler2012surface, das2022lilliput}.

\vspace{1mm}
Minimum-Weight Perfect Matching (MWPM), based on Edmonds' blossom algorithm~\cite{edmonds1965paths} and accelerated in software by Sparse Blossom (PyMatching~2)~\cite{higgott2023sparse}, is the standard graph-decoding accuracy benchmark. However, global alternating-tree searches and dynamic blossom updates complicate deterministic, low-latency FPGA/ASIC realization~\cite{liyanage2024fpga, das2022lilliput, vittal2023astrea}. Union-Find (UF)~\cite{delfosse2021almost} replaces global matching with local cluster growth and spanning-tree peeling in almost-linear $\mathcal{O}(N \alpha(N))$ time~\cite{tarjan1975efficiency}, and its weighted extension, Weighted Union-Find (WUF)~\cite{wu2022interpretation}, has been demonstrated in distributed FPGA architectures such as Helios~\cite{liyanage2024fpga}. Yet baseline WUF suffers a persistent logical error rate (LER) gap relative to MWPM, especially under circuit-level noise where two-qubit gate faults generate space-time hook errors~\cite{wu2022interpretation, higgott2023sparse}. Through empirical analysis on Stim-derived decoding graphs~\cite{gidney2021stim}, we trace this gap to two algorithmic bottlenecks:
\vspace{1mm}
\begin{enumerate}
    \item \textbf{Boundary-Sink Ambiguity in Tree Peeling:} Standard WUF prunes any cluster touching the spatial boundary $\mathcal{B} = \mathcal{B}_A \cup \mathcal{B}_B$ (opposing top/bottom or left/right boundaries; Fig.~\ref{fig:2d_z_decoding_graph}) toward a single arbitrary boundary vertex. Because chains terminating on $\mathcal{B}_A$ versus $\mathcal{B}_B$ lie in opposite logical equivalence classes, root choice is topologically invariant for single-boundary clusters, and only \emph{boundary-bridging clusters} contacting both opposing boundaries ($b_r^A \land b_r^B$) can alter LER on a fixed cluster forest. Arbitrarily selecting the sink of a bridging cluster frequently induces a logical error.
    \vspace{1mm}
    \item \textbf{Over-Locality of Cluster Halting and the ``Bliss Point'' Dilemma:} Baseline WUF freezes a cluster the instant it achieves even defect parity ($p_r = 0$) or touches a boundary, causing multi-detector hook faults to pair into separate, locally self-satisfied clusters before discovering lower-weight partners. Conversely, forcing clusters to continue growing introduces a \emph{``bliss point of growth'' dilemma}: the optimal expansion extent depends on instance- and model-specific factors ($d$, $p$, noise model, and syndrome geometry; Section~\ref{subsec:decoder_d2}), so a fixed secondary growth rule that helps small distances ($d \in \{3, 5\}$) induces destructive percolation at larger distances ($d \ge 7$).
\end{enumerate}
\vspace{1mm}
In this paper, we present a simulation-based study of two hardware-oriented decoding pipelines, \textbf{Decoder~1 ($D_1$)} and \textbf{Decoder~2 ($D_2$)}, evaluated via an event-driven C++ simulator on Stim-generated rotated surface-code memory circuits ($d \in \{3, \dots, 13\}$) under circuit-level and phenomenological depolarizing noise. Accuracy gains are quantified via the \emph{logarithmic MWPM-gap closure} $\eta$ [Eq.~\eqref{eq:rel_improvement}], where $0\%$ matches baseline WUF, $100\%$ matches MWPM, and negative values denote degradation below WUF. Our primary contributions are fourfold:
\begin{itemize}[itemsep=0pt]
    \item \textbf{Multi-Boundary Minimum-Weight Tree Peeling ($D_1$):} Improved Peeling Version~1 (Algorithm~\ref{alg:wuf-peeling-v1}) evaluates all candidate boundary sinks \emph{exclusively} for boundary-bridging clusters ($b_r^A \land b_r^B$), selecting the minimum-weight error chain on each bridging cluster's spanning tree. Across all evaluated $(d,p)$ points, $D_1$ empirically improves upon baseline WUF---despite a $< 1\%$ shift in finite-size crossover threshold (Tables~\ref{tab:circuit_summary} and \ref{tab:phenom_summary})---with sub-linear worst-case ($P_{99.9}$) peeling-workload scaling in total detector count $N$ (Tables~\ref{tab:empirical_runtime_scaling}--\ref{tab:empirical_runtime_scaling_sub_th}).
    \item \textbf{Extended Clustering, All-Cluster Tree Peeling, and Over-Merging:} To overcome over-locality, Extended Clustering (Algorithm~\ref{alg:wuf-extended-clustering}) expands non-maximal baseline clusters using their growth-time deficit $(\tau_{\max} - \tau_r)$ via all-node relay growth, freezing colliding defect clusters and pruning unattached neutral components. To compare distinct cluster forests without single-boundary weight bias, Improved Peeling Version~2 (Algorithm~\ref{alg:wuf-peeling-v2}) finds the minimum-weight error chain on the spanning tree of \emph{every} boundary-touching cluster (though neither peeling variant solves global MWPM over the full graph $G$). Applied unconditionally, however, extended clustering confirms the bliss-point dilemma: it suppresses errors at $d \in \{3, 5\}$ but severely over-merges clusters for $d \ge 7$ (Tables~\ref{tab:circuit_summary}--\ref{tab:circuit_sub_pth_summary}), inflating both logical errors and boundary contacts.
    \item \textbf{Dual-Path Minimum-Weight Selection ($D_2$):} To cure high-distance over-merging without $(d,p)$-specific retuning, $D_2$ (Algorithm~\ref{alg:decoders-d1-d2}) applies Peeling Version~2 to both the baseline and extended forests and selects the lower-weight error chain per shot. Using fixed expansion hyperparameters across both noise models, $D_2$ eliminates high-distance degradation, maintains finite-size threshold estimates comparable to baseline WUF, and achieves $7\text{--}8\times$ the circuit-level $d=13$ gap closure of $D_1$ (and up to $+27.16\%$ mean closure under deep sub-threshold phenomenological noise; Tables~\ref{tab:circuit_summary}--\ref{tab:circuit_sub_pth_summary} and Appendix~\ref{app:phenom_case_study}). We further show that relative gap closure naturally tapers with $d$ as opposing-boundary bridges ($b_r^A \land b_r^B$) become rarer relative to lattice width.
    \item \textbf{Empirical Tail Workload and Optimization Headroom:} Across $M = 10^7$ shots per $(d,p)$ pair, simulated peeling workloads collapse onto an approximately $p$-invariant power law in active volume $N_{\mathrm{active}}$, while $D_2$'s extended branch maintains near-linear $P_{99.9}$ scaling in $N$ (Section~\ref{subsec:empirical_runtime}). Because our proof-of-concept secondary growth expands aggressively, however, extended-branch serial peeling work incurs a large multiplier relative to $D_1$ at $d=13$. These figures represent unoptimized simulation baselines with substantial headroom for tighter growth bounds, alongside prospective parallel peeling and tree rerooting in future FPGA/ASIC implementations (Section~\ref{sec:hardware_discussion}).
\end{itemize}

The remainder of the paper is organized as follows: Section~\ref{sec:background_objectives} reviews surface-code decoding and design objectives; Section~\ref{sec:methodology} presents the algorithms and evaluation metrics; Section~\ref{sec:results} reports circuit-level LER, threshold, and empirical workload scaling results; Section~\ref{sec:hardware_discussion} discusses optimization headroom and hardware architectural implications; Section~\ref{sec:conclusion} concludes; and Appendix~\ref{app:phenom_case_study} provides the phenomenological-noise case study.
\FloatBarrier
% ============================================================================
% SECTION 2: BACKGROUND AND MOTIVATION
% ============================================================================
\section{Background and Motivation}
\label{sec:background_objectives}
\vspace{-1mm}
\subsection{Rotated Planar Surface Codes and Space-Time Decoding Graphs}
\label{subsec:bg_surface_code}
\vspace{-1mm}
A rotated planar surface code of odd code distance $d$ encodes a single logical qubit into $d^2$ physical data qubits using $d^2 - 1$ stabilizer check operators, split equally into $(d^2 - 1)/2$ $Z$-basis plaquette stabilizers and $(d^2 - 1)/2$ $X$-basis stabilizers. Because measurements themselves are faulty, a fault-tolerant memory experiment repeats syndrome extraction over $r = d$ rounds, where each ancilla qubit measures the parity of its incident data qubits per round. A \emph{detector} corresponds to the parity difference (XOR) between consecutive measurements of the same stabilizer ancilla across time, flagging a \emph{syndrome defect} ($v \in \mathcal{D}$) whenever an odd number of incident fault events occurs~\cite{dennis2002topological, fowler2012surface, preskill1998lecture, delfosse2021almost, wang2023dgr}.
\vspace{1mm}

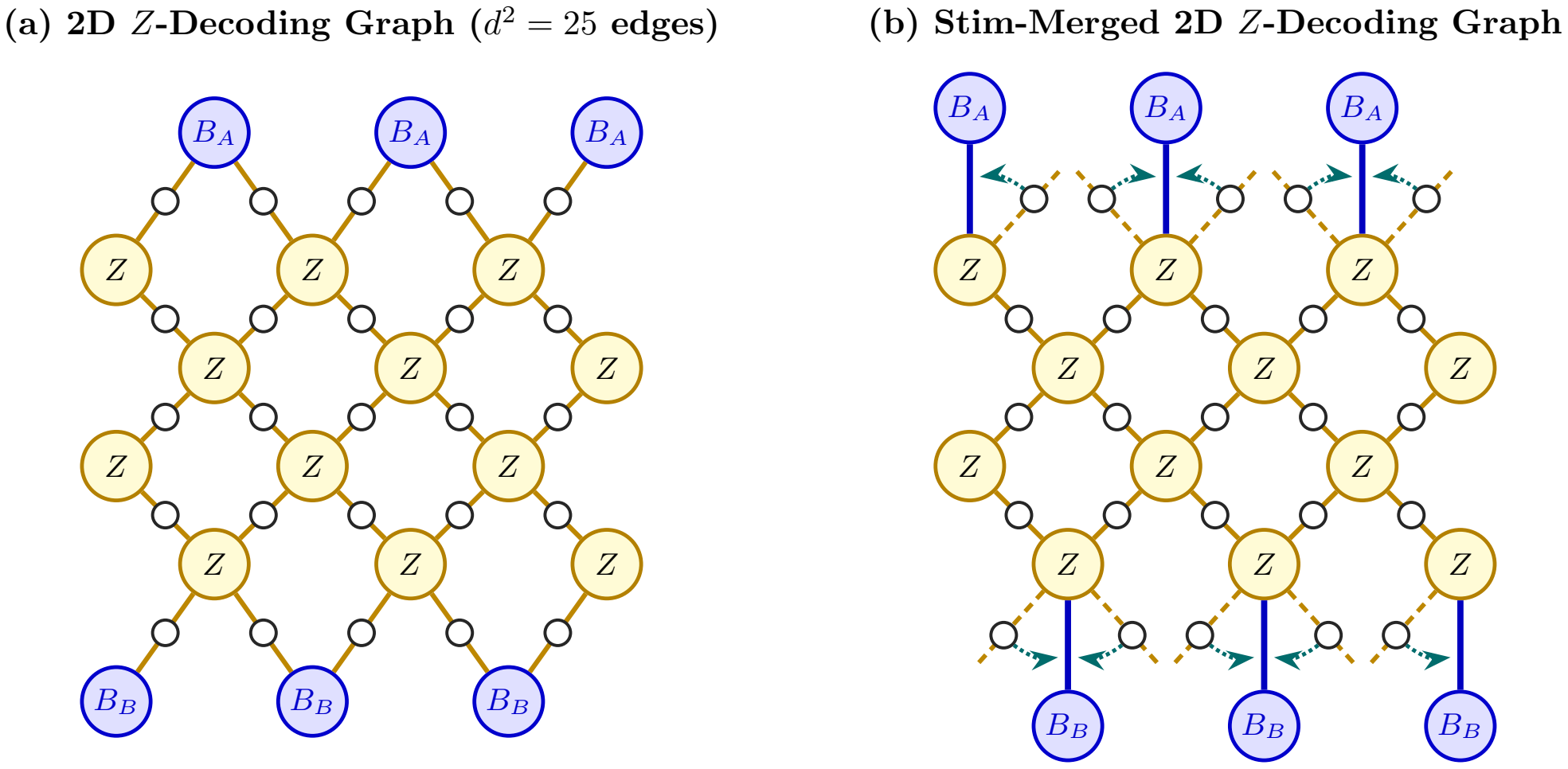
\begin{figure*}[!htb]
\centering
\resizebox{0.75\textwidth}{!}{%
\begin{tikzpicture}[
    znode/.style={circle, draw=amber!85!black, fill=yellow!20, line width=1.1pt, minimum size=7.0mm, inner sep=0pt, font=\bfseries\small},
    bnode/.style={circle, draw=blue!80!black, fill=blue!12, line width=1.1pt, minimum size=7.0mm, inner sep=0pt, font=\bfseries\small, text=blue!80!black},
    dqnode/.style={circle, draw=black!85, solid, fill=white, line width=0.9pt, minimum size=2.6mm, inner sep=0pt},
    zedge/.style={draw=amber!90!black, line width=1.4pt},
    zedge_dash/.style={draw=amber!90!black, line width=1.3pt, densely dashed},
    bedge/.style={draw=blue!75!black, line width=1.8pt},
    marrow/.style={-{Stealth[length=2.8mm, width=2.0mm]}, draw=teal!85!black, line width=1.15pt, densely dotted, bend left=22},
    marrow_r/.style={-{Stealth[length=2.8mm, width=2.0mm]}, draw=teal!85!black, line width=1.15pt, densely dotted, bend right=22}
]
\definecolor{amber}{RGB}{210, 150, 0}

% =========================================================================
% PANEL (a): Unmerged 2D-Z Decoding Graph (d=5, 25 data-qubit edges)
% =========================================================================
\begin{scope}[xshift=-1.5cm]
    \node[font=\bfseries\normalsize] at (2.5, 5.5) {(a) 2D $Z$-Decoding Graph ($d^2 = 25$ edges)};

    % Top Boundary Nodes B_A
    \node[bnode] (BA1) at (1, 4.4) {$B_A$};
    \node[bnode] (BA2) at (3, 4.4) {$B_A$};
    \node[bnode] (BA3) at (5, 4.4) {$B_A$};

    % Z Stabilizer Nodes (12 nodes for d=5)
    \node[znode] (Z03) at (0, 3) {$Z$};
    \node[znode] (Z23) at (2, 3) {$Z$};
    \node[znode] (Z43) at (4, 3) {$Z$};

    \node[znode] (Z12) at (1, 2) {$Z$};
    \node[znode] (Z32) at (3, 2) {$Z$};
    \node[znode] (Z52) at (5, 2) {$Z$};

    \node[znode] (Z01) at (0, 1) {$Z$};
    \node[znode] (Z21) at (2, 1) {$Z$};
    \node[znode] (Z41) at (4, 1) {$Z$};

    \node[znode] (Z10) at (1, 0) {$Z$};
    \node[znode] (Z30) at (3, 0) {$Z$};
    \node[znode] (Z50) at (5, 0) {$Z$};

    % Bottom Boundary Nodes B_B
    \node[bnode] (BB1) at (0, -1.4) {$B_B$};
    \node[bnode] (BB2) at (2, -1.4) {$B_B$};
    \node[bnode] (BB3) at (4, -1.4) {$B_B$};

    % Top Boundary Edges (5 data qubits)
    \draw[zedge] (Z03) -- node[dqnode]{} (BA1);
    \draw[zedge] (Z23) -- node[dqnode]{} (BA1);
    \draw[zedge] (Z23) -- node[dqnode]{} (BA2);
    \draw[zedge] (Z43) -- node[dqnode]{} (BA2);
    \draw[zedge] (Z43) -- node[dqnode]{} (BA3);

    % Interior Edges Row 3 to Row 2 (5 data qubits)
    \draw[zedge] (Z03) -- node[dqnode]{} (Z12);
    \draw[zedge] (Z23) -- node[dqnode]{} (Z12);
    \draw[zedge] (Z23) -- node[dqnode]{} (Z32);
    \draw[zedge] (Z43) -- node[dqnode]{} (Z32);
    \draw[zedge] (Z43) -- node[dqnode]{} (Z52);

    % Interior Edges Row 2 to Row 1 (5 data qubits)
    \draw[zedge] (Z01) -- node[dqnode]{} (Z12);
    \draw[zedge] (Z21) -- node[dqnode]{} (Z12);
    \draw[zedge] (Z21) -- node[dqnode]{} (Z32);
    \draw[zedge] (Z41) -- node[dqnode]{} (Z32);
    \draw[zedge] (Z41) -- node[dqnode]{} (Z52);

    % Interior Edges Row 1 to Row 0 (5 data qubits)
    \draw[zedge] (Z01) -- node[dqnode]{} (Z10);
    \draw[zedge] (Z21) -- node[dqnode]{} (Z10);
    \draw[zedge] (Z21) -- node[dqnode]{} (Z30);
    \draw[zedge] (Z41) -- node[dqnode]{} (Z30);
    \draw[zedge] (Z41) -- node[dqnode]{} (Z50);

    % Bottom Boundary Edges (5 data qubits)
    \draw[zedge] (Z10) -- node[dqnode]{} (BB1);
    \draw[zedge] (Z10) -- node[dqnode]{} (BB2);
    \draw[zedge] (Z30) -- node[dqnode]{} (BB2);
    \draw[zedge] (Z30) -- node[dqnode]{} (BB3);
    \draw[zedge] (Z50) -- node[dqnode]{} (BB3);
\end{scope}

% =========================================================================
% PANEL (b): Stim Merged 2D-Z Decoding Graph (d^2 - d + 1 = 21 edges)
% =========================================================================
\begin{scope}[xshift=7.2cm]
    \node[font=\bfseries\normalsize] at (2.5, 5.5) {(b) Stim-Merged 2D $Z$-Decoding Graph};

    % Top Boundary Nodes B_A (placed higher at y=4.65 for clear merging arrows)
    \node[bnode] (SBA1) at (0, 4.65) {$B_A$};
    \node[bnode] (SBA2) at (2, 4.65) {$B_A$};
    \node[bnode] (SBA3) at (4, 4.65) {$B_A$};

    % Z Stabilizer Nodes
    \node[znode] (SZ03) at (0, 3) {$Z$};
    \node[znode] (SZ23) at (2, 3) {$Z$};
    \node[znode] (SZ43) at (4, 3) {$Z$};

    \node[znode] (SZ12) at (1, 2) {$Z$};
    \node[znode] (SZ32) at (3, 2) {$Z$};
    \node[znode] (SZ52) at (5, 2) {$Z$};

    \node[znode] (SZ01) at (0, 1) {$Z$};
    \node[znode] (SZ21) at (2, 1) {$Z$};
    \node[znode] (SZ41) at (4, 1) {$Z$};

    \node[znode] (SZ10) at (1, 0) {$Z$};
    \node[znode] (SZ30) at (3, 0) {$Z$};
    \node[znode] (SZ50) at (5, 0) {$Z$};

    % Bottom Boundary Nodes B_B (placed lower at y=-1.65 for clear merging arrows)
    \node[bnode] (SBB1) at (1, -1.65) {$B_B$};
    \node[bnode] (SBB2) at (3, -1.65) {$B_B$};
    \node[bnode] (SBB3) at (5, -1.65) {$B_B$};

    % Top Merged Boundary Edges + Dashed unmerged channels + Curved merge arrows
    \draw[zedge_dash] (SZ03) -- node[dqnode, pos=0.58](tdq1){} (0.95, 4.05);
    \draw[bedge] (SZ03) -- (SBA1);
    \draw[marrow_r] (tdq1) to (0.10, 3.95);

    \draw[zedge_dash] (SZ23) -- node[dqnode, pos=0.58](tdq2){} (1.05, 4.05);
    \draw[zedge_dash] (SZ23) -- node[dqnode, pos=0.58](tdq3){} (2.95, 4.05);
    \draw[bedge] (SZ23) -- (SBA2);
    \draw[marrow] (tdq2) to (1.90, 3.95);
    \draw[marrow_r] (tdq3) to (2.10, 3.95);

    \draw[zedge_dash] (SZ43) -- node[dqnode, pos=0.58](tdq4){} (3.05, 4.05);
    \draw[zedge_dash] (SZ43) -- node[dqnode, pos=0.58](tdq5){} (4.95, 4.05);
    \draw[bedge] (SZ43) -- (SBA3);
    \draw[marrow] (tdq4) to (3.90, 3.95);
    \draw[marrow_r] (tdq5) to (4.10, 3.95);

    % Interior Edges (15 edges unchanged)
    \draw[zedge] (SZ03) -- node[dqnode]{} (SZ12);
    \draw[zedge] (SZ23) -- node[dqnode]{} (SZ12);
    \draw[zedge] (SZ23) -- node[dqnode]{} (SZ32);
    \draw[zedge] (SZ43) -- node[dqnode]{} (SZ32);
    \draw[zedge] (SZ43) -- node[dqnode]{} (SZ52);

    \draw[zedge] (SZ01) -- node[dqnode]{} (SZ12);
    \draw[zedge] (SZ21) -- node[dqnode]{} (SZ12);
    \draw[zedge] (SZ21) -- node[dqnode]{} (SZ32);
    \draw[zedge] (SZ41) -- node[dqnode]{} (SZ32);
    \draw[zedge] (SZ41) -- node[dqnode]{} (SZ52);

    \draw[zedge] (SZ01) -- node[dqnode]{} (SZ10);
    \draw[zedge] (SZ21) -- node[dqnode]{} (SZ10);
    \draw[zedge] (SZ21) -- node[dqnode]{} (SZ30);
    \draw[zedge] (SZ41) -- node[dqnode]{} (SZ30);
    \draw[zedge] (SZ41) -- node[dqnode]{} (SZ50);

    % Bottom Merged Boundary Edges + Dashed unmerged channels + Curved merge arrows
    \draw[zedge_dash] (SZ10) -- node[dqnode, pos=0.58](bdq1){} (0.05, -1.05);
    \draw[zedge_dash] (SZ10) -- node[dqnode, pos=0.58](bdq2){} (1.95, -1.05);
    \draw[bedge] (SZ10) -- (SBB1);
    \draw[marrow_r] (bdq1) to (0.90, -0.95);
    \draw[marrow] (bdq2) to (1.10, -0.95);

    \draw[zedge_dash] (SZ30) -- node[dqnode, pos=0.58](bdq3){} (2.05, -1.05);
    \draw[zedge_dash] (SZ30) -- node[dqnode, pos=0.58](bdq4){} (3.95, -1.05);
    \draw[bedge] (SZ30) -- (SBB2);
    \draw[marrow_r] (bdq3) to (2.90, -0.95);
    \draw[marrow] (bdq4) to (3.10, -0.95);

    \draw[zedge_dash] (SZ50) -- node[dqnode, pos=0.58](bdq5){} (4.05, -1.05);
    \draw[bedge] (SZ50) -- (SBB3);
    \draw[marrow_r] (bdq5) to (4.90, -0.95);
\end{scope}
\end{tikzpicture}%
}
\caption{2D spatial slice of the $Z$-stabilizer decoding graph for a $d=5$ rotated planar surface code, showing $(d^2-1)/2 = 12$ interior detector vertices ($Z$), $d^2 = 25$ data qubits (white circles on edges), and opposing spatial boundary regions $\mathcal{B}_A$ (top) and $\mathcal{B}_B$ (bottom). \textbf{(a)}~Physical lattice with $d^2 = 25$ spatial edges ($15$ interior edges and $2d$ boundary edges). \textbf{(b)}~Stim-extracted boundary-edge merging~\cite{gidney2021stim} (spatial-edge count analysis in Section~\ref{subsec:wuf_baseline}): boundary data-qubit faults (dashed yellow segments) incident to the same boundary-adjacent $Z$ detector flip the exact same detector and are merged (dotted teal arrows) into $d+1$ effective boundary edges (solid vertical blue lines), yielding $d^2 - 2d + (d+1) = d^2 - d + 1$ spatial edges per 2D layer.}
\label{fig:2d_z_decoding_graph}
\end{figure*}

In this work, we use the fast stabilizer circuit simulator \textbf{Stim}~\cite{gidney2021stim} to generate the rotated surface-code memory circuits, sample syndrome defects, extract the space-time decoding graph via its Detector Error Model (DEM), and verify logical observable flips after decoding. Because $X$- and $Z$-basis stabilizers are decoded independently (or for the target memory basis), Stim formulates decoding on a single-basis weighted 3D space-time graph $G = (V, E, \{w_e\})$ comprising $N = |V_{\mathrm{det}}|$ space-time detector vertices [Eq.~\eqref{eq:total_detectors}] stacked over $d+1$ temporal layers (see~\cite{wu2022interpretation, wang2023dgr} for detailed 3D space-time graph visualizations). By decomposing physical fault mechanisms into graphlike error mechanisms, each edge $e \in E$ connects either a pair of interior detectors ($e = (u, v)$, weight-2 fault) or a single detector to one of the code's two spatially separated, opposing boundary regions, $\mathcal{B}_A$ and $\mathcal{B}_B$ ($\mathcal{B} = \mathcal{B}_A \cup \mathcal{B}_B$, corresponding to the top and bottom boundaries in the $Z$-decoding graph, or the left and right boundaries in the $X$-decoding graph), as illustrated for a single 2D spatial slice in Fig.~\ref{fig:2d_z_decoding_graph}. The local 3D connectivity of $G$ depends strongly on the noise model configured in Stim:
\vspace{-1mm}
\begin{itemize}
    \item \textbf{Phenomenological Depolarizing Noise:} Data qubits suffer depolarizing errors prior to each round and syndrome measurements flip independently with probability $p$ ($p_{\mathrm{data}} = p_{\mathrm{meas}} = p$), while state-preparation (reset) and two-qubit Clifford gates are idealized as noiseless. In this regime, data-qubit faults produce purely spatial edges [Fig.~\ref{fig:2d_z_decoding_graph}] and measurement faults produce purely temporal edges between consecutive layers, yielding a regular 3D cubic decoding graph with interior vertex degree $\deg(v) = 6$.
    \vspace{-1mm}
    \item \textbf{Circuit-Level Depolarizing Noise:} Every physical operation in the stabilizer extraction circuit---data-qubit idling, measurement, qubit reset, and single- and two-qubit Clifford gates ($p_{\mathrm{data}} = p_{\mathrm{meas}} = p_{\mathrm{reset}} = p_{\mathrm{clifford}} = p$)---experiences depolarizing faults~\cite{gidney2021stim, wang2023dgr}. Crucially, a single fault on a CNOT gate between an ancilla and a data qubit halfway through a syndrome round can propagate onto multiple data qubits (\emph{hook errors}), flipping detectors across both space and time. When decomposed by Stim into graphlike error mechanisms, these hook errors introduce diagonal space-time edges across layers that double the average interior detector degree to $\deg(v) \approx 12$, significantly increasing local graph connectivity and cluster percolation rates.
\end{itemize}
\vspace{-1mm}

\FloatBarrier
\vspace{-2 mm}
\subsection{Related Work in Surface-Code Decoding}
\label{subsec:related_work}

\noindent\textbf{Minimum-Weight Perfect Matching (MWPM):} Edmonds' blossom algorithm~\cite{edmonds1965paths} finds an exact minimum-weight error chain pairing all syndrome defects in $\mathcal{D}$ either with each other or with the spatial boundary $\mathcal{B}$. Recent algorithmic advances, notably Sparse Blossom (PyMatching~2)~\cite{higgott2023sparse}, avoid all-pairs shortest-path precomputation by growing alternating trees directly on the sparse detector graph. While MWPM serves as the accuracy benchmark on decomposed graphs---achieving fault-tolerance thresholds of $p_{\mathrm{th}} \approx 0.76\%$ under circuit-level noise and $p_{\mathrm{th}} \approx 3.94\%$ under phenomenological noise in our Stim simulations (Tables~\ref{tab:circuit_summary} and \ref{tab:phenom_summary})---blossom contraction, expansion, and dual-variable updates require dynamic pointer structures and global graph coordination that are challenging to pipeline deterministically in low-latency hardware~\cite{liyanage2024fpga, das2022lilliput, vittal2023astrea}. More recently, heterogeneous FPGA-accelerated architectures such as Micro Blossom~\cite{wu2025micro} have demonstrated sub-microsecond exact MWPM by offloading local conflict detection to parallel processing units, though primal blossom management still requires software coordination. 

\vspace{5mm}
\noindent\textbf{Union-Find (UF) and Weighted Union-Find (WUF):} To eliminate blossom management, Delfosse and Nickerson~\cite{delfosse2021almost} proposed the Union-Find decoder, which grows odd-parity syndrome clusters uniformly until all clusters become self-satisfied (achieving even defect parity or touching a boundary), and then recovers a valid error chain in $\mathcal{O}(N)$ time via spanning-tree leaf peeling. Wu et al.~\cite{wu2022interpretation} generalized UF to weighted decoding graphs (WUF) by scaling edge growth according to log-likelihood weights $w_e = \ln((1-p_e)/p_e)$ [Eq.~\eqref{eq:log_likelihood_weight}]. Building on this paradigm, Liyanage et al.~\cite{liyanage2024fpga} demonstrated the Helios FPGA architecture, which maps detectors to a spatial array of Processing Elements (PEs) executing synchronized Growing, Merging, and Checking cycles followed by parallel bit-level tree peeling. Recent hardware and algorithmic studies have further demonstrated megahertz-rate FPGA/ASIC clustering decoders---including Collision Clustering~\cite{barber2025real} and the adaptive Local Clustering Decoder~\cite{ziad2025local}---and analyzed Union-Find percolation to simplify disjoint-set hardware overhead~\cite{griffiths2024union}. However, because WUF halts cluster growth greedily upon achieving local even parity and peels boundary-touching clusters toward an arbitrary boundary sink, a substantial LER gap remains between WUF and MWPM, especially under circuit-level hook errors.

\FloatBarrier
\vspace{-2mm}
\subsection{Problem Statement and Research Objectives}
\label{subsec:design_objectives}
\vspace{-2mm}
The overarching goal of this work is to close a significant fraction of the logical accuracy gap between hardware-oriented WUF and exact MWPM in near-term fault-tolerant surface codes under realistic circuit-level noise while preserving the algorithmic locality and near-linear workload scaling amenable to future FPGA/ASIC decoders. Specifically, our algorithmic design targets four objectives:
\begin{enumerate}[itemsep=0pt]
    \item \textbf{Objective 1 ($\mathcal{O}_1$ --- Minimum-Weight Boundary-Sink Selection; Section~\ref{subsec:decoder_d1}, Algorithm~\ref{alg:wuf-peeling-v1}):} Reduce logical errors caused by arbitrary boundary-root selection during spanning-tree peeling when a cluster spans both opposing spatial boundaries ($\mathcal{B}_A$ and $\mathcal{B}_B$), while avoiding unnecessary multi-pass overhead on internal or single-boundary clusters.
    \item \textbf{Objective 2 ($\mathcal{O}_2$ --- Overcoming Cluster Over-Locality under Hook Errors; Section~\ref{subsec:extended_clustering}, Algorithm~\ref{alg:wuf-extended-clustering}):} Mitigate premature halting of locally self-satisfied (even-parity) clusters by introducing a secondary, time-deficit-driven cluster expansion mechanism capable of bridging separated defect clusters across intermediate relay nodes.
    \item \textbf{Objective 3 ($\mathcal{O}_3$ --- Percolation Immunity Across Evaluated $(d, p)$ Regimes; Section~\ref{subsec:decoder_d2}, Algorithms~\ref{alg:wuf-peeling-v2} and \ref{alg:decoders-d1-d2}):} Resolve the ``bliss point of growth'' dilemma---wherein a fixed secondary expansion rule that suppresses errors at small $d$ induces destructive lattice percolation at large $d$ and low $p$---so that logical accuracy improves over baseline WUF across all evaluated rotated surface-code distances ($d \in \{3, 5, 7, 9, 11, 13\}$) and sampled error regimes without $(d,p)$-specific parameter tuning.
    \item \textbf{Objective 4 ($\mathcal{O}_4$ --- Bounded Empirical Tail Workload Scaling and Parallelizability; Sections~\ref{subsec:runtime_analysis}, \ref{subsec:empirical_runtime}, and \ref{sec:hardware_discussion}):} Verify empirically that worst-case ($P_{99.9}$ and $P_{99.99}$) simulated peeling workloads scale sub-linearly or near-linearly with the total detector count $N = |V_{\mathrm{det}}|$ over $d \in \{5, \dots, 13\}$, and structure multi-root peeling evaluations as mutually independent read-only tree traversals amenable to parallel execution in future hardware architectures.
\end{enumerate}
\vspace{-2mm}
\FloatBarrier
% ============================================================================
% SECTION 3: METHODOLOGY
% ============================================================================
\section{Proposed Decoding Algorithms and Evaluation Methodology}
\label{sec:methodology}

\subsection{Weighted Union-Find (WUF) Baseline and Hardware-Oriented Simulation}
\label{subsec:wuf_baseline}

Decoding surface codes on a weighted 3D space-time graph $G = (V, E, \{w_e\})$ relies on log-likelihood edge weights
\begin{equation}
    w_e = \ln\left(\frac{1-p_e}{p_e}\right),
    \label{eq:log_likelihood_weight}
\end{equation}
where $p_e$ is the physical error probability of edge $e$. Because integer-increment distributed WUF architectures~\cite{liyanage2024fpga} require discrete weights, we use the scaled integer weights
\begin{equation}
    \widetilde{w}_e = \left\lfloor 10 \ln\left(\frac{1-p_e}{p_e}\right) \right\rfloor.
    \label{eq:scaled_integer_weight}
\end{equation}
Scaling by $10$ preserves finer weight resolution than direct integer truncation without inflating hardware unit-step growth cycles; although we do not sweep sensitivity to this multiplier, identical quantized weights (denoted simply as $w_e$ hereafter) are used across baseline WUF, $D_1$, and $D_2$.

\vspace{1.5mm}
\noindent\textbf{Stim-Derived Decoding Graph Structure:}
We extract $G = (V, E, \{w_e\})$, syndrome defects $\mathcal{D}$, and logical observables directly from Stim's Detector Error Model (DEM)~\cite{gidney2021stim}. For a distance-$d$ rotated memory circuit over $r = d$ rounds, boundary-round comparisons yield $d+1$ temporal detector layers and $N = |V_{\mathrm{det}}| = \frac{(d+1)(d^2-1)}{2}$ total detectors [Eq.~\eqref{eq:total_detectors}]. Stim automatically merges distinct fault mechanisms that flip identical detector sets into single effective edges with combined probability $p_e = p_1(1-p_2) + p_2(1-p_1)$; along the two opposing active boundaries, merging parallel boundary data-qubit faults yields $d^2 - d + 1$ spatial edges per 2D slice [Fig.~\ref{fig:2d_z_decoding_graph}(b)], which our parser maps onto opposing boundary vertex sets $\mathcal{B}_A$ and $\mathcal{B}_B$ ($\mathcal{B} = \mathcal{B}_A \cup \mathcal{B}_B$).

\vspace{1.5mm}
\noindent\textbf{Baseline WUF Decoding Phases:}
Weighted Union-Find (WUF)~\cite{delfosse2021almost, wu2022interpretation} approximates MWPM in two sequential phases:
\begin{enumerate}[itemsep=1pt]
    \item \textbf{Cluster Growth (Algorithm~\ref{alg:uf-clustering}):} Starting from singleton vertices, active outward growth is restricted to \emph{unsatisfied} clusters---those with odd defect parity ($p_r = 1$) that have not contacted either boundary ($B_r = \textbf{False}$). Clusters with even parity ($p_r = 0$) or boundary contact ($B_r = \textbf{True}$) are \emph{self-satisfied} and halt active growth. Unsatisfied clusters grow uniformly along incident edges and merge via union-by-rank~\cite{tarjan1975efficiency} until $\mathcal{O} = \emptyset$.
    \item \textbf{Tree Peeling (Algorithm~\ref{alg:wuf-peeling}):} Each non-trivial cluster $V_r$ ($|V_r| > 1$) is pruned along its spanning tree $E_r$ from degree-1 leaves toward a root (sink) vertex $t_r$, collecting edges incident to odd-parity leaves into the error chain $\mathcal{E}_r$.
\end{enumerate}

\noindent\textbf{Multi-Boundary and Boundary-Bridging Clusters:}
Even though a cluster stops growing upon touching $\mathcal{B}$, it can still contact multiple boundary vertices---including both $\mathcal{B}_A$ and $\mathcal{B}_B$ (Fig.~\ref{fig:uf_cluster_types})---via two mechanisms: (i)~\emph{simultaneous contact}, when multiple boundary-incident edges of an active odd cluster saturate in the same step (Algorithm~\ref{alg:uf-clustering}, Lines~26--31), and (ii)~\emph{passive odd-cluster relays}, when an actively growing interior odd cluster ($a_e = 1$, Line~18) collides with and merges two stationary clusters already attached to opposing boundaries, forming a \emph{boundary-bridging cluster} ($b_r^A \land b_r^B = \textbf{True}$, Line~10). Note that during growth, $p_r \in \{0,1\}$ denotes \emph{cluster parity} (forced to $0$ when $B_r = \textbf{True}$), whereas during peeling (Algorithms~\ref{alg:wuf-peeling}--\ref{alg:wuf-peeling-v2}), $p_v \in \{0,1\}$ denotes \emph{node parity} (initialized to $\mathds{1}[v \in \mathcal{D}]$ and toggled upon peeling an odd leaf edge).

\vspace{1.5mm}
\noindent\textbf{Event-Driven Behavioral Simulation:}
Our C++ simulator reproduces the distributed Growing, Merging, and Checking transitions of Helios-style WUF hardware~\cite{liyanage2024fpga} while replacing slow unit-step ticks with exact event-driven time jumps to enable $10^6\text{--}10^8$-shot Monte Carlo sweeps. At each iteration of Algorithm~\ref{alg:uf-clustering}, $a_e \in \{0, 1, 2\}$ counts active growing endpoints on edge $e$ (preserving head-on collision rate $a_e = 2$ between two growing clusters), $q_r$ counts active external edges of cluster $r$, and a pre-saturation flag $m$ (Lines~21--25) flushes any already-saturated active edges before advancing time by the next collision step
\begin{equation}
    \Delta = \min_{e:\, a_e > 0} \frac{w_e - g_e}{a_e},
    \label{eq:event_driven_jump}
\end{equation}
with tolerances $\varepsilon = 10^{-9}$ and $10^{-13}$ guarding floating-point rounding. Concurrently, we track cumulative weighted growth time $\tau_r \gets \tau_r + \Delta \times q_r$ (taking $\max$ on merge), which is unused by baseline WUF and $D_1$ but drives secondary expansion in $D_2$. Peeling uses $\mathcal{O}(1)$ adjacency lookups and a FIFO leaf queue; all runtime metrics reported in this paper measure exact software graph-traversal workloads rather than synthesized FPGA/ASIC latency or area.

% ==========================================
% ALGORITHM 1: CLUSTERING
% ==========================================
\begin{algorithm}[H]
\caption{Weighted Union Find: Clustering (\textsc{ClusterWUF} --- Event-Driven Jump Algorithm)}
\label{alg:uf-clustering}
\small
\begin{algorithmic}[1]
\Require Weighted graph $G=(V,E, \{w_e\})$, syndrome defects $\mathcal{D} \subseteq V$, and spatial boundary vertex sets $\mathcal{B} = \mathcal{B}_A \cup \mathcal{B}_B \subseteq V$
\Ensure Active clusters $\mathcal{C} = \{V_r\}$, spanning trees $F = \{E_r\}$, root boundary flags $\{(b_r^A, b_r^B)\}$, cluster parities $\{p_r\}$, and cluster growth times $\{\tau_r\}$

\State \textbf{Initialize} $\forall v \in V$: $\operatorname{parent}(v) \gets v$, $\operatorname{rank}(v) \gets 0$, $\tau_v \gets 0$, $p_v \gets \mathds{1}[v\in\mathcal{D}]$, $b_v^X \gets \mathds{1}[v \in \mathcal{B}_X]$ for $X \in \{A, B\}$, $B_v \gets b_v^A \lor b_v^B$
\State \textbf{Initialize} $\forall e \in E$: $g_e \gets 0$; \quad $E_{\text{tree}} \gets \emptyset$; \quad $\varepsilon \gets 10^{-9}$; \quad build adjacency lists $\operatorname{adj}(v)$

\Function{Find}{$v$} \Comment{Path compression}
    \State \textbf{if} $\operatorname{parent}(v) \neq v$ \textbf{then} $\operatorname{parent}(v) \gets \Call{Find}{\operatorname{parent}(v)}$; \quad \Return $\operatorname{parent}(v)$
\EndFunction

\Function{Union}{$u,v$} \Comment{Disjoint-set union by cluster rank}
    \State $r_u \gets \Call{Find}{u}$, \quad $r_v \gets \Call{Find}{v}$; \quad \textbf{if} $r_u = r_v$ \textbf{then return False}
    \State Let $(r, s) \gets (r_v, r_u)$ \textbf{if} $\operatorname{rank}(r_u) < \operatorname{rank}(r_v)$ \textbf{else} $(r_u, r_v)$
    \State $\operatorname{parent}(s) \gets r$; \quad \textbf{if} $\operatorname{rank}(r_u) = \operatorname{rank}(r_v)$ \textbf{then} $\operatorname{rank}(r) \gets \operatorname{rank}(r) + 1$
    \State $\tau_r \gets \max(\tau_{r_u}, \tau_{r_v})$; \quad $b_r^X \gets b_{r_u}^X \lor b_{r_v}^X$ for $X \in \{A, B\}$; \quad $B_r \gets B_{r_u} \lor B_{r_v} \lor b_r^A \lor b_r^B$
    \State $p_r \gets 0$ \textbf{if} $B_r = \textbf{True}$ \textbf{else} $p_{r_u} \oplus p_{r_v}$; \quad \Return \textbf{True}
\EndFunction

\While{\textbf{True}}
    \State $r_v \gets \Call{Find}{v} \,\, \forall v \in V$; \quad $\mathcal{O} \gets \{ r_v \mid p_{r_v} = 1 \land B_{r_v} = \textbf{False} \}$ \Comment{Unsatisfied odd clusters}
    \State \textbf{if} $\mathcal{O} = \emptyset$ \textbf{then break} \Comment{All clusters are self-satisfied; halt growth}
    \State $a_e \gets 0 \,\, \forall e\in E$; \quad $q_r \gets 0 \,\, \forall r \in \mathcal{O}$
    \ForAll{$v \in V$ \textbf{with} $r_v \in \mathcal{O}$}
        \State \textbf{for all} $e=(v,u) \in \operatorname{adj}(v)$ \textbf{with} $r_u \neq r_v$ \textbf{do} $a_e \gets a_e + 1$, \quad $q_{r_v} \gets q_{r_v} + 1$ \Comment{$a_e \in \{1,2\}$: active edge rate}
    \EndFor
    \State \textbf{if} $a_e = 0 \,\, \forall e\in E$ \textbf{then break}

    \State $m \gets \textbf{False}$ \Comment{Check for pre-saturated active edges prior to time step}
    \ForAll{$e=(u,v) \in E$ \textbf{with} $a_e > 0 \land g_e \geq w_e - \varepsilon$}
        \State \textbf{if} \Call{Union}{$u,v$} \textbf{then} $E_{\text{tree}} \gets E_{\text{tree}} \cup \{e\}$; \quad $m \gets \textbf{True}$
    \EndFor
    \State \textbf{if} $m = \textbf{True}$ \textbf{then continue} \Comment{Recompute $\mathcal{O}$ and $a_e$ if any merge occurred}

    \State $\Delta \gets \max\Big(10^{-13}, \, \min\limits_{e : a_e > 0} \frac{w_e - g_e}{a_e}\Big)$ \Comment{Exact step to next edge collision}
    \State \textbf{for all} $e \in E$ \textbf{with} $a_e > 0$ \textbf{do} $g_e \gets \min(g_e + \Delta \times a_e, w_e)$
    \State \textbf{for all} $r \in \mathcal{O}$ \textbf{with} $q_r > 0$ \textbf{do} $\tau_r \gets \tau_r + \Delta \times q_r$ \Comment{Track cumulative cluster growth}
    \ForAll{$e=(u,v) \in E$ \textbf{with} $a_e > 0 \land g_e \geq w_e - \varepsilon$} \Comment{Merge newly saturated edges}
        \State \textbf{if} \Call{Union}{$u,v$} \textbf{then} $E_{\text{tree}} \gets E_{\text{tree}} \cup \{e\}$
    \EndFor
\EndWhile

\State Compress final pointers $r_v \gets \Call{Find}{v} \,\, \forall v \in V$ and group $V_r \gets \{v \in V \mid r_v = r\}$
\State Retain non-trivial clusters $\mathcal{C} \gets \{V_r \mid |V_r| > 1\}$ and extract $E_r \gets \{e=(u,v) \in E_{\text{tree}} \mid u,v \in V_r\}$
\State \Return $\mathcal{C}, F = \{E_r\}, \{(b_r^A, b_r^B)\}, \{p_r\}, \{\tau_r\}$
\end{algorithmic}
\end{algorithm}

% ==========================================
% ALGORITHM 2: STANDARD PEELING
% ==========================================
\begin{algorithm}[!htb]
\caption{Weighted Union Find: Single-Sink Tree Peeling}
\label{alg:wuf-peeling}
\small
\begin{algorithmic}[1]
\Require Active clusters $\mathcal{C} = \{V_r\}$, spanning trees $F = \{E_r\}$, syndrome defects $\mathcal{D}$, and boundary vertices $\mathcal{B} = \mathcal{B}_A \cup \mathcal{B}_B$
\Ensure Global error chain $\mathcal{E} = \{\mathcal{E}_r\}$

\Function{PeelTree}{$V_r, E_r, t$} \Comment{Single-sink topological peeling toward root $t$}
    \State \textbf{Initialize} $\mathcal{E}_{\text{cand}} \gets \emptyset$, \quad $E' \gets E_r$
    \State \textbf{Initialize} node parity $p_v \gets \mathds{1}[v \in \mathcal{D}]$ and degree $d_v \gets \deg_{E'}(v) \,\, \forall v \in V_r$
    \While{$\exists u \in V_r \setminus \{t\}$ with $d_u = 1$} \Comment{Iteratively prune leaf vertices}
        \State Let $e = (u, v) \in E'$ be the unique edge incident to leaf $u$
        \State \textbf{if} $p_u = 1$ \textbf{then} $\mathcal{E}_{\text{cand}} \gets \mathcal{E}_{\text{cand}} \cup \{e\}$; \quad $p_v \gets p_v \oplus 1$
        \State $E' \gets E' \setminus \{e\}$; \quad $d_u \gets d_u - 1$; \quad $d_v \gets d_v - 1$
    \EndWhile
    \State \Return $\mathcal{E}_{\text{cand}}$
\EndFunction
\vspace{1.5mm}

\ForAll{clusters $r$ with $E_r \neq \emptyset$}
    \State Select boundary root $t_r \in V_r \cap \mathcal{B}$ if non-empty; else choose $t_r \in V_r$ with $\deg_{E_r}(t_r) = 1$ 
    \State $\mathcal{E}_r \gets \Call{PeelTree}{V_r, E_r, t_r}$
\EndFor
\vspace{1mm}

\State \Return $\mathcal{E} = \{\mathcal{E}_r\}$
\end{algorithmic}
\end{algorithm}

\FloatBarrier

\subsection{First Proposed Decoder ($D_1$): Multi-Boundary Minimum-Weight Tree Peeling}
\label{subsec:decoder_d1}

\noindent\textbf{Conceptual Motivation---Topological Boundary Cosets and Weight Minimization:}
The algorithmic enhancements introduced in this work are grounded in two foundational principles of surface-code decoding. First, from the topological structure of the planar surface code, a residual error chain that terminates on spatial boundary $\mathcal{B}_A$ and an alternative error chain for the same syndrome that terminates on the opposing spatial boundary $\mathcal{B}_B$ belong to opposite logical equivalence classes: their symmetric difference forms a boundary-to-boundary logical operator across the lattice~\cite{kitaev2003fault, dennis2002topological, preskill1998lecture}. Consequently, if terminating the chain on one boundary preserves the encoded logical state (acting as the logical identity $I$), terminating it on the opposing boundary flips the logical observable (applying a logical $\overline{X}$ or $\overline{Z}$ fault). Second, we note that minimizing the total error-chain weight $\sum_{e \in \mathcal{E}} w_e$ and minimizing the logical error rate (LER) are strictly distinct optimization problems; true maximum-likelihood decoding sums probabilities over all degenerate error chains within a logical coset~\cite{dennis2002topological, bravyi2014efficient}, which is why degenerate decoders such as belief propagation with ordered statistics decoding (BP+OSD)~\cite{panteleev2021degenerate, roffe2020decoding} can achieve lower LER than exact MWPM. Nevertheless, because lower total error-chain weight correlates strongly with higher coset probability---the exact premise upon which MWPM is built---replacing baseline WUF's arbitrary boundary-sink selection with minimum-weight error-chain selection directly incorporates MWPM's minimum-weight (most-likely single-chain) principle into spanning-tree peeling, rather than performing full degenerate maximum-likelihood decoding. Note that Algorithm~\ref{alg:wuf-peeling-v1} guarantees the minimum-weight error chain on the cluster's spanning tree \emph{only} for boundary-bridging clusters ($b_r^A \land b_r^B$), and does not guarantee a globally minimum-weight error chain over the full decoding graph $G$ (which is obtained by exact MWPM).

\begin{figure}[!htb]
    \centering
    \includegraphics[width=0.58\textwidth]{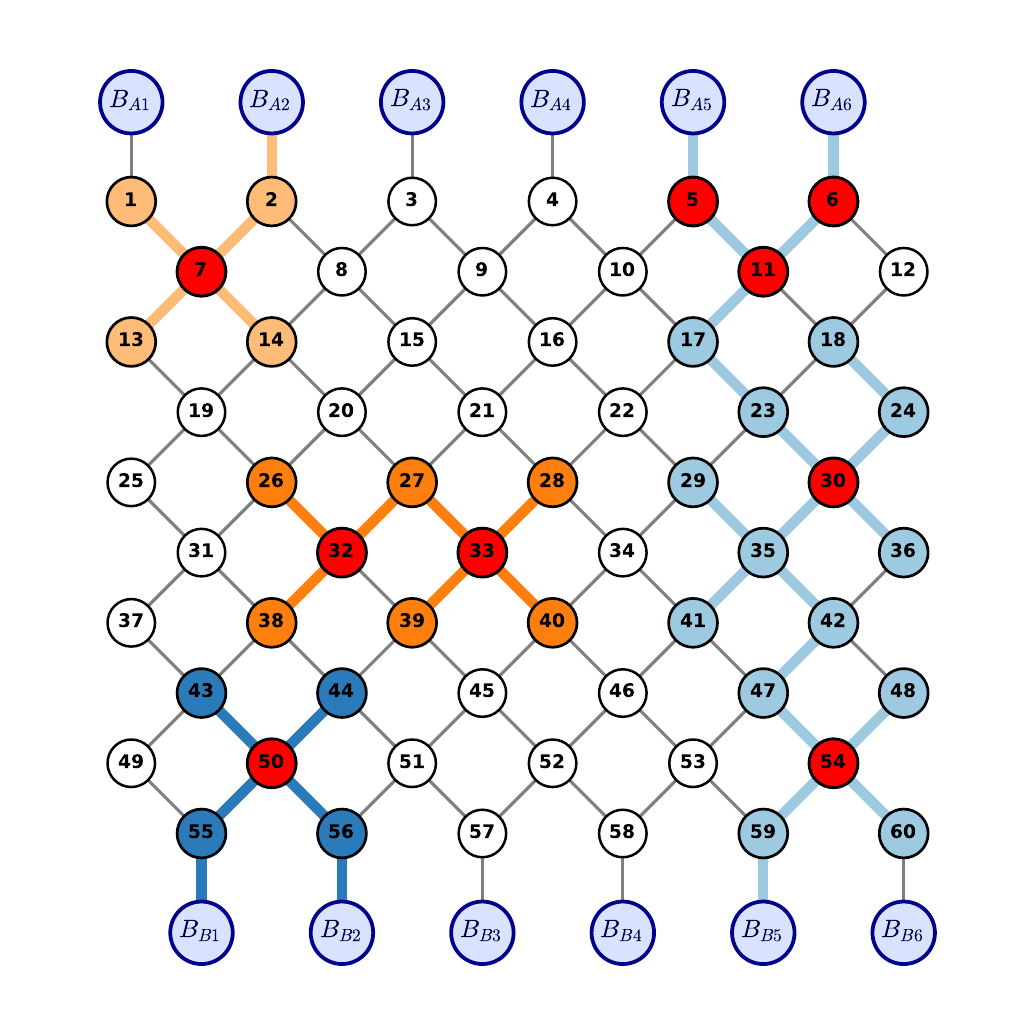}
    \caption{2D spatial visualization ($d=11$ $Z$-decoding slice with $60$ interior detectors and opposing boundary regions $\mathcal{B}_A = \{B_{A1},\dots,B_{A6}\}$ (top) and $\mathcal{B}_B = \{B_{B1},\dots,B_{B6}\}$ (bottom)) illustrating all three topological cluster types formed after Union-Find cluster growth (Algorithm~\ref{alg:uf-clustering}), with syndrome defects highlighted in red: (i)~an \emph{internal cluster} touching no boundary (central orange cluster with defects $\{32, 33\}$), (ii)~\emph{single-boundary clusters} touching only one boundary region (top-left light-orange cluster with defect~$7$ connected to $B_{A2} \in \mathcal{B}_A$, and bottom-left dark-blue cluster with defect~$50$ simultaneously connected to $B_{B1}, B_{B2} \in \mathcal{B}_B$), and (iii)~a \emph{boundary-bridging cluster} ($b_r^A \land b_r^B$) spanning both opposing boundaries (right-hand light-blue cluster with five defects $\{5, 6, 11, 30, 54\}$ connected to $B_{B5} \in \mathcal{B}_B$ and $B_{A5}, B_{A6} \in \mathcal{B}_A$).}
    \label{fig:uf_cluster_types}
\end{figure}

\begin{figure*}[!htb]
    \centering
    \begin{minipage}[t]{0.33\textwidth}
        \centering
        \textbf{\small (a) Sinks: $B_{B1}$ and $B_{A6}$}\\[0.5ex]
        \includegraphics[width=\textwidth]{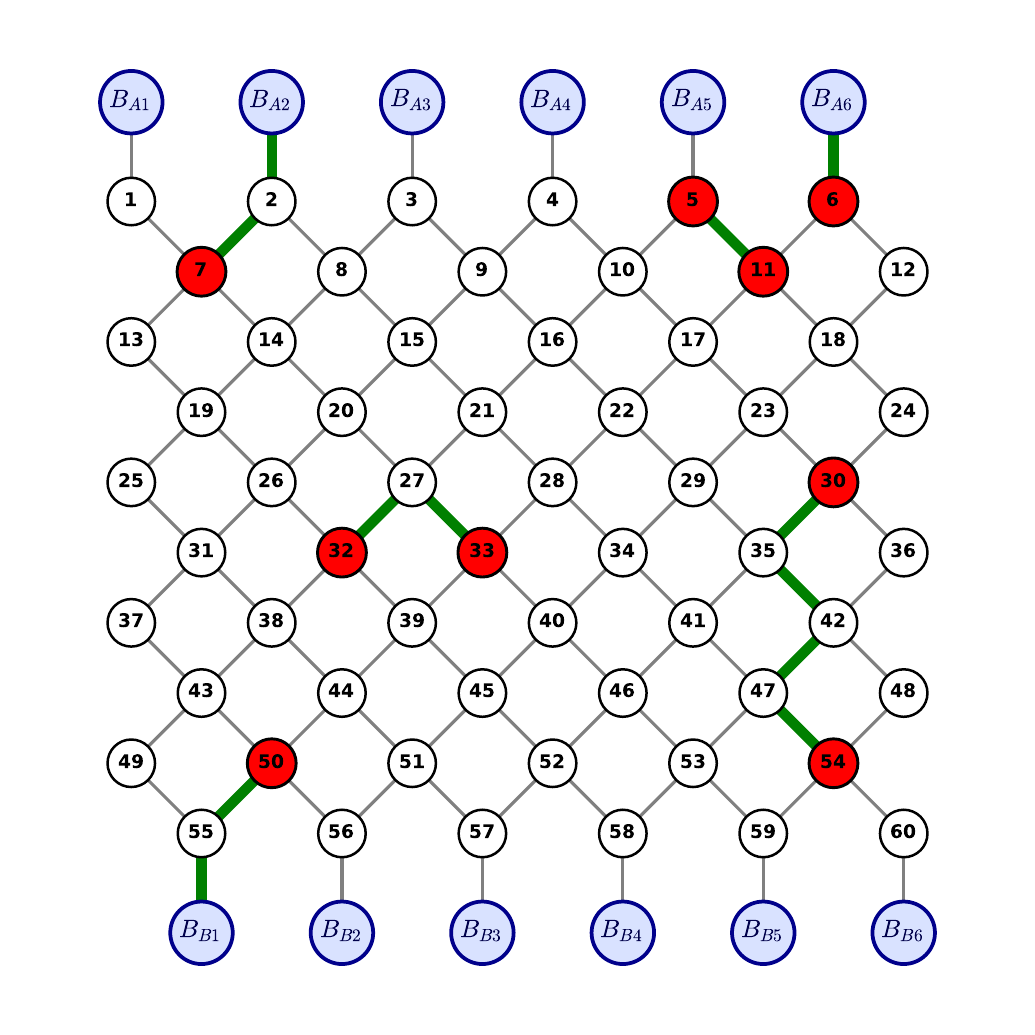}
    \end{minipage}\hfill
    \begin{minipage}[t]{0.33\textwidth}
        \centering
        \textbf{\small (b) Sinks: $B_{B2}$ and $B_{A5}$}\\[0.5ex]
        \includegraphics[width=\textwidth]{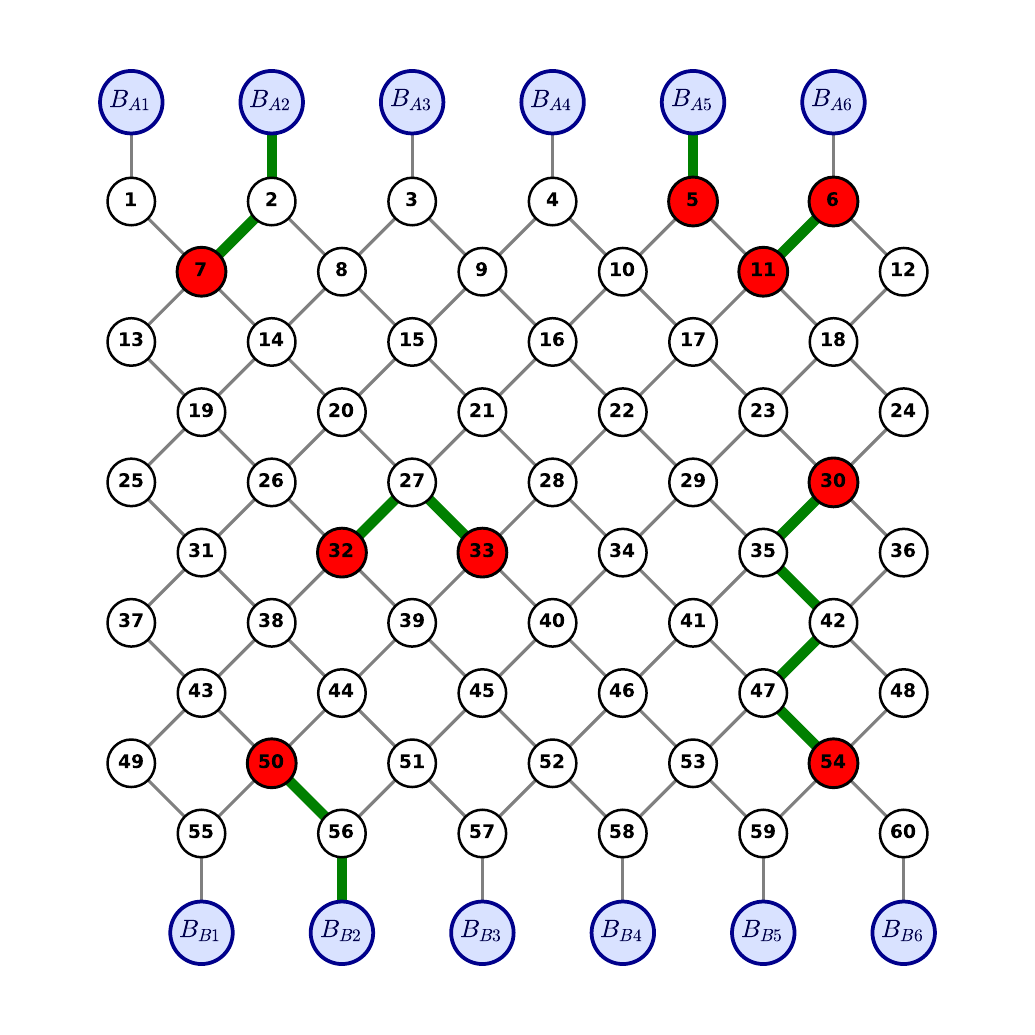}
    \end{minipage}\hfill
    \begin{minipage}[t]{0.33\textwidth}
        \centering
        \textbf{\small (c) Sinks: $B_{B2}$ and $B_{B5}$}\\[0.5ex]
        \includegraphics[width=\textwidth]{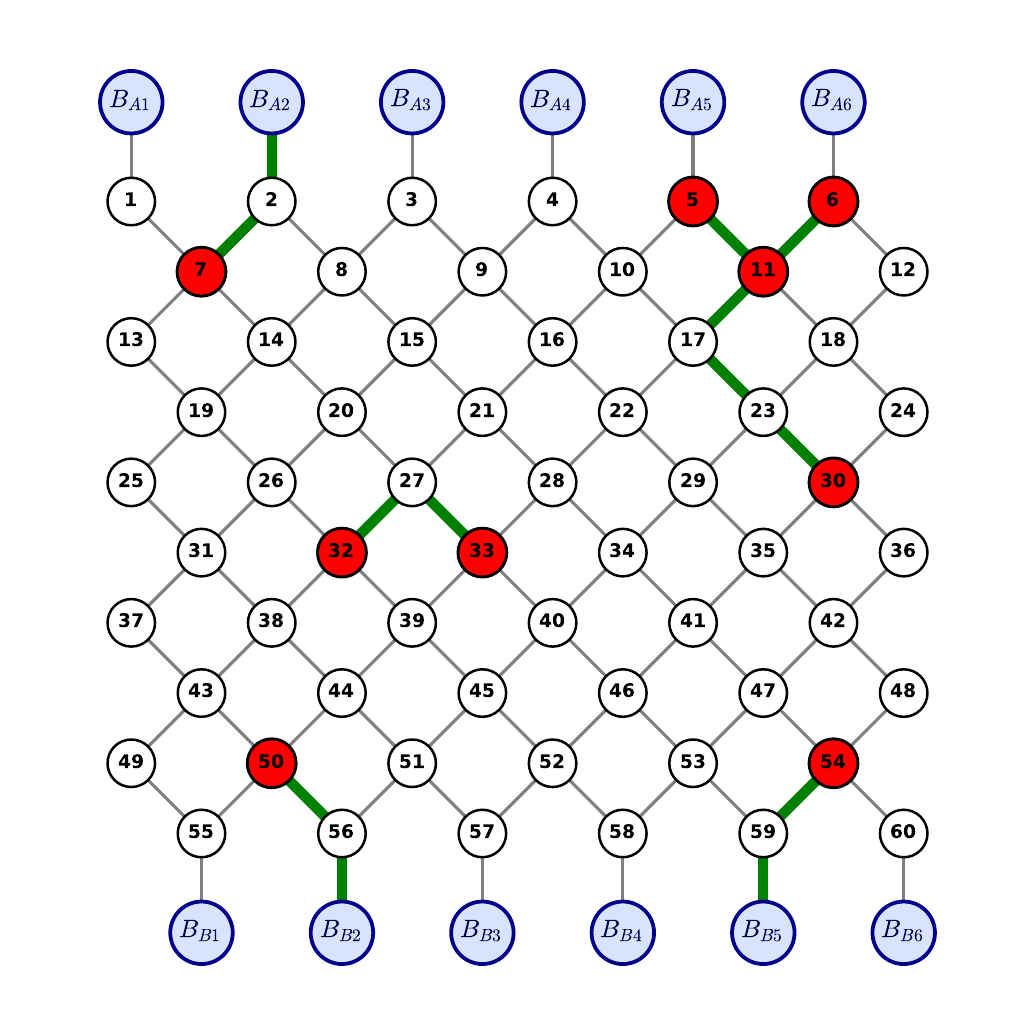}
    \end{minipage}
    \caption{Final peeled error chains (solid green edges) extracted from the exact cluster forest of Fig.~\ref{fig:uf_cluster_types} under different boundary-sink selections. In all three panels, the top-left cluster (defect~$7$) peels to $B_{A2}$ and the internal cluster (defects $\{32,33\}$) pairs internally via node~$27$. \textbf{(a)}~Peeling the bottom-left cluster toward sink $B_{B1}$ and the right-hand bridging cluster toward sink $B_{A6} \in \mathcal{B}_A$ (yielding a 6-edge chain on the bridging cluster that terminates the odd residual parity on $\mathcal{B}_A$). \textbf{(b)}~Switching to same-boundary sinks $B_{B2} \in \mathcal{B}_B$ (bottom-left cluster) and $B_{A5} \in \mathcal{B}_A$ (bridging cluster): the local peeled edges change [from $(50,55)\text{--}(55,B_{B1})$ to $(50,56)\text{--}(56,B_{B2})$, and from $(5,11),(6,B_{A6})$ to $(6,11),(5,B_{A5})$], but both clusters terminate on the exact same boundary regions as in~(a), leaving the logical observable (LER outcome) invariant. \textbf{(c)}~Peeling the bridging cluster toward the opposing boundary sink $B_{B5} \in \mathcal{B}_B$: defects $5$ and $6$ both pair into $11$, the interior path shifts to $11\text{--}17\text{--}23\text{--}30$, and the net odd defect parity is routed to the bottom boundary via $(54,59)\text{--}(59,B_{B5})$ (7 edges total), flipping the boundary coset connection from $\mathcal{B}_A$ to $\mathcal{B}_B$ and directly altering the logical error outcome.}
    \label{fig:uf_peeling_sinks}
\end{figure*}

\vspace{3mm}
In a standard fault-tolerant memory experiment (where data qubits are initialized and measured in the target stabilizer basis), the 3D space-time decoding graph $G=(V,E)$ is closed along the temporal axis and terminates on the two opposing spatial boundary regions $\mathcal{B}_A$ and $\mathcal{B}_B$ ($\mathcal{B} = \mathcal{B}_A \cup \mathcal{B}_B$), each containing multiple boundary vertices distributed across space and measurement rounds. In standard peeling (Algorithm~\ref{alg:wuf-peeling}), any cluster $V_r$ touching the boundary is peeled toward an arbitrarily chosen boundary vertex $t_r \in V_r \cap \mathcal{B}$, which acts as a parity sink for residual odd defects. Based on the topological coset structure above, we observe a critical distinction depending on whether a cluster contacts one or both spatial boundary regions:
\begin{itemize}
    \item \textbf{Internal (No-Boundary) Clusters ($\mathcal{B}_r = \emptyset$):} Clusters located entirely in the lattice interior (such as the central orange cluster containing even defects $\{32, 33\}$ in Fig.~\ref{fig:uf_cluster_types}) never touch $\mathcal{B}$ and always pair their defects internally [via edges $(32,27)$ and $(27,33)$ in Figs.~\ref{fig:uf_peeling_sinks}(a)--(c)].
    \item \textbf{Single-Boundary Clusters ($b_r^A \oplus b_r^B$):} If a cluster connects to only a single spatial boundary region ($\mathcal{B}_A$ or $\mathcal{B}_B$)---such as the top-left cluster with defect~$7$ touching $B_{A2} \in \mathcal{B}_A$, or the bottom-left cluster with defect~$50$ touching both $B_{B1}$ and $B_{B2}$ in $\mathcal{B}_B$ (Fig.~\ref{fig:uf_cluster_types})---any choice of peeling root $t \in V_r \cap \mathcal{B}$ routes the residual defect parity to the exact same boundary. As shown for the defect-$50$ cluster in Fig.~\ref{fig:uf_peeling_sinks}, switching the sink from $B_{B1}$ [Fig.~\ref{fig:uf_peeling_sinks}(a)] to $B_{B2}$ [Figs.~\ref{fig:uf_peeling_sinks}(b)--(c)] changes the local peeled edges from $\{(50,55),(55,B_{B1})\}$ to $\{(50,56),(56,B_{B2})\}$, but the net defect-to-boundary topological parity remains invariant, producing zero change in the Logical Error Rate (LER).
    \item \textbf{Multi-Boundary (Boundary-Bridging) Clusters ($b_r^A \land b_r^B$):} If a cluster bridges \textbf{both} opposing spatial boundary regions---such as the right-hand cluster in Fig.~\ref{fig:uf_cluster_types} containing five defects $\{5, 6, 11, 30, 54\}$ and contacting three boundary nodes ($B_{B5} \in \mathcal{B}_B$ and $B_{A5}, B_{A6} \in \mathcal{B}_A$)---selecting different candidate boundary nodes alters the final error-chain pattern [Figs.~\ref{fig:uf_peeling_sinks}(a)--(c)]. Specifically, selecting either $B_{A6}$ [Fig.~\ref{fig:uf_peeling_sinks}(a)] or $B_{A5}$ [Fig.~\ref{fig:uf_peeling_sinks}(b)] within $\mathcal{B}_A$ changes the local top-right edge assignment [$(5,11)$ and $(6,B_{A6})$ vs.\ $(6,11)$ and $(5,B_{A5})$] while keeping the net odd defect chain terminated on $\mathcal{B}_A$, leaving the final LER outcome unchanged. However, switching the sink to the opposing boundary node $B_{B5} \in \mathcal{B}_B$ [Fig.~\ref{fig:uf_peeling_sinks}(c)] flips the residual boundary connection from $\mathcal{B}_A$ to $\mathcal{B}_B$, changing the logical coset across the lattice and directly altering the final LER outcome.
\end{itemize}

To resolve this ambiguity with minimal hardware overhead, we introduce \textbf{Improved Peeling Version 1 (Algorithm~\ref{alg:wuf-peeling-v1})}. Rather than picking a random boundary sink, Algorithm~\ref{alg:wuf-peeling-v1} triggers multi-pass peeling \textit{exclusively} for clusters bridging both opposing spatial boundaries ($b_r^A \land b_r^B$). For such clusters, $\textsc{PeelTree}$ is evaluated across every candidate boundary node $t \in V_r \cap \mathcal{B}$ (e.g., evaluating $B_{B5}$, $B_{A5}$, and $B_{A6}$ in Fig.~\ref{fig:uf_peeling_sinks}), selecting the error chain $\mathcal{E}_r$ that minimizes the cluster's total chain weight $\sum_{e \in \mathcal{E}^{(t)}} w_e$ [selecting the 6-edge $\mathcal{B}_A$ termination in Figs.~\ref{fig:uf_peeling_sinks}(a)--(b) over the 7-edge $\mathcal{B}_B$ termination in Fig.~\ref{fig:uf_peeling_sinks}(c)]. Combining standard WUF clustering (Algorithm~\ref{alg:uf-clustering}) with Improved Peeling Version 1 (Algorithm~\ref{alg:wuf-peeling-v1}) defines our first proposed decoder, \textbf{Decoder 1 ($D_1$)}, whose workflow is illustrated in Fig.~\ref{fig:d1_workflow}.

\FloatBarrier
% ==========================================
% ALGORITHM 3: IMPROVED PEELING (VERSION 1)
% ==========================================
\begin{algorithm}[!htb]
\caption{Weighted Union Find: Improved Peeling Version 1 (\textsc{PeelTreeV1})}
\label{alg:wuf-peeling-v1}
\small
\begin{algorithmic}[1]
\Require Active clusters $\mathcal{C} = \{V_r\}$, spanning trees $F = \{E_r\}$, syndrome defects $\mathcal{D}$, boundary vertices $\mathcal{B} = \mathcal{B}_A \cup \mathcal{B}_B$, and root boundary flags $\{(b_r^A, b_r^B)\}$
\Ensure Error chains $\mathcal{E} = \{\mathcal{E}_r\}$ (minimum-weight on the spanning tree for each bridging cluster)

\ForAll{clusters $r$ with $E_r \neq \emptyset$}
    \If{$b_r^A \land b_r^B$} \Comment{Cluster bridges both opposing spatial boundaries ($A$ and $B$)}
        \State $\mathcal{B}_r \gets V_r \cap \mathcal{B}$ \Comment{Gather all boundary vertices in cluster $V_r$}
        \ForAll{$t \in \mathcal{B}_r$}
            \State $\mathcal{E}^{(t)} \gets \Call{PeelTree}{V_r, E_r, t}$ \Comment{Invoke \textsc{PeelTree} from Algorithm~\ref{alg:wuf-peeling}}
        \EndFor
        \State $t_r^* \gets \arg\min_{t \in \mathcal{B}_r} \sum_{e \in \mathcal{E}^{(t)}} w_e$ \Comment{Select sink minimizing cluster chain weight}
        \State $\mathcal{E}_r \gets \mathcal{E}^{(t_r^*)}$
    \ElsIf{$b_r^A \lor b_r^B$} \Comment{Cluster connects to a single spatial boundary ($A$ or $B$)}
        \State Select the first available boundary vertex $t_r^* \in V_r \cap \mathcal{B}$
        \State $\mathcal{E}_r \gets \Call{PeelTree}{V_r, E_r, t_r^*}$
    \Else \Comment{Internal cluster (touches no boundaries)}
        \State Select the first leaf vertex $t_r^* \in V_r$ with $\deg_{E_r}(t_r^*) = 1$
        \State $\mathcal{E}_r \gets \Call{PeelTree}{V_r, E_r, t_r^*}$
    \EndIf
\EndFor
\State \Return $\mathcal{E} = \{\mathcal{E}_r\}$
\end{algorithmic}
\end{algorithm}
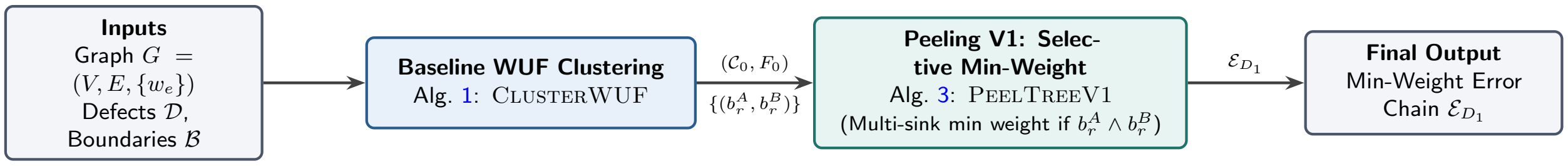
\begin{figure*}[!htb]
\centering
\resizebox{0.94\textwidth}{!}{%
\begin{tikzpicture}[
    font=\sffamily\small,
    io_box/.style={
        rectangle, rounded corners=3pt, draw=io_border, fill=io_fill,
        line width=1.05pt, text width=3.2cm, align=center, minimum height=1.25cm, inner sep=5pt
    },
    clus_box/.style={
        rectangle, rounded corners=3pt, draw=clus_border, fill=clus_fill,
        line width=1.05pt, text width=4.2cm, align=center, minimum height=1.25cm, inner sep=5pt
    },
    peel_box/.style={
        rectangle, rounded corners=3pt, draw=peel_border, fill=peel_fill,
        line width=1.05pt, text width=4.8cm, align=center, minimum height=1.25cm, inner sep=5pt
    },
    flow_arr/.style={-{Stealth[length=2.6mm, width=1.9mm]}, line width=1.1pt, draw=black!75}
]
\definecolor{io_fill}{RGB}{243, 245, 249}
\definecolor{io_border}{RGB}{75, 85, 105}
\definecolor{clus_fill}{RGB}{232, 241, 250}
\definecolor{clus_border}{RGB}{43, 92, 143}
\definecolor{peel_fill}{RGB}{231, 244, 242}
\definecolor{peel_border}{RGB}{32, 115, 108}

\node[io_box] (in1) at (0.0, 0.0)
    {\textbf{Inputs}\\Graph $G=(V,E,\{w_e\})$\\Defects $\mathcal{D}$, Boundaries $\mathcal{B}$};

\node[clus_box] (clus1) at (5.5, 0.0)
    {\textbf{Baseline WUF Clustering}\\Alg.~\ref{alg:uf-clustering}: \textsc{ClusterWUF}};

\node[peel_box] (peel1) at (12.0, 0.0)
    {\textbf{Peeling V1: Selective Min-Weight}\\Alg.~\ref{alg:wuf-peeling-v1}: \textsc{PeelTreeV1}\\{\footnotesize (Multi-sink min weight if $b_r^A \land b_r^B$)}};

\node[io_box] (out1) at (18.0, 0.0)
    {\textbf{Final Output}\\Min-Weight Error\\Chain $\mathcal{E}_{D_1}$};

\draw[flow_arr] (in1) -- (clus1);
\draw[flow_arr] (clus1) -- node[above, font=\scriptsize\bfseries]{$(\mathcal{C}_0, F_0)$}
                           node[below, font=\scriptsize]{$\{(b_r^A, b_r^B)\}$} (peel1);
\draw[flow_arr] (peel1) -- node[above, font=\scriptsize\bfseries]{$\mathcal{E}_{D_1}$} (out1);

\end{tikzpicture}%
}
\vspace{2mm}
\caption{Workflow of the first proposed decoder, Decoder~1 ($D_1$; Algorithm~\ref{alg:decoders-d1-d2}). Baseline WUF clustering (Algorithm~\ref{alg:uf-clustering}) grows and merges odd-parity syndrome clusters into the self-satisfied forest $(\mathcal{C}_0, F_0)$, after which Improved Peeling Version~1 (Algorithm~\ref{alg:wuf-peeling-v1}) evaluates all candidate boundary sinks exclusively for boundary-bridging clusters ($b_r^A \land b_r^B$) to output the error chain $\mathcal{E}_{D_1}$ (minimum-weight on the spanning tree of each bridging cluster).}
\label{fig:d1_workflow}
\end{figure*}

\vspace{0mm}
\subsection{Overcoming Over-Locality: Extended Clustering and All-Cluster Minimum-Weight Tree Peeling}
\label{subsec:extended_clustering}
\vspace{2mm}
While Decoder~$D_1$ resolves boundary-sink ambiguity on a fixed cluster forest, it remains constrained by the strict halting rule of baseline WUF clustering (Algorithm~\ref{alg:uf-clustering}). Under circuit-level noise, two-qubit gate faults and hook errors create multi-detector configurations whose constituent defects frequently pair into separate, locally self-satisfied clusters---halting the instant even parity or boundary contact is reached---before discovering lower-weight pairings through adjacent clusters.

\vspace{2mm}
To compare alternative cluster topologies without single-boundary weight bias, we introduce \textbf{Improved Peeling Version~2} (Algorithm~\ref{alg:wuf-peeling-v2}), which evaluates all candidate boundary sinks $\mathcal{B}_r = V_r \cap \mathcal{B}$ for every cluster touching at least one boundary node ($\mathcal{B}_r \neq \emptyset$), guaranteeing the minimum-weight error chain on the spanning tree of each cluster. Across our peeling methods, Version~1 (Algorithm~\ref{alg:wuf-peeling-v1}) guarantees this spanning-tree optimality \emph{only} for boundary-bridging clusters, Version~2 guarantees it for \emph{all} clusters in the forest, and \emph{neither} guarantees the globally minimum-weight matching over the full graph $G$ achieved by exact MWPM.

\vspace{2mm}
\noindent\textbf{All-Node Relay Expansion and Algorithmic State Variables (Algorithm~\ref{alg:wuf-extended-clustering}):}
Because all clusters in $\mathcal{C}_0$ are already self-satisfied at the end of Algorithm~\ref{alg:uf-clustering} ($\mathcal{O} = \emptyset$), odd parity can no longer drive growth. Instead, \textbf{Extended Clustering} (Algorithm~\ref{alg:wuf-extended-clustering}) expands non-maximal baseline clusters according to their cumulative growth-time deficit $(\tau_{\max} - \tau_r)$ relative to $\tau_{\max} = \max_{r \in \mathrm{roots}(\mathcal{C}_0)} \tau_r$, allowing both defect clusters and unclustered neutral singletons to grow simultaneously ($a_e = 2$ along intermediate edges) while retaining only defect-connected components:
\clearpage
\begin{itemize}[itemsep=2pt]
    \item \textbf{Defect-Cluster Indicator ($\delta_r$), Rank ($\operatorname{rank}(r)$), and Freeze Flag ($\phi_r$):} Roots originating from $\mathcal{C}_0$ are tagged $\delta_r = 1$ and neutral singletons $\delta_r = 0$ ($\tau_v = 0$), with $\operatorname{rank}(v) \gets \delta_v$ giving defect roots merge precedence. Root $r_{\max}$ stays stationary, any collision between two defect-carrying clusters ($\delta_{r_u} \land \delta_{r_v} = 1$) immediately freezes the merged component ($\phi_{r_{\text{new}}} \gets \textbf{True}$) to prevent runaway chaining, and components that never merge with a defect cluster ($\delta_r = 0$) are dissolved at termination (Lines~38--39).
    \item \textbf{Static vs.\ Active Boundary Degree ($\partial_r, q_r$):} At initialization (Line~3), $\partial_r$ counts the static external boundary edges (``hairs'') incident to cluster $r$ and $W_r^{\text{int}}$ sums internal edge weights (set to $g_e = w_e$ and marked processed). Unprocessed inter-cluster edges receive residual growth credit $g_e = \min(w_e, g_{r_u}^{\text{res}} + g_{r_v}^{\text{res}})$, where $g_x^{\text{res}} = \max(0, (\tau_x - W_x^{\text{int}})/\max(1, \partial_x))$. Inside the growth loop (Lines~11--16), $q_r \le \partial_r$ tracks the currently active unprocessed external edges of $r \in \mathcal{A}_0$.
    \item \textbf{Dynamic Cost Multiplier ($\kappa_r$), Scaled Clock Rate ($\dot{\tau}_r$), and Layer Cap ($\theta_r, c_r$):} Non-maximal roots advance at rate $\dot{\tau}_r = q_r \cdot \kappa_r$, where $\kappa_r = 1 + \lfloor 2\max(0, 1.2\tau_{\max} - \tau_r)/\tau_{\max} \rfloor$ accelerates lagging clusters, halting once $\tau_r$ reaches $\tau_{\max}$ or newly saturated edges $c_r$ reach the layer cap $\theta_r = \max(1, \lfloor \lambda \partial_r \rfloor)$ ($\lambda = 1.06$). Two-pass updates (Lines~23--36) increment $c_r$ on pre-merge roots before $\textsc{UnionByRank}$ updates pointers.
\end{itemize}

\noindent\textbf{Correctness, Termination, and Pruning Invariants of Algorithm~\ref{alg:wuf-extended-clustering}:}
Algorithm~\ref{alg:wuf-extended-clustering} satisfies three invariants guaranteeing valid syndrome decoding:
(i)~\emph{Finite termination:} Each iteration's step $\Delta$ (Line~19) either saturates and permanently marks at least one active edge processed (Line~24) or advances an active root to $\tau_r = \tau_{\max}$ (removing it from $\mathcal{A}_0$), guaranteeing termination within the explicit $3(|E|+|V|)$ iteration ceiling.
(ii)~\emph{Connectivity and acyclicity under neutral-node pruning:} Edges enter $E_{\mathrm{ext}}$ only when $\textsc{Find}(u) \neq \textsc{Find}(v)$ prior to $\textsc{UnionByRank}$ (Lines~29--32), keeping $E'_{\mathrm{tree}} = (\bigcup_{E_r \in F_0} E_r) \cup E_{\mathrm{ext}}$ a spanning forest. Because $\delta$ propagates monotonically ($\delta_{r_{\mathrm{new}}} \gets \delta_{r_u} \lor \delta_{r_v}$, Line~33), pruning $\delta_{\textsc{Find}(v)} = 0$ components at termination (Lines~38--39) discards only vertex- and edge-disjoint neutral subtrees and cannot disconnect any retained $\delta = 1$ spanning tree.
(iii)~\emph{Syndrome-validity (parity) preservation:} Initial clusters in $\mathcal{C}_0$ are self-satisfied and neutral vertices carry zero defects ($p_v = 0$), so merging with neutral relays leaves parity and boundary-contact status unchanged, while merging two self-satisfied defect clusters yields an even-parity internal cluster ($0 \oplus 0 = 0$) or a boundary-touching cluster, ensuring Algorithm~\ref{alg:wuf-peeling-v2} always returns a valid syndrome-consistent error chain.

\vspace{2mm}
We emphasize that the hyperparameters employed in Algorithm~\ref{alg:wuf-extended-clustering} (such as $\lambda = 1.06$ and the $1.2\tau_{\max}$ factor in $\kappa_r$) represent the best-performing values identified within our explored parameter set rather than globally optimal constants; further tuning conditioned on the noise model, physical error rate $p$, or code distance $d$ may yield additional accuracy gains.

\vspace{2mm}
% ==========================================
% ALGORITHM 4: IMPROVED PEELING (VERSION 2)
% ==========================================
\begin{algorithm}[!htb]
\caption{Weighted Union Find: Improved Peeling Version 2 (\textsc{PeelTreeV2})}
\label{alg:wuf-peeling-v2}
\small
\begin{algorithmic}[1]
\Require Active clusters $\mathcal{C} = \{V_r\}$, spanning trees $F = \{E_r\}$, syndrome defects $\mathcal{D}$, and boundary vertices $\mathcal{B} = \mathcal{B}_A \cup \mathcal{B}_B$
\Ensure Minimum-weight error chains on the spanning tree of each cluster $\mathcal{E} = \{\mathcal{E}_r\}$

\ForAll{clusters $r$ with $E_r \neq \emptyset$}
    \State $\mathcal{B}_r \gets V_r \cap \mathcal{B}$ \Comment{Identify all boundary vertices present in cluster $V_r$}
    \If{$\mathcal{B}_r \neq \emptyset$} \Comment{Cluster touches $\geq 1$ boundary vertex ($A$ or $B$)}
        \ForAll{$t \in \mathcal{B}_r$}
            \State $\mathcal{E}^{(t)} \gets \Call{PeelTree}{V_r, E_r, t}$ \Comment{Invoke \textsc{PeelTree} from Algorithm~\ref{alg:wuf-peeling}}
        \EndFor
        \State $t_r^* \gets \arg\min_{t \in \mathcal{B}_r} \sum_{e \in \mathcal{E}^{(t)}} w_e$ \Comment{Select sink minimizing cluster's spanning-tree chain weight}
        \State $\mathcal{E}_r \gets \mathcal{E}^{(t_r^*)}$
    \Else \Comment{Internal cluster (contains no boundary vertices)}
        \State Select the first leaf vertex $t_r^* \in V_r$ with $\deg_{E_r}(t_r^*) = 1$
        \State $\mathcal{E}_r \gets \Call{PeelTree}{V_r, E_r, t_r^*}$
    \EndIf
\EndFor
\vspace{1mm}

\State \Return $\mathcal{E} = \{\mathcal{E}_r\}$
\end{algorithmic}
\end{algorithm}

% ==========================================
% ALGORITHM 5: EXTENDED CLUSTERING
% ==========================================
\begin{algorithm}[!htb]
\caption{Weighted Union Find: Extended Clustering (\textsc{ExtendedCluster})}
\label{alg:wuf-extended-clustering}
\small
\begin{algorithmic}[1]
\Require Weighted graph $G=(V,E,\{w_e\})$, initial clusters $\mathcal{C}_0=\{V_r\}$, initial spanning trees $F_0=\{E_r\}$, cluster growth times $\{\tau_r\}$ from Algorithm~\ref{alg:uf-clustering}, spatial boundaries $\mathcal{B}=\mathcal{B}_A \cup \mathcal{B}_B$, and layer factor $\lambda = 1.06$
\Ensure Extended clusters $\mathcal{C}'=\{V'_r\}$, extended spanning trees $F'=\{E'_r\}$, and updated boundary flags $\{(b_r^A, b_r^B)\}$

\State Initialize $\forall v \in V$: set $r_v \gets \operatorname{parent}(v) \gets r$ if $v \in V_r \in \mathcal{C}_0$ else $v$; $\delta_v \gets \mathds{1}[v \in \operatorname{roots}(\mathcal{C}_0)]$; $\operatorname{rank}(v) \gets \delta_v$; $\phi_v \gets \textbf{False}$; $c_v \gets 0$; $\tau_v \gets \tau_r$ if $v = r \in \operatorname{roots}(\mathcal{C}_0)$ else $0$
\State Identify reference maximum time $\tau_{\max} \gets \max_{r \in \operatorname{roots}(\mathcal{C}_0)} \tau_r$ and largest cluster root $r_{\max} \gets \arg\max_{r \in \operatorname{roots}(\mathcal{C}_0)} \tau_r$ (if $\tau_{\max} \le 0$, \textbf{return} $\emptyset, \emptyset, \emptyset$)
\State Compute internal weights $W_r^{\text{int}} \gets \sum_{e=(u,v): r_u = r_v = r} w_e$ and static cluster boundary degrees $\partial_r \gets |\{e=(u,v) \in E \mid r_u = r \neq r_v\}|$
\State Initialize edge growth $\forall e=(u,v) \in E$: if $r_u = r_v$, set $g_e \gets w_e$ and mark $e$ processed; else set $g_e \gets \min\left(w_e, \sum_{x \in \{r_u, r_v\}} \max\left(0, \frac{\tau_x - W_x^{\text{int}}}{\max(1, \partial_x)}\right)\right)$ and mark $e$ unprocessed
\ForAll{roots $r \in V$ with $\operatorname{parent}(r) = r$} \Comment{Initialize dynamic cost multiplier $\kappa_r$ and boundary-layer cap $\theta_r$}
    \State $\kappa_r \gets 1 + \left\lfloor \frac{2 \cdot \max(0, 1.2\tau_{\max} - \tau_r)}{\tau_{\max}} \right\rfloor$; \quad $\theta_r \gets \max(1, \lfloor \lambda \partial_r \rfloor)$
\EndFor
\State Initialize $E_{\text{ext}} \gets \emptyset$; \quad $\varepsilon \gets 10^{-9}$
\While{\textbf{True}} \Comment{Bounded by maximum iteration ceiling $3(|E|+|V|)$}
    \State Identify candidate roots $\mathcal{A}_0 \gets \{r \mid \operatorname{parent}(r) = r \land r \neq r_{\max} \land \neg\phi_r \land \tau_r < \tau_{\max} - \varepsilon \land c_r < \theta_r\}$
    \State $a_e \gets 0 \,\, \forall e \in E$; \quad $q_r \gets 0 \,\, \forall r \in \mathcal{A}_0$ \Comment{$q_r \le \partial_r$: currently active boundary edges of cluster $r$}
    \ForAll{$r \in \mathcal{A}_0$ and $u \in V_r$}
        \ForAll{unprocessed $e=(u,v) \in \operatorname{adj}(u)$ with $\Call{Find}{v} \neq r$}
            \State $a_e \gets a_e + 1$; \quad $q_r \gets q_r + 1$
        \EndFor
    \EndFor
    \State $\mathcal{A} \gets \{r \in \mathcal{A}_0 \mid q_r > 0\}$; \quad \textbf{if} $\mathcal{A} = \emptyset$ \textbf{then break}
    \State $\dot{\tau}_r \gets q_r \cdot \kappa_r \,\, \forall r \in \mathcal{A}$ \Comment{Scaled cluster clock rates}
    \State $\Delta \gets \max\left(0, \min\left(\min_{e:a_e>0} \frac{w_e - g_e}{a_e}, \min_{r \in \mathcal{A} : \dot{\tau}_r > 0} \frac{\tau_{\max} - \tau_r}{\dot{\tau}_r}\right)\right)$ \Comment{Jump to next edge saturation or $\tau_{\max}$ cap}
    \State \textbf{for all} $e \in E$ \textbf{with} $a_e > 0$ \textbf{do} $g_e \gets \min(g_e + \Delta a_e, w_e)$
    \State \textbf{for all} $r \in \mathcal{A}$ \textbf{do} $\tau_r \gets \min(\tau_r + \Delta \dot{\tau}_r, \tau_{\max})$
    \State $E_{\text{sat}} \gets \emptyset$
    \ForAll{unprocessed $e=(u,v) \in E$ \textbf{with} $a_e > 0 \land g_e \ge w_e - \varepsilon$} \Comment{Pass 1: Record saturations \& edge counts}
        \State Mark $e$ as processed; \quad $E_{\text{sat}} \gets E_{\text{sat}} \cup \{e\}$
        \State \textbf{if} $\Call{Find}{u} \in \mathcal{A}$ \textbf{then} $c_{\Call{Find}{u}} \gets c_{\Call{Find}{u}} + 1$; \quad \textbf{if} $\Call{Find}{v} \in \mathcal{A}$ \textbf{then} $c_{\Call{Find}{v}} \gets c_{\Call{Find}{v}} + 1$
    \EndFor
    \ForAll{$e=(u,v) \in E_{\text{sat}}$} \Comment{Pass 2: Merge saturated components by cluster rank}
        \State $r_u \gets \Call{Find}{u}$, \quad $r_v \gets \Call{Find}{v}$
        \If{$r_u \neq r_v$}
            \State Let $r_{\text{def}} \gets r_u$ \textbf{if} $\delta_{r_u} = 1$ \textbf{else} $r_v$; \quad $\tilde{c} \gets \max(c_{r_u}, c_{r_v})$
            \State $(\tilde{\tau}, \tilde{\theta}, \tilde{\kappa}) \gets (\max(\tau_{r_u}, \tau_{r_v}), \max(\theta_{r_u}, \theta_{r_v}), \min(\kappa_{r_u}, \kappa_{r_v}))$ \textbf{if} $(\delta_{r_u} \land \delta_{r_v})$ \textbf{else} $(\tau_{r_{\text{def}}}, \theta_{r_{\text{def}}}, \kappa_{r_{\text{def}}})$
            \State Merge $r_{\text{new}} \gets \Call{UnionByRank}{r_u, r_v}$ and set $E_{\text{ext}} \gets E_{\text{ext}} \cup \{e\}$
            \State $\delta_{r_{\text{new}}} \gets \delta_{r_u} \lor \delta_{r_v}$; \quad \textbf{if} $\delta_{r_u} \land \delta_{r_v}$ \textbf{then} $\phi_{r_{\text{new}}} \gets \phi_{r_u} \gets \phi_{r_v} \gets \textbf{True}$ \Comment{Freeze upon defect-cluster collision}
            \State $(\tau_{r_{\text{new}}}, \theta_{r_{\text{new}}}, \kappa_{r_{\text{new}}}, c_{r_{\text{new}}}) \gets (\tilde{\tau}, \tilde{\theta}, \tilde{\kappa}, \tilde{c})$
        \EndIf
    \EndFor
\EndWhile
\State Prune non-defect components: $\forall v \in V$, set $r_v \gets \Call{Find}{v}$ \textbf{if} $\delta_{\Call{Find}{v}} = 1$ \textbf{else} $v$
\State Filter $E_{\text{ext}} \gets \{e=(u,v) \in E_{\text{ext}} \mid \delta_{\Call{Find}{u}} = 1\}$ and combine forest $E'_{\text{tree}} \gets \left(\bigcup_{E_r \in F_0} E_r\right) \cup E_{\text{ext}}$
\State Extract non-trivial clusters $\mathcal{C}' = \{V'_r\}$, spanning trees $F' = \{E'_r\}$, and boundary flags $\{(b_r^A, b_r^B)\}$
\State \Return $\mathcal{C}', F', \{(b_r^A, b_r^B)\}$
\end{algorithmic}
\end{algorithm}
\clearpage
\FloatBarrier

\subsection{Second Proposed Decoder ($D_2$): Resolving the ``Bliss Point'' via Dual-Path Selection}
\label{subsec:decoder_d2}

\noindent\textbf{The ``Bliss Point of Growth'' Dilemma:} In Extended Clustering (Algorithm~\ref{alg:wuf-extended-clustering}), the ideal extent of cluster expansion depends heavily on instance-specific factors including the physical error probability $p$, syndrome defect cardinality $|\mathcal{D}|$, local cluster geometry, and code distance $d$. Consequently, any fixed set of expansion parameters almost always misses the per-shot ``bliss point of growth'':
\vspace{-1mm}
\begin{itemize}
    \item \textbf{Under-growing} leaves separated clusters disconnected, reducing the decoder to standard WUF with no LER gain.
    \item \textbf{Over-growing} merges unrelated clusters across the lattice, destroying the locality and topological protection that make WUF effective.
\end{itemize}

\noindent\textbf{Dual-Path Minimum-Weight Selection:} To dynamically capture the bliss point on every shot without risking destructive over-growth, we introduce a two-branch selection architecture: we evaluate \textit{both} the baseline WUF cluster forest $(\mathcal{C}_0, F_0)$ and the extended cluster forest $(\mathcal{C}', F')$, extract the minimum-weight error chains from each, and select the error chain with the lower total weight.

\vspace{2 mm}
\noindent\textbf{Why Peeling Version 2 (Algorithm~\ref{alg:wuf-peeling-v2}) is Essential for $D_2$:} When selecting between the baseline error chain $\mathcal{E}_{\text{base}}$ and the extended error chain $\mathcal{E}_{\text{ext}}$, one could peel both cluster forests using either Algorithm~\ref{alg:wuf-peeling-v1} (Version 1, yielding the ablation variant \textsc{Dual-Path V1} / \textsc{Combined Min1}) or Algorithm~\ref{alg:wuf-peeling-v2} (Version 2, which evaluates all boundary nodes for \textit{any} cluster touching at least one boundary node, $\mathcal{B}_r = V_r \cap \mathcal{B} \neq \emptyset$). Although Algorithms~\ref{alg:wuf-peeling-v1} and \ref{alg:wuf-peeling-v2} are topologically equivalent and produce the exact same LER when applied to a \textit{single} cluster forest, they behave very differently when comparing \textit{two distinct cluster topologies}. Because Algorithm~\ref{alg:wuf-peeling-v1} picks an arbitrary boundary sink for single-boundary clusters touching multiple boundary vertices, it can return a non-minimal chain weight for a cluster, artificially inflating $\sum w_e$ and biasing the weight comparison between the baseline and extended paths.

\begin{figure*}[!htb]
\centering
\resizebox{0.98\textwidth}{!}{%
\begin{tikzpicture}[
    font=\sffamily\small,
    io_box/.style={
        rectangle, rounded corners=3pt, draw=io_border, fill=io_fill,
        line width=1.05pt, text width=3.1cm, align=center, minimum height=1.35cm, inner sep=5pt
    },
    clus_box/.style={
        rectangle, rounded corners=3pt, draw=clus_border, fill=clus_fill,
        line width=1.05pt, text width=4.4cm, align=center, minimum height=1.35cm, inner sep=5pt
    },
    peel_box/.style={
        rectangle, rounded corners=3pt, draw=peel_border, fill=peel_fill,
        line width=1.05pt, text width=4.6cm, align=center, minimum height=1.35cm, inner sep=5pt
    },
    sel_box/.style={
        rectangle, rounded corners=3pt, draw=sel_border, fill=sel_fill,
        line width=1.15pt, text width=4.2cm, align=center, minimum height=1.55cm, inner sep=5pt
    },
    flow_arr/.style={-{Stealth[length=2.6mm, width=1.9mm]}, line width=1.1pt, draw=black!75},
    help_arr/.style={-{Stealth[length=2.4mm, width=1.8mm]}, line width=1.05pt, draw=black!65, dotted}
]
\definecolor{io_fill}{RGB}{243, 245, 249}
\definecolor{io_border}{RGB}{75, 85, 105}
\definecolor{clus_fill}{RGB}{232, 241, 250}
\definecolor{clus_border}{RGB}{43, 92, 143}
\definecolor{peel_fill}{RGB}{231, 244, 242}
\definecolor{peel_border}{RGB}{32, 115, 108}
\definecolor{sel_fill}{RGB}{237, 235, 248}
\definecolor{sel_border}{RGB}{65, 55, 130}

% Vertically centered Input node
\node[io_box] (in2) at (0.0, 0.0)
    {\textbf{Inputs}\\Graph $G=(V,E,\{w_e\})$\\Defects $\mathcal{D}$, Boundaries $\mathcal{B}$};

% Top Path (Path 1: Baseline Branch)
\node[clus_box] (t_clus) at (5.3, 1.55)
    {\textbf{Path 1: Baseline Clustering}\\Alg.~\ref{alg:uf-clustering}: \textsc{ClusterWUF}};

\node[peel_box] (t_peel) at (11.6, 1.55)
    {\textbf{Peeling V2: Path 1}\\\textbf{Min-Weight Error Chain}\\Alg.~\ref{alg:wuf-peeling-v2}: \textsc{PeelTreeV2}};

% Bottom Path (Path 2: Extended Branch)
\node[clus_box] (b_clus) at (5.3, -1.55)
    {\textbf{Path 2: Extended Clustering}\\Alg.~\ref{alg:uf-clustering} + Alg.~\ref{alg:wuf-extended-clustering}:\\ \textsc{ExtendedCluster}};

\node[peel_box] (b_peel) at (11.6, -1.55)
    {\textbf{Peeling V2: Path 2}\\\textbf{Min-Weight Error Chain}\\Alg.~\ref{alg:wuf-peeling-v2}: \textsc{PeelTreeV2}};

% Vertically centered Min-Weight Selector and Final Output
\node[sel_box] (sel2) at (18.0, 0.0)
    {\textbf{Dual-Path Min-Weight Selector}\\Alg.~\ref{alg:decoders-d1-d2}: $\displaystyle\arg\min_{\mathcal{E} \in \{\mathcal{E}_{\mathrm{base}}, \mathcal{E}_{\mathrm{ext}}\}} \sum_{e \in \mathcal{E}} w_e$};

\node[io_box] (out2) at (23.1, 0.0)
    {\textbf{Final Output}\\Lower-Weight\\Error Chain $\mathcal{E}_{D_2}$};

% Main flow from Inputs to Path 1 (solid) and helper input to Path 2 (dotted)
\draw[flow_arr] (in2.east) -- ++(0.65,0) |- (t_clus.west);
\draw[help_arr] (in2.east) -- ++(0.45,0) |- node[below, font=\scriptsize]{$G, \{w_e\}, \mathcal{B}$} (b_clus.west);

\draw[flow_arr] (t_clus.south) -- node[right, font=\scriptsize\bfseries]{$(\mathcal{C}_0, F_0, \{\tau_r\})$} (b_clus.north);

% Clustering to Peeling arrows (solid main flow)
\draw[flow_arr] (t_clus) -- node[above, font=\scriptsize\bfseries]{$(\mathcal{C}_0, F_0)$} (t_peel);
\draw[flow_arr] (b_clus) -- node[above, font=\scriptsize\bfseries]{$(\mathcal{C}', F')$} (b_peel);

% Peeling to Selector arrows (solid main flow)
\draw[flow_arr] (t_peel.east) -- ++(0.95,0)
    node[midway, above, font=\scriptsize\bfseries]{$\mathcal{E}_{\mathrm{base}}$}
    |- ([yshift=3.5mm]sel2.west);

\draw[flow_arr] (b_peel.east) -- ++(0.95,0)
    node[midway, below, font=\scriptsize\bfseries]{$\mathcal{E}_{\mathrm{ext}}$}
    |- ([yshift=-3.5mm]sel2.west);

% Final Output arrow (solid main flow)
\draw[flow_arr] (sel2) -- node[above, font=\scriptsize\bfseries]{$\mathcal{E}_{D_2}$} (out2);

\end{tikzpicture}%
}
\caption{Dual-path workflow of the second proposed decoder, Decoder~2 ($D_2$; Algorithm~\ref{alg:decoders-d1-d2}). Solid arrows denote the primary data flow and dotted arrows denote auxiliary/helper inputs required by the algorithm. Path~1 (top) executes baseline WUF clustering (Algorithm~\ref{alg:uf-clustering}) and extracts the baseline minimum-weight error chain $\mathcal{E}_{\mathrm{base}}$ via Improved Peeling Version~2 (Algorithm~\ref{alg:wuf-peeling-v2}). Path~2 (bottom) feeds the baseline clustering output $(\mathcal{C}_0, F_0, \{\tau_r\})$ directly into a continuous extended clustering stage (Algorithm~\ref{alg:wuf-extended-clustering})---assisted by the underlying graph and edge weights ($G, \{w_e\}, \mathcal{B}$) from the initial inputs---and extracts the extended minimum-weight error chain $\mathcal{E}_{\mathrm{ext}}$ via Improved Peeling Version~2. The dual-path minimum-weight selector (right) compares $\mathcal{E}_{\mathrm{base}}$ and $\mathcal{E}_{\mathrm{ext}}$ and outputs the error chain $\mathcal{E}_{D_2}$ with the lower total edge weight $\sum_{e \in \mathcal{E}} w_e$.}
\label{fig:d2_workflow}
\end{figure*}
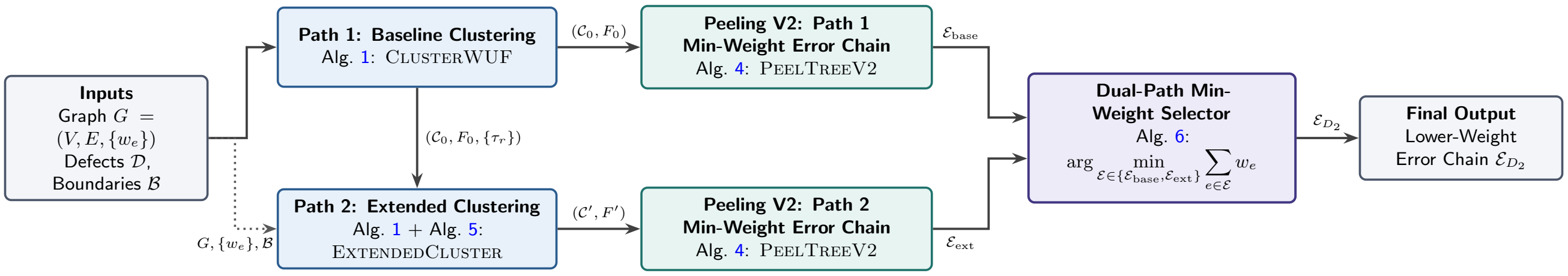

\vspace{2 mm}
By contrast, \textbf{Algorithm~\ref{alg:wuf-peeling-v2}} guarantees the minimum-weight error chain on the spanning tree of every boundary-touching cluster prior to comparison (while still operating within each cluster's spanning tree rather than solving global MWPM on $G$). Empirical results confirm that using Algorithm~\ref{alg:wuf-peeling-v2} for this dual-path comparison achieves up to $\approx 2\times$ greater logarithmic gap closure than Algorithm~\ref{alg:wuf-peeling-v1} at $d=13$ in the near-threshold regime (and consistently outperforms it at $d=13$ across all evaluated noise regimes). Thus, as illustrated in Fig.~\ref{fig:d2_workflow}, our second proposed decoder, \textbf{Decoder 2 ($D_2$)}, is formally defined in Algorithm~\ref{alg:decoders-d1-d2} as executing:
\begin{enumerate}
    \item Collect the all-cluster minimum-weight spanning-tree error chain $\mathcal{E}_{\text{base}}$ from baseline clustering (\textbf{Algorithm~\ref{alg:uf-clustering} + Algorithm~\ref{alg:wuf-peeling-v2}}).
    \item Collect the all-cluster minimum-weight spanning-tree error chain $\mathcal{E}_{\text{ext}}$ from extended clustering (\textbf{Algorithm~\ref{alg:uf-clustering} + Algorithm~\ref{alg:wuf-extended-clustering} + Algorithm~\ref{alg:wuf-peeling-v2}}).
    \item Select and return the error chain with the lower total edge weight between Step 1 and Step 2.
\end{enumerate}

\noindent\textbf{Empirical Verification of Single-Forest Invariance and Distance Scaling of Bridge Clusters:}
We explicitly verified in simulation that applying Algorithm~\ref{alg:wuf-peeling-v2} (\textsc{PeelTreeV2}) directly to the single baseline cluster forest $(\mathcal{C}_0, F_0)$ produces the \emph{exact same} logical error rate across all $(d,p)$ points as $D_1$ (which applies \textsc{PeelTreeV1} only to bridging clusters $b_r^A \land b_r^B$). This confirms experimentally that changing boundary sinks on single-boundary clusters alters only the local chain weight $\sum w_e$ without ever flipping the logical observable, whereas only boundary-bridging clusters ($b_r^A \land b_r^B$) can alter the logical coset. Crucially, this topological property also explains why the relative MWPM-gap closure $\overline{\eta}_{D_i}(d)$ gradually decreases as the code distance $d$ increases for \emph{both} $D_1$ and $D_2$ (even under dual-path minimum-weight selection in the idealized deep sub-threshold phenomenological regime): for $D_2$'s extended path $\mathcal{E}_{\text{ext}}$ to correct a logical failure made by $\mathcal{E}_{\text{base}}$, secondary expansion in Algorithm~\ref{alg:wuf-extended-clustering} must merge separated defect clusters into an extended cluster that bridges both opposing boundaries ($b_r^A \land b_r^B$) and routes the net defect parity to the opposite boundary. Because syndrome clusters become sparser relative to the lattice width $d$ as code distance increases while secondary expansion remains locally bounded, the fraction of shots forming opposing-boundary bridge clusters naturally diminishes with $d$.

% ==========================================
% ALGORITHM 6: DECODER PIPELINES D1 AND D2
% ==========================================
\begin{algorithm}[!htb]
\caption{Proposed Decoding Pipelines: Decoder $D_1$ and Decoder $D_2$}
\label{alg:decoders-d1-d2}
\small
\begin{algorithmic}[1]
\Require Weighted graph $G=(V,E,\{w_e\})$, defects $\mathcal{D}$, spatial boundaries $\mathcal{B}=\mathcal{B}_A \cup \mathcal{B}_B$, and layer factor $\lambda = 1.06$
\Ensure Final physical error chain $\mathcal{E}_{\text{final}}$

\Function{DecoderD1}{$G, \mathcal{D}, \mathcal{B}$} \Comment{First Proposed Decoder ($D_1$)}
    \State $\mathcal{C}_0, F_0, \{(b_r^A, b_r^B)\}, \text{--}, \text{--} \gets \Call{ClusterWUF}{G, \mathcal{D}, \mathcal{B}}$ \Comment{Algorithm~\ref{alg:uf-clustering}}
    \State $\mathcal{E}_{D_1} \gets \Call{PeelTreeV1}{\mathcal{C}_0, F_0, \mathcal{D}, \mathcal{B}, \{(b_r^A, b_r^B)\}}$ \Comment{Algorithm~\ref{alg:wuf-peeling-v1}}
    \State \Return $\mathcal{E}_{D_1}$
\EndFunction
\vspace{1.5mm}

\Function{DecoderD2}{$G, \mathcal{D}, \mathcal{B}, \lambda$} \Comment{Second Proposed Decoder ($D_2$)}
    \State $\mathcal{C}_0, F_0, \text{--}, \text{--}, \{\tau_r\} \gets \Call{ClusterWUF}{G, \mathcal{D}, \mathcal{B}}$ \Comment{Algorithm~\ref{alg:uf-clustering}}
    \State $\mathcal{E}_{\text{base}} \gets \Call{PeelTreeV2}{\mathcal{C}_0, F_0, \mathcal{D}, \mathcal{B}}$ \Comment{Step 1: Baseline min-weight chain (Alg.~\ref{alg:wuf-peeling-v2})}
    \State $\mathcal{C}', F', \text{--} \gets \Call{ExtendedCluster}{G, \mathcal{C}_0, F_0, \{\tau_r\}, \mathcal{B}, \lambda}$ \Comment{Alg.~\ref{alg:wuf-extended-clustering}}
    \State $\mathcal{E}_{\text{ext}} \gets \Call{PeelTreeV2}{\mathcal{C}', F', \mathcal{D}, \mathcal{B}}$ \Comment{Step 2: Extended min-weight chain (Alg.~\ref{alg:wuf-peeling-v2})}
    \State $\mathcal{E}_{D_2} \gets \arg\min_{\mathcal{E} \in \{\mathcal{E}_{\text{base}}, \mathcal{E}_{\text{ext}}\}} \sum_{e \in \mathcal{E}} w_e$ \Comment{Step 3: Select minimum total weight chain}
    \State \Return $\mathcal{E}_{D_2}$
\EndFunction
\end{algorithmic}
\end{algorithm}

\FloatBarrier

\subsection{Comparison with MWPM and Logarithmic Relative Improvement}
\label{subsec:relative_improvement}

The baseline Weighted Union-Find (WUF) decoder provides a computationally efficient, local approximation to Minimum-Weight Perfect Matching (MWPM). We evaluate both proposed decoders, $D_1$ and $D_2$, against WUF and MWPM to quantify their improvements in logical error rate (LER), focusing primarily on realistic circuit-level depolarizing noise in the main text and presenting idealized phenomenological noise as a supplementary case study in Appendix~\ref{app:phenom_case_study}.

\vspace{1.5 mm}
Since logical error rates vary across several orders of magnitude with code distance $d$ and physical error probability $p$, raw linear percentage differences distort performance comparisons across error regimes. We therefore define the \emph{logarithmic MWPM-gap closure} $\eta_{D_i}(d,p)$ for each evaluated decoder $D_i$:
\begin{equation}
\label{eq:rel_improvement}
\eta_{D_i}(d,p) =
\frac{
    \log_{10}\!\left(\mathrm{LER}_{D_i}(d,p)\right)
    -
    \log_{10}\!\left(\mathrm{LER}_{\mathrm{WUF}}(d,p)\right)
}{
    \log_{10}\!\left(\mathrm{LER}_{\mathrm{MWPM}}(d,p)\right)
    -
    \log_{10}\!\left(\mathrm{LER}_{\mathrm{WUF}}(d,p)\right)
}
\times 100\%.
\end{equation}
Here, $\mathrm{LER}_{D_i}(d,p)$, $\mathrm{LER}_{\mathrm{WUF}}(d,p)$, and $\mathrm{LER}_{\mathrm{MWPM}}(d,p)$ denote the logical error rates of the corresponding decoders at code distance $d$ and physical error probability $p$. By construction, $\eta_{D_i}(d,p)=0\%$ indicates baseline WUF accuracy, $\eta_{D_i}(d,p)=100\%$ indicates exact MWPM accuracy, and $\eta_{D_i}(d,p) < 0\%$ indicates an accuracy degradation relative to baseline WUF; at the smallest distance $d=3$, values exceeding $100\%$ can occur when a decoder achieves a lower LER than PyMatching MWPM due to degenerate minimum-weight tie-breaking. To summarize performance across a swept set of physical error probabilities $\mathcal{P}$, we compute the distance-averaged logarithmic gap closure:
\begin{equation}
\label{eq:mean_rel_improvement}
\overline{\eta}_{D_i}(d)
=
\frac{1}{|\mathcal{P}|}
\sum_{p \in \mathcal{P}}
\eta_{D_i}(d,p).
\end{equation}
\clearpage
\noindent\textbf{Evaluated Code Distances and Finite-Size Threshold Estimation:}
All simulations evaluate odd code distances $d \in \{3, 5, 7, 9, 11, 13\}$ over $r = d$ rounds, corresponding to total space-time detector counts
\begin{equation}
    N = |V_{\mathrm{det}}| = \frac{(d + 1)(d^2 - 1)}{2} \in \{16, 72, 192, 400, 720, 1176\}.
    \label{eq:total_detectors}
\end{equation}
To avoid small-lattice boundary saturation at $d=3$ ($N=16$), all multi-line threshold crossings and standard finite-size workload fits throughout Section~\ref{sec:results} and Appendix~\ref{app:phenom_case_study} are computed over $d \ge 5$ ($N \in [72, 1176]$). Specifically, across each adjacent interval $[p_i, p_{i+1}]$ containing a pairwise crossing, we linearly interpolate each curve in $\log_{10}(\mathrm{LER})$ space and solve analytically for $p_{\mathrm{th}}$ minimizing the RMS vertical spread across the five $d \ge 5$ curves. The threshold error rate $\mathrm{LER}_{\mathrm{th}}$ is their geometric mean at $p_{\mathrm{th}}$ (reported with the min--max envelope of interpolated $95\%$ Wilson bounds~\cite{wilson1927probable}), alongside the min--max \emph{pairwise range} across all $\binom{5}{2} = 10$ pairwise crossings. Throughout, $p_{\mathrm{th}}$ denotes a finite-size crossing estimate rather than an asymptotic ($d \to \infty$) threshold.

\FloatBarrier

\subsection{Empirical Runtime and Peeling-Work Analysis Methodology}
\label{subsec:runtime_analysis}

Rather than measuring wall-clock CPU execution time---which is sensitive to operating-system scheduling, memory-cache effects, and software language overhead---we characterize the computational complexity of the proposed decoders by directly counting the exact graph-traversal peeling workload $W_{\mathrm{peel}}$ (the total number of tree-node peeling operations executed across all active clusters in a shot) as a function of the decoding problem size. Since both $D_1$ and $D_2$ retain the baseline WUF clustering phase (Algorithm~\ref{alg:uf-clustering}), their additional complexity arises from multi-pass boundary peeling in $D_1$ and extended clustering plus dual-forest peeling in $D_2$.

\vspace{1.5 mm}
\noindent\textbf{Decoder-Specific Peeling-Work Definitions:} For any cluster forest $\mathcal{C}$, let $n_i = |V_i| > 1$ denote the size of cluster $i \in \mathcal{C}$, and let $b_i = |V_i \cap \mathcal{B}|$ denote the number of boundary vertices in $V_i$. Because the three decoders apply different boundary-root evaluation rules during tree peeling, their per-shot peeling workloads are defined distinctly as follows:
\begin{enumerate}
    \item \textbf{Baseline WUF (Algorithm~\ref{alg:uf-clustering} + Algorithm~\ref{alg:wuf-peeling}):} Every non-trivial cluster $i \in \mathcal{C}_0$ is peeled exactly once toward a single arbitrary root ($m_i = 1$), so the peeling workload equals the active syndrome volume:
    \begin{equation}
        W_{\mathrm{peel}}^{\mathrm{WUF}} = \sum_{i \in \mathcal{C}_0} n_i = N_{\mathrm{active}}^{(0)}.
        \label{eq:w_peel_wuf}
    \end{equation}
    \item \textbf{First Proposed Decoder $D_1$ (Algorithm~\ref{alg:uf-clustering} + Algorithm~\ref{alg:wuf-peeling-v1}):} Multi-pass peeling is triggered \emph{exclusively} for the subset of clusters $\mathcal{C}_0^{\mathrm{bridge}} = \{i \in \mathcal{C}_0 \mid b_i^A \land b_i^B\}$ that bridge both opposing spatial boundaries, evaluating all $b_i$ boundary roots, while all remaining clusters $j \in \mathcal{C}_0 \setminus \mathcal{C}_0^{\mathrm{bridge}}$ execute a single pass:
    \begin{equation}
        W_{\mathrm{peel}}^{D_1} = \sum_{i \in \mathcal{C}_0^{\mathrm{bridge}}} n_i \max(1, b_i) + \sum_{j \in \mathcal{C}_0 \setminus \mathcal{C}_0^{\mathrm{bridge}}} n_j.
        \label{eq:w_peel_d1}
    \end{equation}
    \item \textbf{Extended UF and Second Proposed Decoder $D_2$ (Algorithm~\ref{alg:decoders-d1-d2}):} Peeling Version~2 (Algorithm~\ref{alg:wuf-peeling-v2}) evaluates all $b_i$ candidate boundary roots for \emph{any} cluster contacting at least one boundary vertex ($b_i \ge 1$). On the extended cluster forest $\mathcal{C}'$ (with active volume $N_{\mathrm{active}} = \sum_{i \in \mathcal{C}'} n_i$), the extended peeling workload is
    \begin{equation}
        W_{\mathrm{peel}}^{\mathrm{Ext}} = \sum_{i \in \mathcal{C}'} n_i \max(1, b_i).
        \label{eq:w_peel_ext}
    \end{equation}

    Because $D_2$ evaluates Peeling Version~2 on both $\mathcal{C}_0$ and $\mathcal{C}'$, its total dual-path peeling workload is $W_{\mathrm{peel}}^{D_2} = W_{\mathrm{peel}}^{\mathrm{base,V2}} + W_{\mathrm{peel}}^{\mathrm{Ext}} = \Theta(W_{\mathrm{peel}}^{\mathrm{Ext}})$.
\end{enumerate}

\noindent\textbf{Tail Quantiles, Fitting Procedure, and Finite-Size Scope:}
To characterize worst-case peeling workloads under rare syndrome bursts, we simulate $M = 10^7$ shots per $(d,p)$ pair and compute the Conditional Tail Expectation ($\mathrm{CTE}_q$) over the top $k = qM$ largest-workload shots for the Mean ($q = 100\%$) and tail fractions $q \in \{5.0\%, 1.0\%, 0.1\%, 0.01\%\}$ ($P_{95}$ to $P_{99.99}$), using Top $0.1\%$ ($P_{99.9}$, $k = 10^4$) as our primary benchmark. Averaging over discrete cluster-shell quantization~\cite{liyanage2024fpga, das2022lilliput, vittal2023astrea}, we fit finite-size log--log power laws via ordinary least squares (OLS) over $d \ge 5$ ($\mathrm{df} = 3$):
\begin{align}
    W_{\mathrm{peel}}(N \mid p) &\propto N^{\alpha(p)} \quad \Longleftrightarrow \quad \log_{10} W_{\mathrm{peel}} = \alpha(p) \log_{10} N + c_1(p), \label{eq:scaling_total_detectors} \\
    W_{\mathrm{peel}}(N_{\mathrm{active}}) &\propto N_{\mathrm{active}}^{\gamma_{\mathrm{glob}}} \quad \Longleftrightarrow \quad \log_{10} W_{\mathrm{peel}} = \gamma_{\mathrm{glob}} \log_{10} N_{\mathrm{active}} + c_2. \label{eq:scaling_active_nodes}
\end{align}
Fixed-$p$ fits achieve $R^2_{\min} \ge 0.994$ across all standard $d \ge 5$ circuit-level and near-threshold phenomenological regimes (Tables~\ref{tab:empirical_runtime_scaling}, \ref{tab:empirical_runtime_scaling_sub_th}, and \ref{tab:pheno_runtime_scaling_near_pth}) and $R^2_{\min} \ge 0.980$ for $P_{99.9}$ and broader tiers under deep sub-threshold phenomenological noise (Table~\ref{tab:pheno_runtime_scaling_sub_pth}). Tables report per-$p$ extrema $[\alpha_{\min}, \alpha_{\max}]$ and $[\gamma_{\min}, \gamma_{\max}]$, pooled $\gamma_{\mathrm{glob}}$, and a $d \ge 3$ sensitivity row for $P_{99.9}$. Panel~(d) of Figs.~\ref{fig:runtime_scaling_main}--\ref{fig:runtime_scaling_circuit_sub_th} and \ref{fig:pheno_runtime_near_pth}--\ref{fig:pheno_runtime_sub_pth} plots $\alpha(p) \pm 1\,\mathrm{SE}$ ($95\%$ Student-$t$ CI is $\pm 3.182\,\mathrm{SE}$) with linear trendlines as visual guides, while pooled $\alpha_{\mathrm{glob}}$ in Panels~(a)--(b) is a window-averaged summary across all $5 \times |\mathcal{P}|$ $(d,p)$ points (whose lower $R^2$ reflects $p$-dependent vertical shifts rather than poor fixed-$p$ linearity).

\vspace{3mm}
Two scope boundaries apply throughout: (i)~$W_{\mathrm{peel}}$ counts \emph{spanning-tree peeling operations only}---excluding clustering edge traversals in Algorithms~\ref{alg:uf-clustering} and \ref{alg:wuf-extended-clustering}---and extended-branch plots track $W_{\mathrm{peel}}^{\mathrm{Ext}}$ (omitting the smaller baseline Peeling~V2 pass $W_{\mathrm{peel}}^{\mathrm{base,V2}} \le W_{\mathrm{peel}}^{\mathrm{Ext}}$); (ii)~because fits span five near-term distances ($d \in [5, 13]$), all exponents are \emph{finite-size effective exponents} rather than asymptotic ($d \to \infty$) complexity laws. Since $\mathrm{CTE}_q(W_{\mathrm{peel}}) \ge \mathbb{E}[W_{\mathrm{peel}}]$ and $W_{\mathrm{peel}}^{D_1} \ge N_{\mathrm{active}}^{(0)} = \Omega(N)$ at fixed $p > 0$, sub-linear $D_1$ tail slopes ($\alpha < 1$) are pre-asymptotic finite-size effects (small-$d$ fluctuations and boundary bridges inflating the $d=5$ tail), while the extended branch's near-linear $P_{99.9}$ slope coexists with super-linear Mean scaling ($\alpha \in [1.23, 1.72]$) and should not be extrapolated beyond $d=13$.

\FloatBarrier

% ============================================================================
% SECTION 4: RESULTS (CIRCUIT-LEVEL NOISE FOCUS)
% ============================================================================
\section{Experimental Results and Complexity Analysis}
\label{sec:results}

We benchmark $D_1$, $D_2$, and two ablation variants---unconditional \textbf{Extended UF} (Algorithm~\ref{alg:wuf-extended-clustering} + Peeling~V2) and \textbf{Dual-Path V1} (dual-path selection with Peeling~V1)---against baseline WUF and exact MWPM (PyMatching~2~\cite{higgott2023sparse}) on Stim-generated circuits~\cite{gidney2021stim}. This section presents realistic circuit-level depolarizing noise across two sweeps: \emph{near-threshold} ($12$ points, $p \in [0.45\%, 0.825\%]$, $M = 10^6$ shots per point) and \emph{deep sub-threshold} ($5$ points, $p \in [0.205\%, 0.425\%]$, $M = 10^8$ shots per point), plus $M = 10^7$-shot peeling-workload sweeps for both regimes. Idealized phenomenological noise is provided in Appendix~\ref{app:phenom_case_study}. Distance and fitting conventions follow Sections~\ref{subsec:relative_improvement}--\ref{subsec:runtime_analysis}. All decoders are evaluated on the exact same sampled syndrome shots at each $(d, p)$ point (paired Monte Carlo evaluation).

\subsection{Near-Threshold Logical Error Rate and Threshold}
\label{subsec:results_circuit}

\begin{figure*}[!htb]
    \centering
    \includegraphics[width=0.96\textwidth]{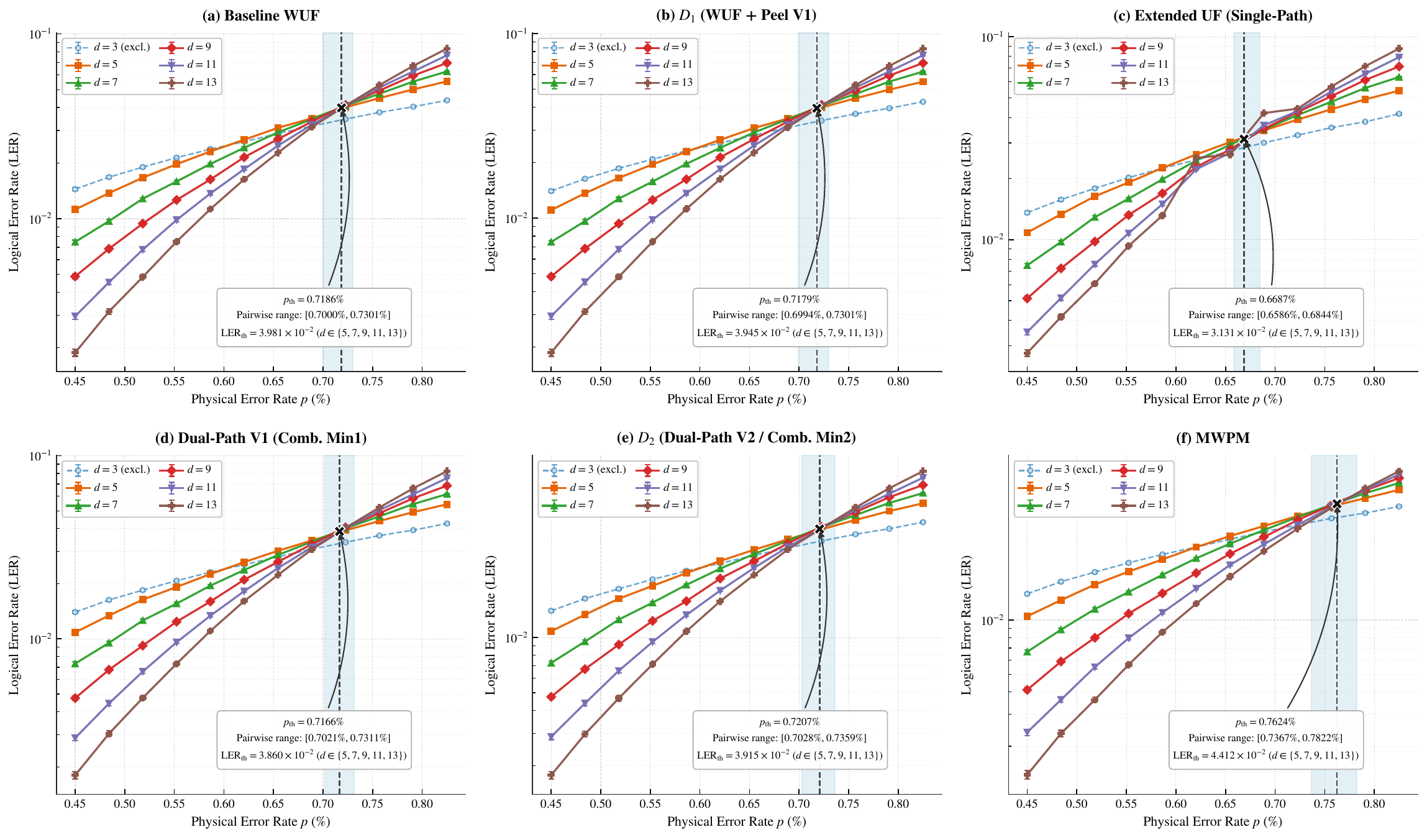}
    \vspace{-1.5mm}
    \caption{Near-threshold circuit-level LER ($d \in \{3, \dots, 13\}$) and finite-size multi-line threshold crossings over $d \ge 5$ (shaded bands show the 10-pair crossing range; $p \in [0.45\%, 0.825\%]$, $M = 10^6$).}
    \label{fig:circuit_threshold_grid}
\end{figure*}

\begin{figure*}[!htb]
    \centering
    \includegraphics[width=0.94\textwidth]{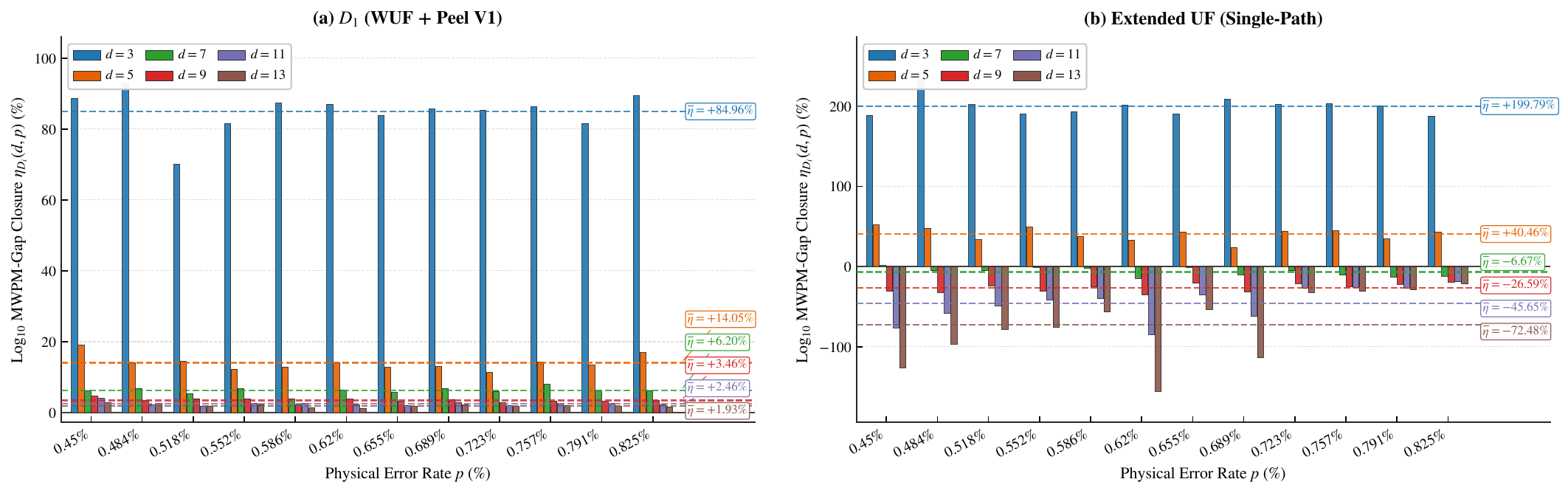}\\[0.4ex]
    \includegraphics[width=0.94\textwidth]{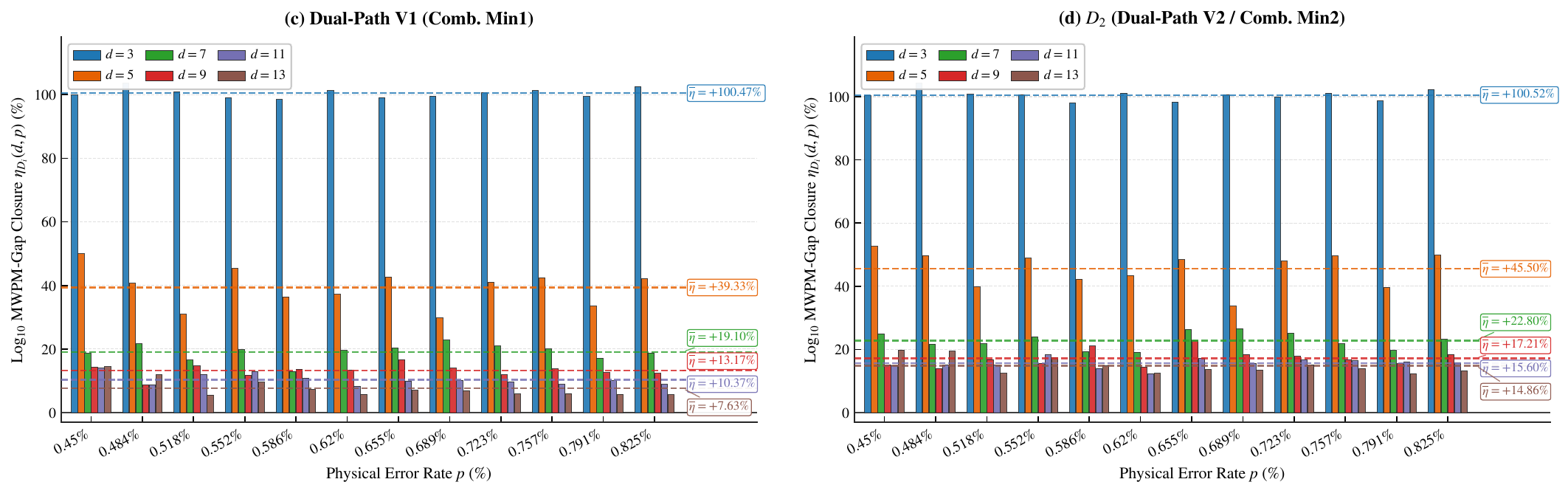}
    \vspace{-1.5mm}
    \caption{Near-threshold circuit-level logarithmic MWPM-gap closure $\eta_{D_i}(d, p)$ (\%). Horizontal dashed lines and right-hand labels ($\overline{\eta}$) denote distance-averaged closure ($0\% = \text{WUF}$, $100\% = \text{MWPM}$).}
    \label{fig:circuit_relative_bars}
\end{figure*}

Across the near-threshold circuit-level sweep, even the lowest-failure point ($d=13, p=0.45\%$ for MWPM: $1,388$ logical failures) bounds the relative $95\%$ Wilson confidence interval half-width at $\le 5\%$. Table~\ref{tab:circuit_summary} and Figs.~\ref{fig:circuit_threshold_grid}--\ref{fig:circuit_relative_bars} highlight three findings:

\begin{enumerate}
    \item \textbf{Consistent Gap Closure from $D_1$ and Minor Threshold Shift:} Resolving boundary-sink ambiguity on bridging clusters ($b_r^A \land b_r^B$) yields strictly positive gap closure across all evaluated $(d,p)$ points (Table~\ref{tab:circuit_summary}(b), Fig.~\ref{fig:circuit_relative_bars}(a)). Although $D_1$'s finite-size crossover is slightly below baseline WUF ($0.7179\%$ vs.\ $0.7186\%$, a $< 1\%$ shift; Table~\ref{tab:circuit_summary}(a)), $D_1$ satisfies $\mathrm{LER}_{D_1}(d,p) \le \mathrm{LER}_{\mathrm{WUF}}(d,p)$ pointwise everywhere---including above threshold---so the minor shift merely reflects stronger relative suppression at smaller $d$ than at $d=13$.
    \item \textbf{Confirmation of the ``Bliss Point'' Dilemma:} Unconditional \textbf{Extended UF} suppresses errors at $d \in \{3, 5\}$ but degrades sharply for $d \ge 7$, reaching $\overline{\eta} = -72.48\%$ at $d=13$ and lowering the apparent threshold to $0.6687\%$ (Table~\ref{tab:circuit_summary}, Figs.~\ref{fig:circuit_threshold_grid}(c) and \ref{fig:circuit_relative_bars}(b)). High vertex degree and diagonal hook edges accelerate percolation during unconditional secondary growth.
    \item \textbf{Superiority of $D_2$, Comparable Threshold, and Ablation of Peeling~V2:} $D_2$ eliminates high-distance over-merging while retaining sub-threshold locality gains (Table~\ref{tab:circuit_summary}(b), Fig.~\ref{fig:circuit_relative_bars}(d)). Its finite-size crossing ($0.7207\%$ vs.\ $0.7186\%$, Table~\ref{tab:circuit_summary}(a)) is comparable to baseline WUF, with heavily overlapping 10-pair crossing ranges ($[0.7028\%, 0.7359\%]$ vs.\ $[0.7000\%, 0.7301\%]$). Comparing $D_2$ against \textbf{Dual-Path V1} validates Section~\ref{subsec:decoder_d2}: at $d=13$, Peeling~V2 nearly doubles mean gap closure ($+14.86\%$ vs.\ $+7.63\%$) and achieves nearly $8\times$ the gain of $D_1$ ($+1.93\%$).
\end{enumerate}

\paragraph{Best Sub-Threshold Operating Point $(d=13, p=0.45\%)$}
Because the near-threshold sweep includes points above $0.72\%$, $\overline{\eta}$ is conservative. At $d=13, p=0.45\%$ [Fig.~\ref{fig:circuit_relative_bars}(d)], $D_2$ closes $\mathbf{+19.78\%}$ of the MWPM gap ($1,772$ vs.\ $1,882$ WUF failures across $10^6$ shots, toward MWPM's $1,388$), exceeding Dual-Path~V1 ($+14.45\%$, $1,801$) and surpassing $D_1$ ($+2.80\%$, $1,866$) by $> 7\times$, whereas Extended~UF degrades to $2,761$ failures ($-125.88\%$).

\FloatBarrier
% ============================================================================
% TABLE 1: CIRCUIT-LEVEL SUMMARY
% ============================================================================
\begin{table*}[!htb]
\centering
\caption{Summary of decoder performance under circuit-level depolarizing noise. Panel~(a) reports the multi-line crossing threshold estimates $p_{\mathrm{th}}$, pairwise crossing ranges, and threshold logical error rates $\mathrm{LER}_{\mathrm{th}}$ computed via piecewise-linear RMS spread minimization in $\log_{10}(\mathrm{LER})$ over $d \in \{5, 7, 9, 11, 13\}$ (Section~\ref{subsec:relative_improvement}), with bracketed $\mathrm{LER}_{\mathrm{th}}$ intervals denoting the min--max envelope of interpolated $95\%$ Wilson bounds. Panel~(b) reports the distance-averaged logarithmic MWPM-gap closure $\overline{\eta}_{D_i}(d)$ (\%) defined in Eq.~\eqref{eq:mean_rel_improvement} ($0\% = \text{Baseline WUF}$, $100\% = \text{MWPM}$; boldface highlights the proposed dual-path decoder $D_2$).}
\label{tab:circuit_summary}
\small
\renewcommand{\arraystretch}{1.08}
\setlength{\tabcolsep}{4.2pt}
\resizebox{\textwidth}{!}{%
\begin{tabular}{lcccccc}
\toprule
\multicolumn{7}{c}{\textbf{(a) Circuit-Level Decoder Threshold Estimates ($p \in [0.45\%, 0.825\%]$)}} \\
\midrule
\textbf{Metric} & \textbf{Baseline WUF} & \textbf{$D_1$ (Peel V1)} & \textbf{Extended UF} & \textbf{Dual-Path V1} & \textbf{$D_2$ (Dual-Path V2)} & \textbf{MWPM} \\
\midrule
$p_{\mathrm{th}}$ (\%) & 0.7186 & 0.7179 & 0.6687 & 0.7166 & \textbf{0.7207} & 0.7624 \\
Pairwise range (\%) & $[0.7000, 0.7301]$ & $[0.6994, 0.7301]$ & $[0.6586, 0.6844]$ & $[0.7021, 0.7311]$ & $\mathbf{[0.7028, 0.7359]}$ & $[0.7367, 0.7822]$ \\
$\mathrm{LER}_{\mathrm{th}}$ ($\times 10^{-2}$) & $3.981~[3.905, 4.062]$ & $3.945~[3.868, 4.029]$ & $3.131~[3.014, 3.230]$ & $3.860~[3.786, 3.943]$ & $\mathbf{3.915~[3.831, 4.011]}$ & $4.412~[4.305, 4.520]$ \\
\bottomrule
\end{tabular}%
}\\[0.8ex]
\resizebox{\textwidth}{!}{%
\begin{tabular}{lcccc}
\toprule
\multicolumn{5}{c}{\textbf{(b) Mean Logarithmic MWPM-Gap Closure $\overline{\eta}_{D_i}(d)$ (\%) Across $p \in [0.45\%, 0.825\%]$ ($0\% = \text{WUF}, 100\% = \text{MWPM}$)}} \\
\midrule
\textbf{Code Distance} & \textbf{$D_1$ (WUF + Peel V1)} & \textbf{Extended UF (Single-Path)} & \textbf{Dual-Path V1 (Comb.\ Min1)} & \textbf{$D_2$ (Dual-Path V2 / Comb.\ Min2)} \\
\midrule
$d=3$  & $+84.96$ & $+199.79$ & $+100.47$ & $\mathbf{+100.52}$ \\
$d=5$  & $+14.05$ & $+40.46$  & $+39.33$  & $\mathbf{+45.50}$  \\
$d=7$  & $+6.20$  & $-6.67$   & $+19.10$  & $\mathbf{+22.80}$  \\
$d=9$  & $+3.46$  & $-26.59$  & $+13.17$  & $\mathbf{+17.21}$  \\
$d=11$ & $+2.46$  & $-45.65$  & $+10.37$  & $\mathbf{+15.60}$  \\
$d=13$ & $+1.93$  & $-72.48$  & $+7.63$   & $\mathbf{+14.86}$  \\
\bottomrule
\end{tabular}%
}
\end{table*}

\vspace{-2 mm}
% ============================================================================
% SUBSECTION 4.2: DEEP SUB-THRESHOLD CIRCUIT-LEVEL NOISE
% ============================================================================
\subsection{Deep Sub-Threshold Error Suppression}
\label{subsec:results_circuit_sub_pth}

Deep below threshold ($p \ll 0.72\%$), $10^8$ shots per point yields $448$ MWPM failures even at the hardest grid point ($d=13, p=0.205\%$), bounding the relative $95\%$ Wilson CI half-width below $10\%$ ($\pm 9.27\%$ for MWPM, $\pm 8.25\%$ for $D_2$, and $< 5\%$ elsewhere).

\begin{table*}[!htb]
\centering
\caption{Deep sub-threshold circuit-level mean gap closure $\overline{\eta}_{D_i}(d)$ (\%) ($p \in [0.205\%, 0.425\%]$, $M = 10^8$); conventions match Table~\ref{tab:circuit_summary}(b).}
\label{tab:circuit_sub_pth_summary}
\vspace{-1mm}
\small
\renewcommand{\arraystretch}{1.15}
\setlength{\tabcolsep}{4.2pt}
\resizebox{\textwidth}{!}{%
\begin{tabular}{lcccc}
\toprule
\textbf{Code Distance} & \textbf{$D_1$ (WUF + Peel V1)} & \textbf{Extended UF (Single-Path)} & \textbf{Dual-Path V1 (Comb.\ Min1)} & \textbf{$D_2$ (Dual-Path V2 / Comb.\ Min2)} \\
\midrule
$d=3$  & $+78.06$ & $+179.66$ & $+100.96$ & $\mathbf{+100.75}$ \\
$d=5$  & $+13.20$ & $+36.03$  & $+34.03$  & $\mathbf{+37.18}$  \\
$d=7$  & $+6.40$  & $-8.17$   & $+14.60$  & $\mathbf{+15.37}$  \\
$d=9$  & $+3.87$  & $-53.60$  & $+11.91$  & $\mathbf{+11.18}$  \\
$d=11$ & $+3.00$  & $-144.40$ & $+12.21$  & $\mathbf{+11.95}$  \\
$d=13$ & $+1.86$  & $-407.13$ & $+10.87$  & $\mathbf{+12.38}$  \\
\bottomrule
\end{tabular}%
}
\end{table*}
\vspace{-3mm}

\begin{figure*}[!htb]
    \centering
    \includegraphics[width=0.94\textwidth]{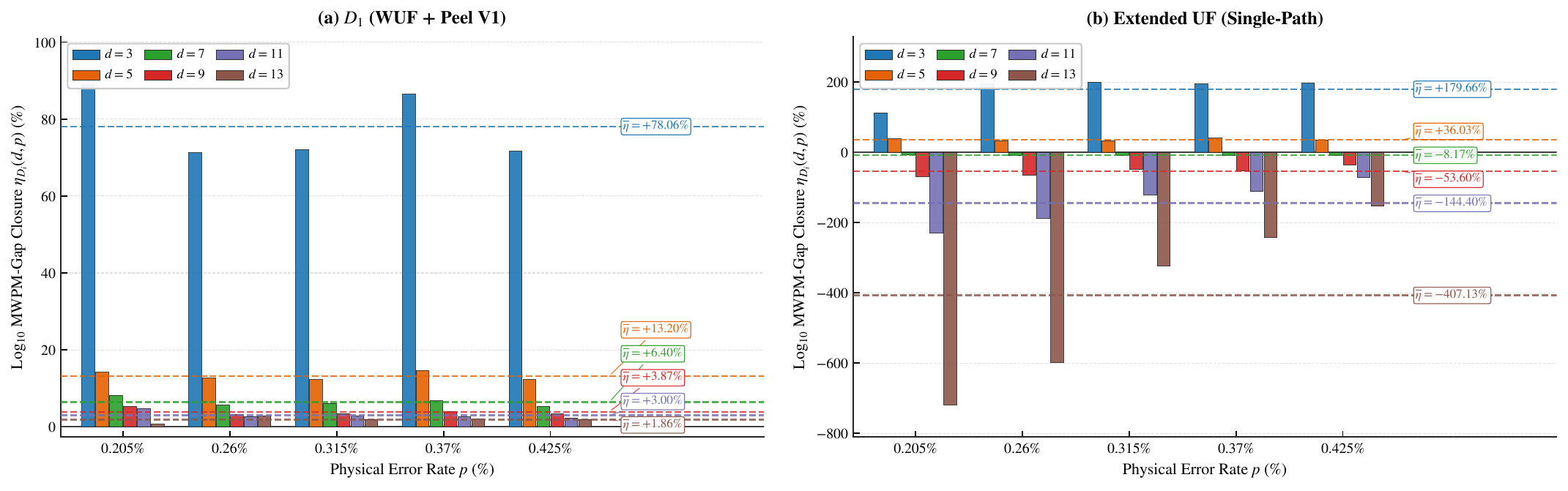}\\[1ex]
    \includegraphics[width=0.94\textwidth]{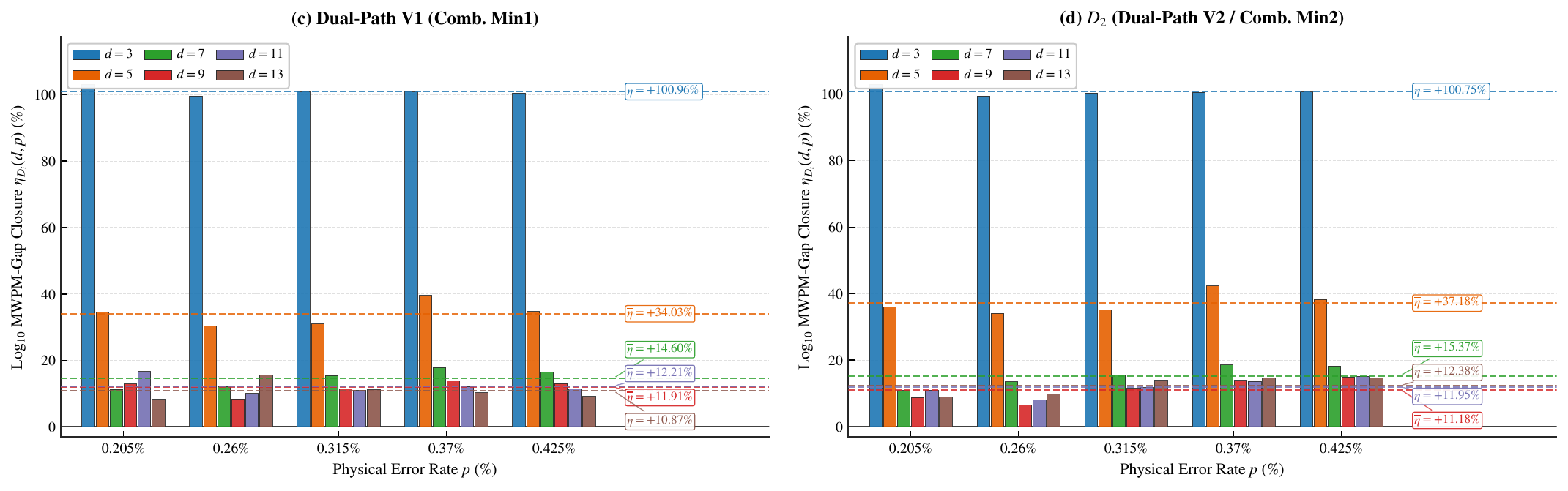}
    \vspace{-1mm}
    \caption{Logarithmic MWPM-gap closure $\eta_{D_i}(d, p)$ (\%) under deep sub-threshold circuit-level noise ($p \in [0.205\%, 0.425\%]$, $M = 10^8$ shots per point); formatting follows Fig.~\ref{fig:circuit_relative_bars}.}
    \label{fig:circuit_sub_pth_bars}
\end{figure*}

Comparing Table~\ref{tab:circuit_sub_pth_summary} and Fig.~\ref{fig:circuit_sub_pth_bars} against Section~\ref{subsec:results_circuit} and Appendix~\ref{app:phenom_case_study} yields three insights:
\begin{enumerate}
    \item \textbf{Joint $(d, p)$-Dependence of Growth:} Unconditional \textbf{Extended UF} degrades far more severely deep below threshold, reaching $\overline{\eta} = -407.13\%$ at $d=13$ ($-718.57\%$ at $p=0.205\%$). Sparse low-$p$ defects leave isolated small clusters alongside occasional larger ones, so growing unconditionally toward $\tau_{\max}$ triggers lattice-wide percolation.
    \item \textbf{Robustness of $D_2$:} Without retuning, $D_2$ eliminates this $-407.13\%$ degradation, achieving $\overline{\eta}_{D_2}(13) = +12.38\%$ (peaking at $+14.67\%$ at $p=0.37\%$, Fig.~\ref{fig:circuit_sub_pth_bars}(d))---nearly $7\times$ higher than $D_1$ ($+1.86\%$). Even at $d=13, p=0.205\%$, $D_2$ achieves $+8.93\%$ closure ($565$ vs.\ $578$ WUF failures out of $10^8$, compared to $577$ for $D_1$ and $448$ for MWPM).
    \item \textbf{Cross-Noise Accuracy Gap and Spanning-Tree Sub-Optimality:} Under identical hyperparameters, $D_2$'s deep sub-threshold $d=13$ gap closure is more than twice as large under phenomenological noise ($+27.16\%$, Table~\ref{tab:phenom_sub_pth_summary}) as under circuit-level noise ($+12.38\%$). Crucially, this difference does \emph{not} imply that Algorithm~\ref{alg:wuf-extended-clustering}'s fixed expansion parameters are better suited to phenomenological noise: unconditional Extended~UF over-merges severely in \emph{both} regimes---degrading even further under deep sub-threshold phenomenological noise ($-719.01\%$ vs.\ $-407.13\%$ at $d=13$)---and $D_1$, which uses no secondary expansion, exhibits an even steeper drop from phenomenological ($+14.02\%$) to circuit-level ($+1.86\%$) noise. Rather, the contrast reflects two structural factors: (i)~in the sparse deep sub-threshold phenomenological regime, very few defects appear across the regular degree-6 cubic lattice, so dual-path minimum-weight selection in $D_2$ substantially boosts the likelihood of recovering an error chain close to exact MWPM; and (ii)~on the denser circuit-level graph ($\deg(v) \approx 12$, with diagonal space-time hook edges and heterogeneous weights), greedy Union-Find cluster boundaries and their spanning trees deviate more substantially from exact MWPM on the full graph $G$, limiting achievable spanning-tree gap closure even after dual-path selection filters out over-merged shots.
\end{enumerate}

\FloatBarrier
% ============================================================================
% SUBSECTION 4.3: EMPIRICAL PEELING COMPLEXITY AND WORST-CASE RUNTIME
% ============================================================================
\subsection{Empirical Peeling Complexity and Worst-Case Runtime Analysis}
\label{subsec:empirical_runtime}

We evaluate the empirical peeling workloads $W_{\mathrm{peel}}^{D_1}$ [Eq.~\eqref{eq:w_peel_d1}] and $W_{\mathrm{peel}}^{\mathrm{Ext}}$ [Eq.~\eqref{eq:w_peel_ext}] under circuit-level depolarizing noise ($M = 10^7$ shots per $(d, p)$ pair), using the \textbf{Top $\mathbf{0.1\%}$ ($\mathbf{P_{99.9}}$, $\mathbf{k = 10^4}$)} tail as our primary worst-case benchmark (fitting conventions and finite-size scope follow Section~\ref{subsec:runtime_analysis}).

\subsubsection{Near-Threshold Circuit-Level Peeling Workload Scaling}
\begin{figure*}[!htb]
    \centering
    \includegraphics[width=0.86\textwidth]{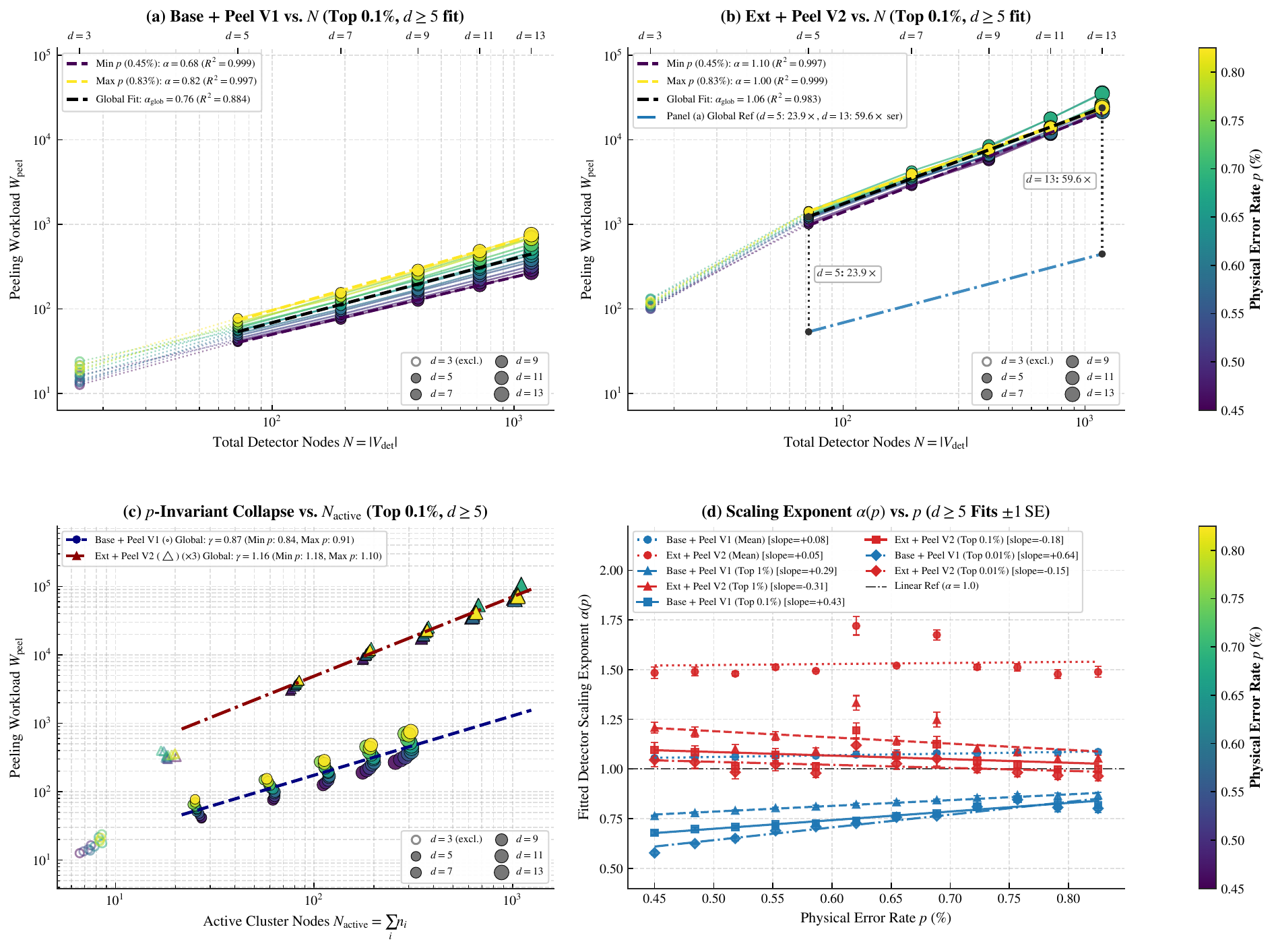}
    \caption{Empirical peeling workload ($W_{\mathrm{peel}}$) scaling under near-threshold circuit-level noise ($p \in [0.45\%, 0.825\%]$, $M = 10^7$ shots per $(d,p)$ pair; OLS log--log fits over $d \ge 5$). 
    \textbf{(a)}~$D_1$ workload $W_{\mathrm{peel}}^{D_1}$ vs.\ total detectors $N = |V_{\mathrm{det}}|$ in the Top $0.1\%$ ($P_{99.9}$, $k=10^4$) tail. 
    \textbf{(b)}~Extended branch workload $W_{\mathrm{peel}}^{\mathrm{Ext}}$ (Ext + Peel V2) vs.\ $N$ in the Top $0.1\%$ tail, annotated with the $p$-averaged extended-branch serial peeling multipliers relative to Panel~(a) at $d=5$ and $d=13$. 
    \textbf{(c)}~Approximate $p$-invariant data collapse vs.\ active cluster volume $N_{\mathrm{active}} = \sum_i n_i$ ($d \ge 5$; Ext + Peel V2 shifted vertically by $\times 3$). 
    \textbf{(d)}~Per-$p$ detector scaling exponent $\alpha(p) \pm 1\,\mathrm{SE}$ vs.\ $p$ across tail tiers (full five-tier data in Table~\ref{tab:empirical_runtime_scaling}), with linear trendlines (\texttt{[slope]} $= d\alpha/dp$ in $(\%)^{-1}$) as visual guides.}
    \label{fig:runtime_scaling_main}
\end{figure*}

Figure~\ref{fig:runtime_scaling_main} and Table~\ref{tab:empirical_runtime_scaling} summarize the near-threshold empirical scaling behavior. Three physical trends emerge:
\vspace{-1 mm}
\begin{itemize}[itemsep=2pt]
    \item \textbf{Approximate $p$-Invariant Collapse vs.\ Active Volume ($N_{\mathrm{active}}$):} Plotting $W_{\mathrm{peel}}$ against $N_{\mathrm{active}}$ collapses all 12 error-rate curves onto tight empirical trajectories [Fig.~\ref{fig:runtime_scaling_main}(c), Table~\ref{tab:empirical_runtime_scaling}]. For $D_1$, the $P_{99.9}$ slope is mildly sub-linear ($\gamma_{\mathrm{glob}} = 0.869$ vs.\ $0.999$ in the Mean) because worst-case shots at $d=5$ are dominated by boundary-bridging clusters ($m_i = b_i > 1$), whereas the same active volume at $d=13$ splits across multiple non-spanning clusters ($m_i = 1$). For the extended branch, multi-boundary peeling passes produce mild super-linearity ($\gamma_{\mathrm{glob}} = 1.161$), remaining well below quadratic growth across all tail tiers.
    \item \textbf{Finite-Size Scaling with Total Detectors ($N$) Over $d \in [5, 13]$:} At every fixed $p$, both decoders follow clean finite-size power laws in $N$ [Figs.~\ref{fig:runtime_scaling_main}(a)--(b), Table~\ref{tab:empirical_runtime_scaling}]. In the $P_{99.9}$ tail, $D_1$ exhibits pre-asymptotic sub-linear scaling ($\alpha_{\mathrm{glob}} = 0.76$), whereas the extended branch scales near-linearly ($\alpha_{\mathrm{glob}} = 1.06$) despite super-linear Mean scaling ($\alpha(p) \in [1.48, 1.72]$). Because Algorithm~\ref{alg:wuf-peeling-v2} evaluates all $b_i$ boundary roots on expanded clusters, the $p$-averaged extended-branch serial peeling multiplier relative to $D_1$ grows from $23.9\times$ ($d=5$) to $59.6\times$ ($d=13$) [Fig.~\ref{fig:runtime_scaling_main}(b)]; headroom to reduce this baseline is discussed in Section~\ref{sec:hardware_discussion}.
    \item \textbf{Tail-Quantile Stability and $p$-Sensitivity:} Moving from the Mean to extreme tails lowers $\alpha(p)$ for both decoders because binomial fluctuations ($\propto 1/\sqrt{N}$) and secondary growth saturate a larger fraction of smaller lattices [Table~\ref{tab:empirical_runtime_scaling}, Fig.~\ref{fig:runtime_scaling_main}(d)]. Across $p$, $D_1$ trends upward as higher defect density promotes boundary bridging at larger $d$, whereas the extended branch trends slightly downward in the extreme tails as larger lattices hit the expansion stopping criteria earlier.
\end{itemize}

\begin{table*}[!htb]
    \centering
    \caption{Empirical peeling workload ($W_{\mathrm{peel}}$) scaling exponents under near-threshold circuit-level noise ($p \in [0.45\%, 0.825\%]$, $M = 10^7$ shots per $(d,p)$ pair). Standard rows report OLS fits over $d \ge 5$; the italicized row reports the full-distance $d \ge 3$ sensitivity fit for $P_{99.9}$.}
    \label{tab:empirical_runtime_scaling}
    \small
    \renewcommand{\arraystretch}{1.15}
    \setlength{\tabcolsep}{4.2pt}
    \resizebox{\textwidth}{!}{%
    \begin{tabular}{l c c cc cc ccc ccc}
    \toprule
    & & & \multicolumn{4}{c}{\textbf{Scaling vs.\ Total Detectors ($N = |V_{\mathrm{det}}|$, $d \ge 5$)}} & \multicolumn{6}{c}{\textbf{Empirical Collapse vs.\ Active Nodes ($N_{\mathrm{active}}$, $d \ge 5$)}} \\
    \cmidrule(lr){4-7} \cmidrule(lr){8-13}
    & & \textbf{Shots/$(d,p)$} & \multicolumn{2}{c}{\textbf{Base + Peel V1 ($D_1$)}} & \multicolumn{2}{c}{\textbf{Ext + Peel V2 ($W_{\mathrm{peel}}^{\mathrm{Ext}}$)}} & \multicolumn{3}{c}{\textbf{Base + Peel V1 ($D_1$)}} & \multicolumn{3}{c}{\textbf{Ext + Peel V2 ($W_{\mathrm{peel}}^{\mathrm{Ext}}$)}} \\
    \cmidrule(lr){4-5} \cmidrule(lr){6-7} \cmidrule(lr){8-10} \cmidrule(lr){11-13}
    \textbf{Tail Regime} & \textbf{Quantile} & $k = q M$ & $[\alpha_{\min}, \alpha_{\max}]$ & $R^2_{\min}$ & $[\alpha_{\min}, \alpha_{\max}]$ & $R^2_{\min}$ & $\gamma_{\mathrm{glob}}$ & $[\gamma_{\min}, \gamma_{\max}]$ & $R^2_{\mathrm{glob}}$ & $\gamma_{\mathrm{glob}}$ & $[\gamma_{\min}, \gamma_{\max}]$ & $R^2_{\mathrm{glob}}$ \\
    \midrule
    Mean ($100\%$) & Full Dist.   & $10^7$          & $[1.06, 1.09]$ & $1.000$ & $[1.48, 1.72]$ & $0.998$ & $0.999$ & $[1.00, 1.00]$ & $1.000$ & $1.074$ & $[1.03, 1.15]$ & $0.995$ \\
    Top $5.0\%$    & $P_{95}$     & $5 \times 10^5$ & $[0.82, 0.91]$ & $1.000$ & $[1.15, 1.49]$ & $0.998$ & $0.993$ & $[0.99, 0.99]$ & $0.999$ & $1.177$ & $[1.11, 1.35]$ & $0.981$ \\
    Top $1.0\%$    & $P_{99}$     & $10^5$          & $[0.76, 0.87]$ & $0.999$ & $[1.05, 1.33]$ & $0.997$ & $0.978$ & $[0.96, 0.98]$ & $0.993$ & $1.173$ & $[1.10, 1.33]$ & $0.985$ \\
    \textbf{Top $\mathbf{0.1\%}$} & $\mathbf{P_{99.9}}$ & $\mathbf{10^4}$ & $\mathbf{[0.68, 0.85]}$ & $\mathbf{0.997}$ & $\mathbf{[1.00, 1.19]}$ & $\mathbf{0.996}$ & $\mathbf{0.869}$ & $\mathbf{[0.82, 0.96]}$ & $\mathbf{0.880}$ & $\mathbf{1.161}$ & $\mathbf{[1.10, 1.28]}$ & $\mathbf{0.990}$ \\
    \textit{Top $0.1\%$ ($d \ge 3$)} & \textit{$P_{99.9}$} & \textit{$10^4$} & \textit{$([0.67, 0.83])$} & \textit{$(0.995)$} & \textit{$([1.19, 1.28])$} & \textit{$(0.982)$} & \textit{$(0.895)$} & \textit{$([0.80, 1.00])$} & \textit{$(0.948)$} & \textit{$(1.315)$} & \textit{$([1.29, 1.34])$} & \textit{$(0.988)$} \\
    Top $0.01\%$   & $P_{99.99}$  & $10^3$          & $[0.58, 0.85]$ & $0.998$ & $[0.96, 1.12]$ & $0.996$ & $0.884$ & $[0.66, 0.99]$ & $0.906$ & $1.150$ & $[1.09, 1.25]$ & $0.992$ \\
    \bottomrule
    \end{tabular}%
    }
\end{table*}

\FloatBarrier
\subsubsection{Deep Sub-Threshold Circuit-Level Peeling Workload Scaling}
\label{subsubsec:circuit_sub_th_runtime}

\begin{figure*}[!htb]
    \centering
    \includegraphics[width=0.86\textwidth]{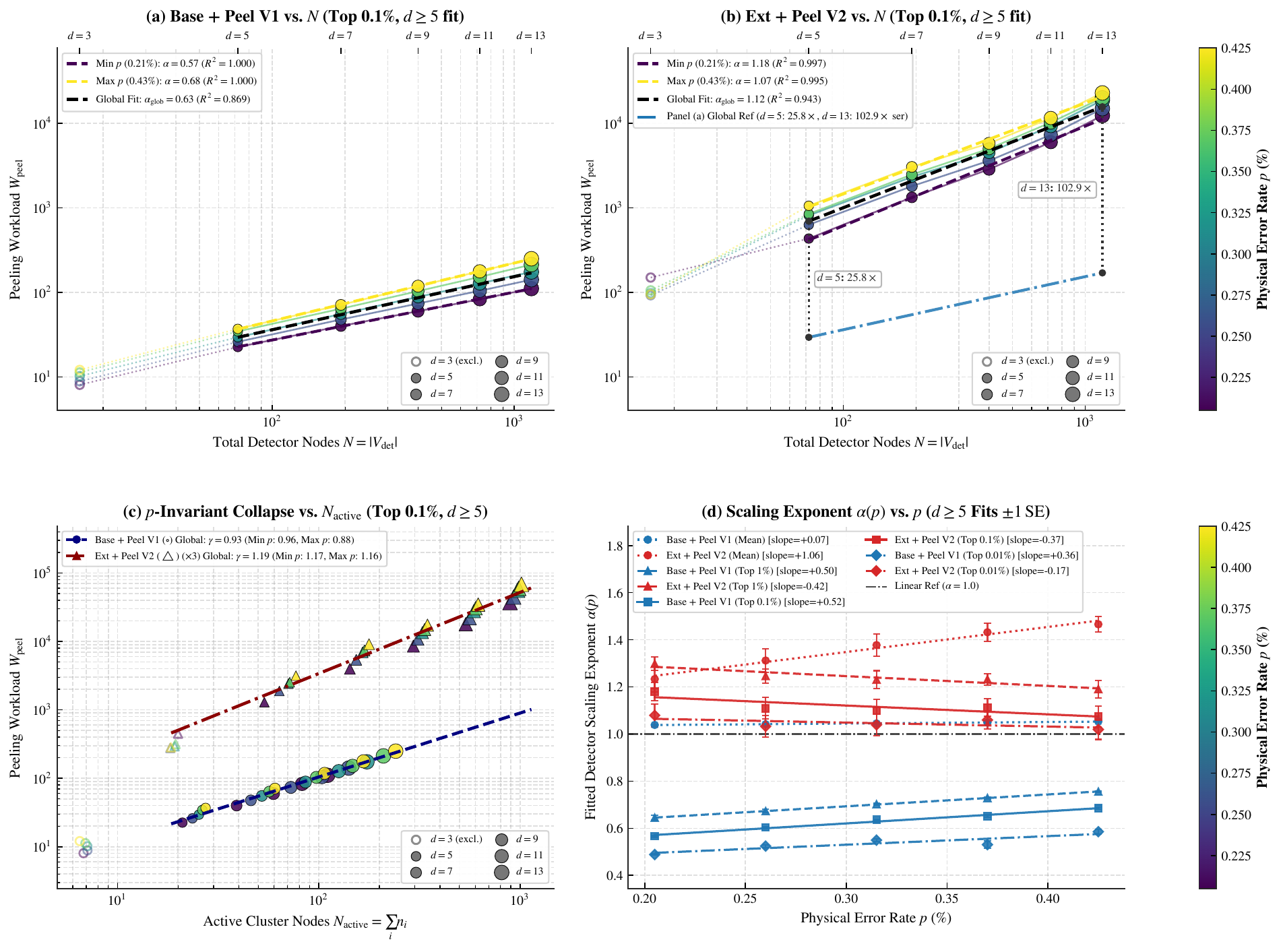}
    \caption{Deep sub-threshold circuit-level peeling workload scaling; layout and fitting conventions match Fig.~\ref{fig:runtime_scaling_main}, with full five-tier exponents in Table~\ref{tab:empirical_runtime_scaling_sub_th}.}
    \label{fig:runtime_scaling_circuit_sub_th}
\end{figure*}

Figure~\ref{fig:runtime_scaling_circuit_sub_th} and Table~\ref{tab:empirical_runtime_scaling_sub_th} extend the workload characterization to the deep sub-threshold regime ($p \ll p_{\mathrm{th}} \approx 0.72\%$).

Compared to the near-threshold regime, sparse sub-threshold syndromes accentuate the contrast between the two decoders:
\begin{itemize}[itemsep=2pt]
    \item \textbf{$D_1$:} Because opposing-boundary bridges become rare at $d \ge 5$, $W_{\mathrm{peel}}^{D_1}$ closely tracks baseline active volume ($\gamma_{\mathrm{glob}} = 0.934$, Fig.~\ref{fig:runtime_scaling_circuit_sub_th}(c)), and its pre-asymptotic $P_{99.9}$ detector slope drops to $\alpha_{\mathrm{glob}} = 0.63$ (reaching $\alpha(p) \in [0.49, 0.59]$ at $P_{99.99}$, Table~\ref{tab:empirical_runtime_scaling_sub_th}).
    \item \textbf{Extended Branch ($W_{\mathrm{peel}}^{\mathrm{Ext}}$):} The active-volume collapse ($\gamma_{\mathrm{glob}} = 1.185$) and $P_{99.9}$ detector slope ($\alpha_{\mathrm{glob}} = 1.12$, tapering to $[1.02, 1.08]$ at $P_{99.99}$) remain consistent with the near-threshold regime [Fig.~\ref{fig:runtime_scaling_circuit_sub_th}(b)--(c), Table~\ref{tab:empirical_runtime_scaling_sub_th}]. However, because baseline clusters shrink at low $p$ while our unoptimized secondary expansion still grows aggressively toward $\tau_{\max}$---inflating both cluster volume and boundary contacts $b_i$---the $p$-averaged extended-branch serial peeling multiplier relative to $D_1$ increases to $25.8\times$ at $d=5$ and $102.9\times$ at $d=13$ [Fig.~\ref{fig:runtime_scaling_circuit_sub_th}(b)].
\end{itemize}

\begin{table*}[!htb]
\centering
    \caption{Deep sub-threshold circuit-level peeling workload scaling exponents; conventions match Table~\ref{tab:empirical_runtime_scaling}.}
    \label{tab:empirical_runtime_scaling_sub_th}
    \small
    \renewcommand{\arraystretch}{1.15}
    \setlength{\tabcolsep}{4.2pt}
    \resizebox{\textwidth}{!}{%
    \begin{tabular}{l c c cc cc ccc ccc}
    \toprule
    & & & \multicolumn{4}{c}{\textbf{Scaling vs.\ Total Detectors ($N = |V_{\mathrm{det}}|$, $d \ge 5$)}} & \multicolumn{6}{c}{\textbf{Empirical Collapse vs.\ Active Nodes ($N_{\mathrm{active}}$, $d \ge 5$)}} \\
    \cmidrule(lr){4-7} \cmidrule(lr){8-13}
    & & \textbf{Shots/$(d,p)$} & \multicolumn{2}{c}{\textbf{Base + Peel V1 ($D_1$)}} & \multicolumn{2}{c}{\textbf{Ext + Peel V2 ($W_{\mathrm{peel}}^{\mathrm{Ext}}$)}} & \multicolumn{3}{c}{\textbf{Base + Peel V1 ($D_1$)}} & \multicolumn{3}{c}{\textbf{Ext + Peel V2 ($W_{\mathrm{peel}}^{\mathrm{Ext}}$)}} \\
    \cmidrule(lr){4-5} \cmidrule(lr){6-7} \cmidrule(lr){8-10} \cmidrule(lr){11-13}
    \textbf{Tail Regime} & \textbf{Quantile} & $k = q M$ & $[\alpha_{\min}, \alpha_{\max}]$ & $R^2_{\min}$ & $[\alpha_{\min}, \alpha_{\max}]$ & $R^2_{\min}$ & $\gamma_{\mathrm{glob}}$ & $[\gamma_{\min}, \gamma_{\max}]$ & $R^2_{\mathrm{glob}}$ & $\gamma_{\mathrm{glob}}$ & $[\gamma_{\min}, \gamma_{\max}]$ & $R^2_{\mathrm{glob}}$ \\
    \midrule
    Mean ($100\%$) & Full Dist.   & $10^7$          & $[1.04, 1.05]$ & $1.000$ & $[1.23, 1.47]$ & $0.994$ & $1.000$ & $[1.00, 1.00]$ & $1.000$ & $1.047$ & $[1.02, 1.04]$ & $0.997$ \\
    Top $5.0\%$    & $P_{95}$     & $5 \times 10^5$ & $[0.74, 0.81]$ & $0.999$ & $[1.33, 1.35]$ & $0.996$ & $0.997$ & $[0.99, 1.00]$ & $1.000$ & $1.098$ & $[1.02, 1.13]$ & $0.979$ \\
    Top $1.0\%$    & $P_{99}$     & $10^5$          & $[0.64, 0.76]$ & $0.999$ & $[1.19, 1.30]$ & $0.997$ & $0.989$ & $[0.98, 0.99]$ & $1.000$ & $1.153$ & $[1.08, 1.17]$ & $0.967$ \\
    \textbf{Top $\mathbf{0.1\%}$} & $\mathbf{P_{99.9}}$ & $\mathbf{10^4}$ & $\mathbf{[0.57, 0.68]}$ & $\mathbf{1.000}$ & $\mathbf{[1.07, 1.18]}$ & $\mathbf{0.994}$ & $\mathbf{0.934}$ & $\mathbf{[0.88, 0.96]}$ & $\mathbf{0.991}$ & $\mathbf{1.185}$ & $\mathbf{[1.16, 1.19]}$ & $\mathbf{0.974}$ \\
    \textit{Top $0.1\%$ ($d \ge 3$)} & \textit{$P_{99.9}$} & \textit{$10^4$} & \textit{$([0.60, 0.70])$} & \textit{$(0.998)$} & \textit{$([1.03, 1.23])$} & \textit{$(0.985)$} & \textit{$(0.892)$} & \textit{$([0.84, 0.94])$} & \textit{$(0.991)$} & \textit{$(1.272)$} & \textit{$([1.15, 1.33])$} & \textit{$(0.986)$} \\
    Top $0.01\%$   & $P_{99.99}$  & $10^3$          & $[0.49, 0.59]$ & $0.998$ & $[1.02, 1.08]$ & $0.994$ & $0.710$ & $[0.61, 0.78]$ & $0.876$ & $1.182$ & $[1.15, 1.19]$ & $0.982$ \\
    \bottomrule
    \end{tabular}%
    }
\end{table*}

% ============================================================================
% SECTION 5: HARDWARE ARCHITECTURAL IMPLICATIONS
% ============================================================================
\section{Hardware Architectural Implications and Discussion}
\label{sec:hardware_discussion}

All complexity metrics in Section~\ref{sec:results} and Appendix~\ref{app:phenom_case_study} are exact graph-traversal peeling workloads measured in our event-driven C++ simulator rather than synthesized FPGA/ASIC latency or resource measurements. Under sequential peeling, runtime is proportional to $W_{\mathrm{peel}}$; below, we summarize how $D_1$ and $D_2$ map onto distributed WUF hardware such as Helios~\cite{liyanage2024fpga} and the key trade-offs requiring future RTL validation:

\begin{enumerate}
    \item \textbf{Zero-Growing-Phase Overhead in $D_1$:} Because $D_1$ leaves baseline WUF clustering (Algorithm~\ref{alg:uf-clustering}) unchanged and triggers multi-root peeling exclusively on boundary-bridging clusters ($b_r^A \land b_r^B$), non-spanning shots incur zero extra peeling passes. Combined with its sub-linear $P_{99.9}$ detector scaling (Tables~\ref{tab:empirical_runtime_scaling}--\ref{tab:empirical_runtime_scaling_sub_th}), $D_1$ is a low-overhead candidate for integration into existing WUF hardware.
    \item \textbf{Unoptimized Secondary Growth, Workload Headroom, and Area--Latency Trade-Offs in $D_2$:} Although $D_2$'s extended branch exhibits near-linear $P_{99.9}$ tail scaling over $d \in [5, 13]$, evaluating all $b_i = |V_i \cap \mathcal{B}|$ boundary roots produces a large extended-branch serial peeling multiplier relative to $D_1$ that grows with distance---up to $59.6\times$ near threshold and $102.9\times$ deep sub-threshold at $d=13$ under circuit-level noise [Figs.~\ref{fig:runtime_scaling_main}(b) and \ref{fig:runtime_scaling_circuit_sub_th}(b)], and $177.4\times$ under deep sub-threshold phenomenological noise [Fig.~\ref{fig:pheno_runtime_sub_pth}(b)] (excluding the smaller baseline Peeling~V2 pass and clustering-phase work). \textbf{These figures represent unoptimized simulation baselines rather than final practical costs.} In this proof-of-concept study, Algorithm~\ref{alg:wuf-extended-clustering} expands clusters aggressively to ensure topological divergence between the two forests; as reflected by the severe single-path degradation of Extended UF for $d \ge 7$ (Tables~\ref{tab:circuit_summary}--\ref{tab:circuit_sub_pth_summary}), the current growth bounds over-expand large lattices, inflating both cluster volume $n_i$ and boundary-vertex count $b_i$ in Eq.~\eqref{eq:w_peel_ext}. Tightening secondary growth therefore offers major algorithmic headroom to jointly improve LER and cut peeling work. Beyond growth tuning, two prospective, unimplemented strategies could further reduce multi-root peeling latency:
    \begin{itemize}
        \item \emph{Parallel Multi-Root Peeling:} Because the $b_i$ calls to $\textsc{PeelTree}(V_r, E_r, t)$ in Algorithm~\ref{alg:wuf-peeling-v2} are independent read-only traversals of the same spanning tree $E_r$, $K$ parallel peeling workers could ideally divide multi-root peeling time by up to $K$. In FPGA/ASIC hardware, however, this introduces an explicit \textbf{area--latency trade-off} across logic replication, memory read-port bandwidth, routing fan-out, and weight-reduction synchronization.
        \item \emph{Two-Pass Tree Rerooting:} Because switching the peeling sink between $t_1, t_2 \in \mathcal{B}_r$ flips edge parities only along the unique tree path joining them, all $b_i$ candidate weights can in principle be evaluated in a single $\mathcal{O}(n_i)$ bottom-up/top-down dynamic-programming pass, asymptotically removing the $b_i$ factor at the cost of extra control logic and state storage.
    \end{itemize}
    Quantifying exact area, memory bandwidth, fan-out, synchronization overhead, and achievable speedup requires RTL synthesis in future work.
    \item \textbf{Pipeline Overlap, Adaptive Growth, and Limits of Local Tree Refinement:} In $D_2$ (Algorithm~\ref{alg:decoders-d1-d2}), baseline peeling on $\mathcal{C}_0$ and secondary expansion on $\mathcal{C}'$ can be overlapped once Algorithm~\ref{alg:uf-clustering} finishes. Conditioning secondary growth bounds (such as $\lambda(d, p)$ and degree-normalized clock rates) on $(d,p)$ and graph topology remains a promising avenue to curb over-merging across both noise models. By contrast, although replacing arrival-order Union-Find trees with local minimum-weight spanning trees inside each cluster could slightly tighten chain weights on dense circuit-level graphs, such optimization remains strictly localized: its LER impact is still fundamentally bounded by the incidence of opposing-boundary bridge clusters (Section~\ref{subsec:decoder_d2}), offering limited accuracy return relative to the added computational and hardware overhead.
\end{enumerate}

% ============================================================================
% SECTION 6: CONCLUSION
% ============================================================================
\section{Conclusion}
\label{sec:conclusion}

We investigated the accuracy gap between hardware-oriented Weighted Union-Find (WUF) decoding and exact Minimum-Weight Perfect Matching (MWPM) on rotated planar surface codes, tracing it to two bottlenecks: (i)~arbitrary boundary-sink selection when a cluster bridges both opposing spatial boundaries ($b_r^A \land b_r^B$), and (ii)~premature cluster halting (``over-locality'') under multi-detector hook errors, where unconditional secondary expansion encounters a ``bliss point of growth'' dilemma between small-distance gains and large-distance percolation.

Evaluated in event-driven C++ simulation on Stim-generated memory circuits ($d \in \{3, \dots, 13\}$) under circuit-level and phenomenological depolarizing noise, our two progressive refinements address both bottlenecks:
\begin{enumerate}
    \item \textbf{Decoder~1 ($D_1$)} applies multi-root minimum-weight tree peeling exclusively to boundary-bridging clusters (Algorithm~\ref{alg:wuf-peeling-v1}), empirically improving pointwise LER over baseline WUF across the entire tested grid with only a $< 1\%$ finite-size threshold shift and sub-linear $P_{99.9}$ peeling-workload scaling in total detector count $N$ (Tables~\ref{tab:circuit_summary}--\ref{tab:empirical_runtime_scaling_sub_th}).
    \item \textbf{Decoder~2 ($D_2$)} combines growth-time-deficit Extended Clustering (Algorithm~\ref{alg:wuf-extended-clustering}) with dual-path minimum-weight selection over all-cluster spanning-tree peeling (Algorithms~\ref{alg:wuf-peeling-v2} and \ref{alg:decoders-d1-d2}). Without $(d,p)$-specific retuning, $D_2$ eliminates the severe high-distance degradation of unconditional extended clustering, maintains finite-size threshold estimates comparable to baseline WUF across both noise models (Tables~\ref{tab:circuit_summary} and \ref{tab:phenom_summary}), and at $d=13$ closes $+14.86\%$ near threshold (up to $+19.78\%$) and $+12.38\%$ deep below threshold of the circuit-level MWPM gap ($7\text{--}8\times$ the gain of $D_1$), rising to $+27.16\%$ under deep sub-threshold phenomenological noise (Appendix~\ref{app:phenom_case_study}). Because overturning a baseline logical error requires forming and optimally peeling an opposing-boundary bridge, relative gap closure tapers naturally with increasing $d$.
\end{enumerate}

Our worst-case workload characterization ($M = 10^7$ shots per point over $d \in [5, 13]$) shows that peeling workloads collapse onto an approximately $p$-invariant empirical power law in active volume $N_{\mathrm{active}}$, while $D_2$'s extended branch maintains near-linear $P_{99.9}$ tail scaling in $N$ (alongside super-linear Mean scaling). At the same time, aggressive fixed secondary growth produces large extended-branch serial peeling multipliers relative to $D_1$ at $d=13$ ($59.6\times$ near threshold and $102.9\times$ deep below threshold under circuit-level noise). These figures represent unoptimized software simulation baselines rather than final hardware costs, and the present study establishes an accuracy-oriented algorithmic refinement of WUF---operating on cluster spanning trees rather than global MWPM---rather than a demonstrated sub-microsecond hardware decoder. Future work will focus on tighter, degree- and $(d,p)$-conditioned secondary growth bounds to jointly improve LER and peeling work, extending scaling validation beyond $d=13$, and performing FPGA/ASIC RTL synthesis to quantify end-to-end latency, area, memory bandwidth, and achievable speedups from parallel multi-root peeling and two-pass tree rerooting.

\FloatBarrier
\appendix
% ============================================================================
% APPENDIX A: PHENOMENOLOGICAL NOISE CASE STUDY
% ============================================================================
\section{Case Study: Decoder Performance and Runtime Scaling Under Phenomenological Noise}
\label{app:phenom_case_study}

To validate our decoding algorithms in an idealized fault-tolerant setting without two-qubit gate hook errors, we evaluate $D_1$, Extended UF, Dual-Path V1, and $D_2$ under phenomenological depolarizing noise ($p_{\mathrm{data}} = p_{\mathrm{meas}} = p$, with noiseless reset and Clifford gates) across two complementary regimes: (i)~a \emph{near-threshold} sweep across 12 linearly spaced error probabilities $p \in [2.75\%, 4.25\%]$ with $M = 10^6$ shots per point (bounding the relative $95\%$ Wilson CI error margin at $\le 1.92\%$ across all points and decoders), and (ii)~a \emph{deep sub-threshold} sweep across 5 linearly spaced error probabilities $p \in [0.85\%, 1.25\%]$ with $M = 10^8$ shots per point.

\subsection{Near-Threshold Logical Error Rate and Threshold Analysis}
\label{app:phenom_near_pth}

% ============================================================================
% TABLE 5 (APPENDIX): PHENOMENOLOGICAL NEAR-THRESHOLD SUMMARY
% ============================================================================
\begin{table*}[!htb]
\centering
\caption{Decoder performance summary under near-threshold phenomenological noise ($p \in [2.75\%, 4.25\%]$, $M = 10^6$ shots per point); threshold-crossing and $\overline{\eta}_{D_i}(d)$ definitions match Table~\ref{tab:circuit_summary}.}
\label{tab:phenom_summary}
\small
\renewcommand{\arraystretch}{1.15}
\setlength{\tabcolsep}{4.2pt}
\resizebox{\textwidth}{!}{%
\begin{tabular}{lcccccc}
\toprule
\multicolumn{7}{c}{\textbf{(a) Near-Threshold Phenomenological Threshold Estimates ($p \in [2.75\%, 4.25\%]$, $d \ge 5$)}} \\
\midrule
\textbf{Metric} & \textbf{Baseline WUF} & \textbf{$D_1$ (Peel V1)} & \textbf{Extended UF} & \textbf{Dual-Path V1} & \textbf{$D_2$ (Dual-Path V2)} & \textbf{MWPM} \\
\midrule
$p_{\mathrm{th}}$ (\%) & 3.5724 & 3.5509 & 3.4700 & 3.5441 & \textbf{3.5657} & 3.9390 \\
Pairwise range (\%) & $[3.5228, 3.6566]$ & $[3.5127, 3.6306]$ & $[3.2158, 3.5828]$ & $[3.4994, 3.6307]$ & $\mathbf{[3.5103, 3.6734]}$ & $[3.8988, 3.9896]$ \\
$\mathrm{LER}_{\mathrm{th}}$ ($\times 10^{-2}$) & $9.051~[8.905, 9.212]$ & $8.539~[8.402, 8.690]$ & $7.977~[7.743, 8.238]$ & $8.354~[8.210, 8.513]$ & $\mathbf{8.396~[8.222, 8.589]}$ & $10.403~[10.277, 10.537]$ \\
\bottomrule
\end{tabular}%
}

\vspace{2mm}

\small
\renewcommand{\arraystretch}{1.15}
\setlength{\tabcolsep}{4.2pt}
\resizebox{\textwidth}{!}{%
\begin{tabular}{lcccc}
\toprule
\multicolumn{5}{c}{\textbf{(b) Mean Logarithmic MWPM-Gap Closure $\overline{\eta}_{D_i}(d)$ (\%) Across $p \in [2.75\%, 4.25\%]$ ($0\% = \text{WUF}, 100\% = \text{MWPM}$)}} \\
\midrule
\textbf{Code Distance} & \textbf{$D_1$ (WUF + Peel V1)} & \textbf{Extended UF (Single-Path)} & \textbf{Dual-Path V1 (Comb.\ Min1)} & \textbf{$D_2$ (Dual-Path V2 / Comb.\ Min2)} \\
\midrule
$d=3$  & $+99.19$ & $+130.19$ & $+100.82$ & $\mathbf{+100.78}$ \\
$d=5$  & $+43.38$ & $+50.47$  & $+60.10$  & $\mathbf{+66.33}$  \\
$d=7$  & $+22.07$ & $+18.38$  & $+32.12$  & $\mathbf{+42.36}$  \\
$d=9$  & $+12.22$ & $+2.73$   & $+17.67$  & $\mathbf{+27.43}$  \\
$d=11$ & $+7.75$  & $-8.63$   & $+11.45$  & $\mathbf{+19.70}$  \\
$d=13$ & $+5.30$  & $-20.42$  & $+7.16$   & $\mathbf{+14.93}$  \\
\bottomrule
\end{tabular}%
}
\end{table*}

\begin{figure*}[!htb]
    \centering
    \includegraphics[width=0.96\textwidth]{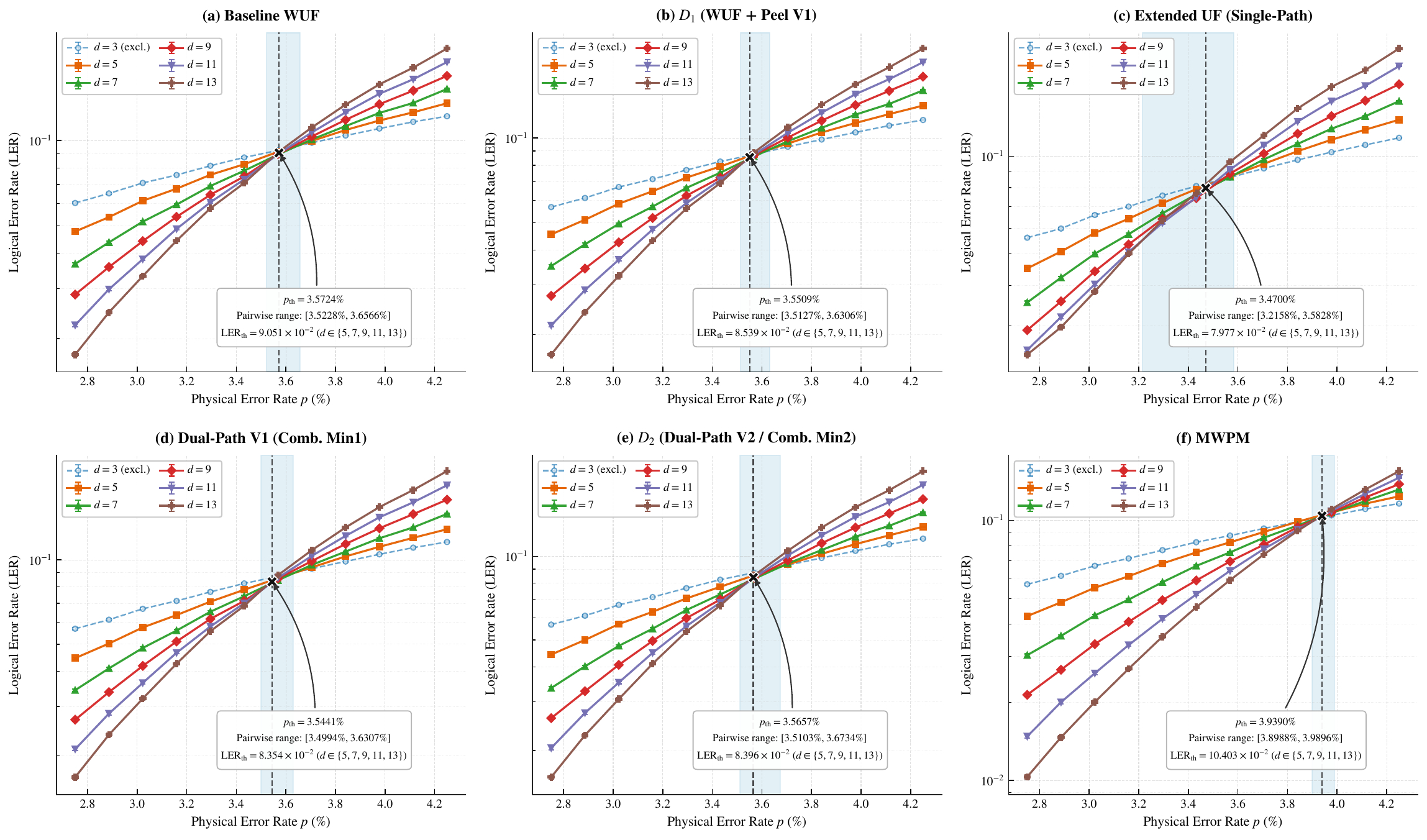}
    \caption{Same layout and multi-line crossing conventions as Fig.~\ref{fig:circuit_threshold_grid}, evaluated under near-threshold phenomenological noise ($p \in [2.75\%, 4.25\%]$, $M = 10^6$ shots per point).}
    \label{fig:phenom_threshold_grid}
\end{figure*}

\begin{figure*}[!htb]
    \centering
    \includegraphics[width=0.96\textwidth]{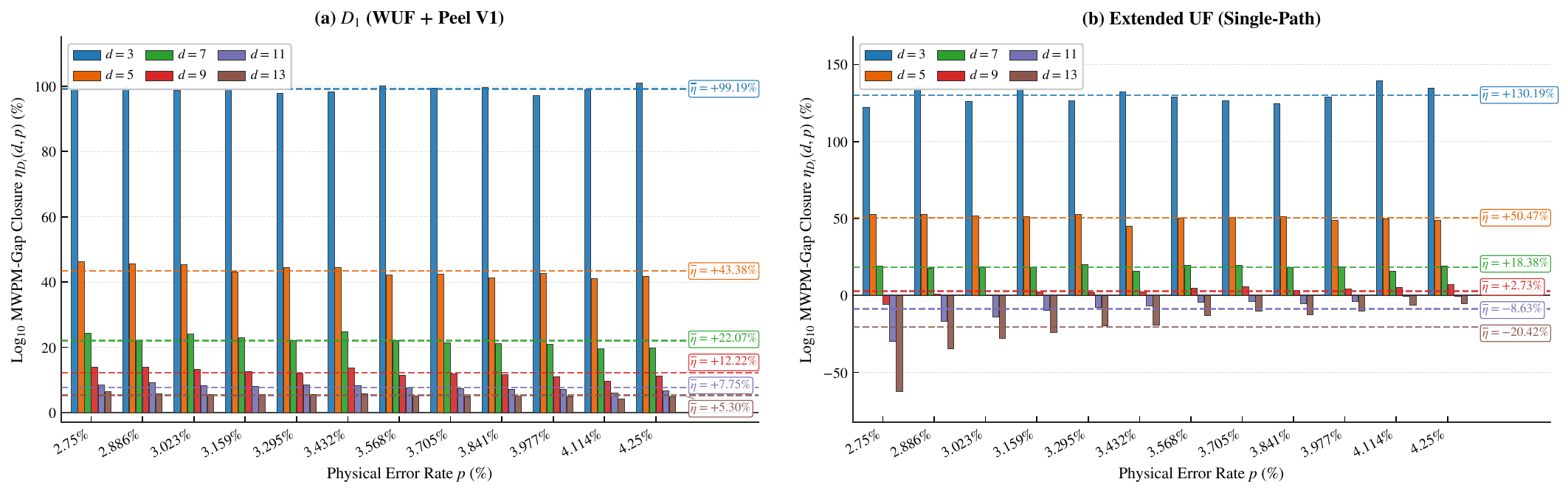}\\[1ex]
    \includegraphics[width=0.96\textwidth]{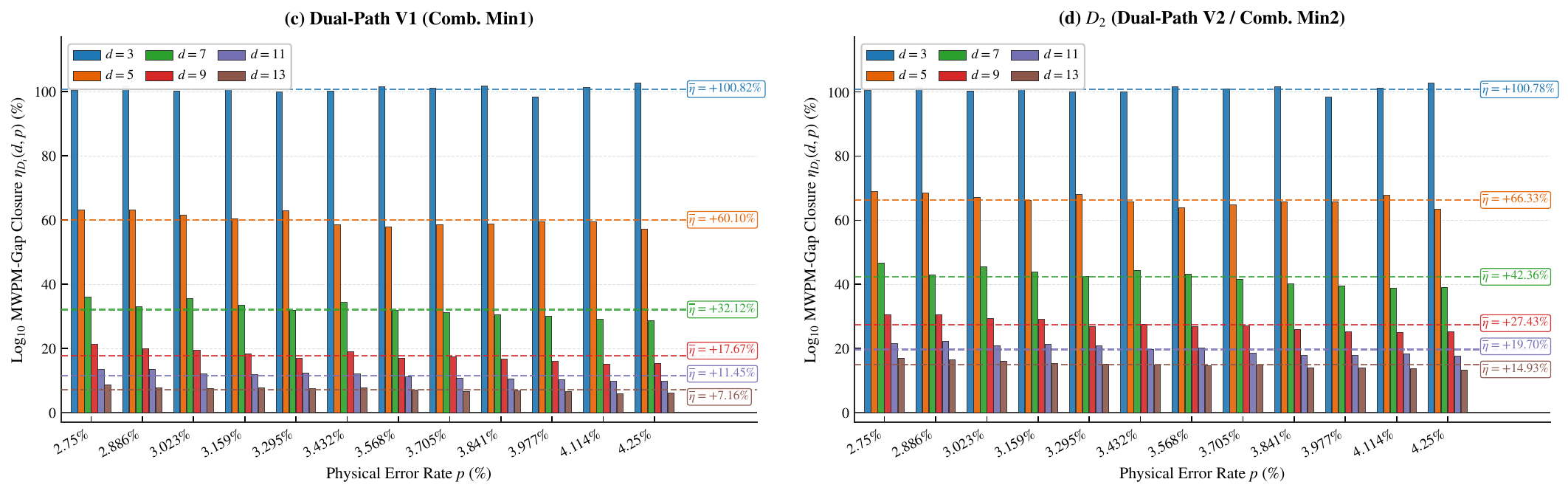}
    \caption{Logarithmic MWPM-gap closure $\eta_{D_i}(d, p)$ (\%) under near-threshold phenomenological noise ($p \in [2.75\%, 4.25\%]$, $M = 10^6$ shots per point); formatting follows Fig.~\ref{fig:circuit_relative_bars}.}
    \label{fig:phenom_relative_bars}
\end{figure*}
\clearpage
Table~\ref{tab:phenom_summary} and Figs.~\ref{fig:phenom_threshold_grid}--\ref{fig:phenom_relative_bars} summarize the near-threshold phenomenological results. Closely mirroring our circuit-level findings in Section~\ref{subsec:results_circuit}:
\begin{enumerate}
    \item \textbf{Positive Sub-Threshold Gap Closure from $D_1$:} Resolving boundary-sink ambiguity on spanning clusters yields strictly positive logarithmic gap closure across all distances and all 12 swept error probabilities (from $+99.19\%$ mean closure at $d=3$ to $+5.30\%$ at $d=13$, Table~\ref{tab:phenom_summary}(b) and Fig.~\ref{fig:phenom_relative_bars}(a)). As in the circuit-level regime (Section~\ref{subsec:results_circuit}), although stronger error suppression at smaller distances shifts the multi-line crossover point by $\approx 0.6\%$ relative to baseline WUF ($p_{\mathrm{th}} = 3.5509\%$ vs.\ $3.5724\%$, Table~\ref{tab:phenom_summary}(a)), $D_1$ maintains $\mathrm{LER}_{D_1}(d,p) < \mathrm{LER}_{\mathrm{WUF}}(d,p)$ ($\eta_{D_1}(d,p) > 0\%$) at every $(d,p)$ pair, including all above-threshold points up to $p = 4.25\%$.
    \item \textbf{Bliss-Point Transition in Single-Path Extended UF:} Unconditional secondary expansion (\textbf{Extended UF}) strongly suppresses errors at smaller code distances ($d \le 7$), but transitions to over-merging at larger distances near threshold (reaching $\overline{\eta} = -20.42\%$ at $d=13$ and lowering the threshold to $3.4700\%$, Table~\ref{tab:phenom_summary} and Fig.~\ref{fig:phenom_relative_bars}(b)).
    \item \textbf{Comparable Threshold and Superior Accuracy of $D_2$:} Dual-path selection in $D_2$ completely eliminates high-distance degradation and maintains a comparable finite-size threshold estimate to baseline WUF ($p_{\mathrm{th}} = 3.5657\%$ vs.\ $3.5724\%$, with overlapping pairwise crossing ranges $[3.5103\%, 3.6734\%]$ vs.\ $[3.5228\%, 3.6566\%]$, Table~\ref{tab:phenom_summary}(a)) while achieving $\overline{\eta}_{D_2}(13) = +14.93\%$---more than doubling Dual-Path V1 ($+7.16\%$) and nearly tripling $D_1$ ($+5.30\%$). At the lowest error rate in the near-threshold sweep and largest distance ($d=13, p=2.75\%$, Fig.~\ref{fig:phenom_relative_bars}(d)), $D_2$ closes $\eta_{D_2} = +17.02\%$ of the logarithmic gap to MWPM (reducing logical failures across $10^6$ shots from $17,558$ in baseline WUF to $16,043$ in $D_2$, toward MWPM's $10,332$), outperforming Dual-Path V1 ($\eta = +8.64\%$, $16,772$ failures) and $D_1$ ($\eta = +6.41\%$, $16,971$ failures), whereas single-path Extended UF degrades to $24,433$ failures ($\eta = -62.31\%$).
\end{enumerate}

\FloatBarrier

\subsection{Deep Sub-Threshold Phenomenological Error Suppression}
\label{app:phenom_sub_pth}

To evaluate decoder accuracy deep below the phenomenological threshold ($p \ll p_{\mathrm{th}} \approx 3.57\%$), we perform a high-statistics Monte Carlo sweep with $M = 10^8$ shots per $(d, p)$ pair across 5 linearly spaced physical error probabilities $p \in [0.85\%, 1.25\%]$. Sampling $10^8$ shots per point ensures statistically reliable failure counts even under strong error suppression at $(d=13, p=0.85\%)$, where MWPM accumulates $154$ logical failures, bounding the relative $95\%$ Wilson confidence interval half-width below $20\%$ ($\pm 15.84\%$ for MWPM and $\pm 13.59\%$ for $D_2$ at $d=13, p=0.85\%$, and below $10\%$ across the vast majority of grid points).

\begin{table*}[!htb]
\centering
\caption{Mean logarithmic MWPM-gap closure $\overline{\eta}_{D_i}(d)$ (\%) under deep sub-threshold phenomenological noise ($p \in [0.85\%, 1.25\%]$, $M = 10^8$ shots per point); conventions match Table~\ref{tab:circuit_summary}(b).}
\label{tab:phenom_sub_pth_summary}
\small
\renewcommand{\arraystretch}{1.15}
\setlength{\tabcolsep}{4.2pt}
\resizebox{\textwidth}{!}{%
\begin{tabular}{lcccc}
\toprule
\textbf{Code Distance} & \textbf{$D_1$ (WUF + Peel V1)} & \textbf{Extended UF (Single-Path)} & \textbf{Dual-Path V1 (Comb.\ Min1)} & \textbf{$D_2$ (Dual-Path V2 / Comb.\ Min2)} \\
\midrule
$d=3$  & $+99.57$ & $+111.57$ & $+100.16$ & $\mathbf{+100.16}$ \\
$d=5$  & $+54.11$ & $+54.26$  & $+67.69$  & $\mathbf{+70.17}$  \\
$d=7$  & $+36.34$ & $-28.28$  & $+50.19$  & $\mathbf{+56.66}$  \\
$d=9$  & $+25.40$ & $-191.09$ & $+36.62$  & $\mathbf{+45.28}$  \\
$d=11$ & $+18.18$ & $-439.11$ & $+27.89$  & $\mathbf{+37.66}$  \\
$d=13$ & $+14.02$ & $-719.01$ & $+19.26$  & $\mathbf{+27.16}$  \\
\bottomrule
\end{tabular}%
}
\end{table*}

\begin{figure*}[!htb]
    \centering
    \includegraphics[width=0.96\textwidth]{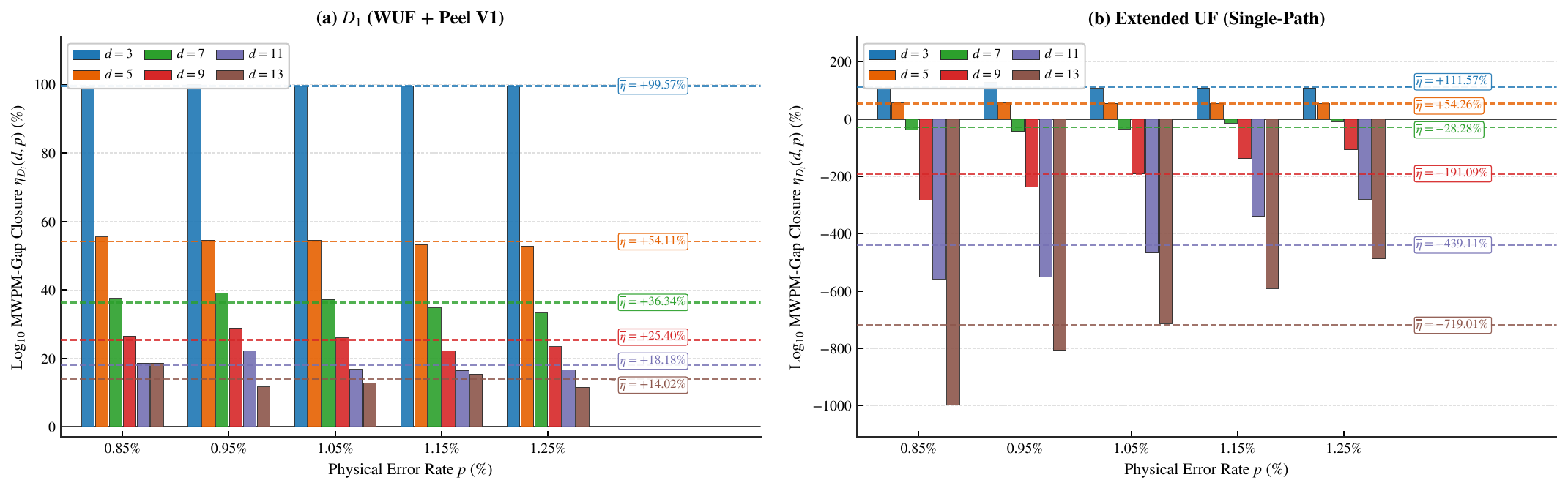}\\[1ex]
    \includegraphics[width=0.96\textwidth]{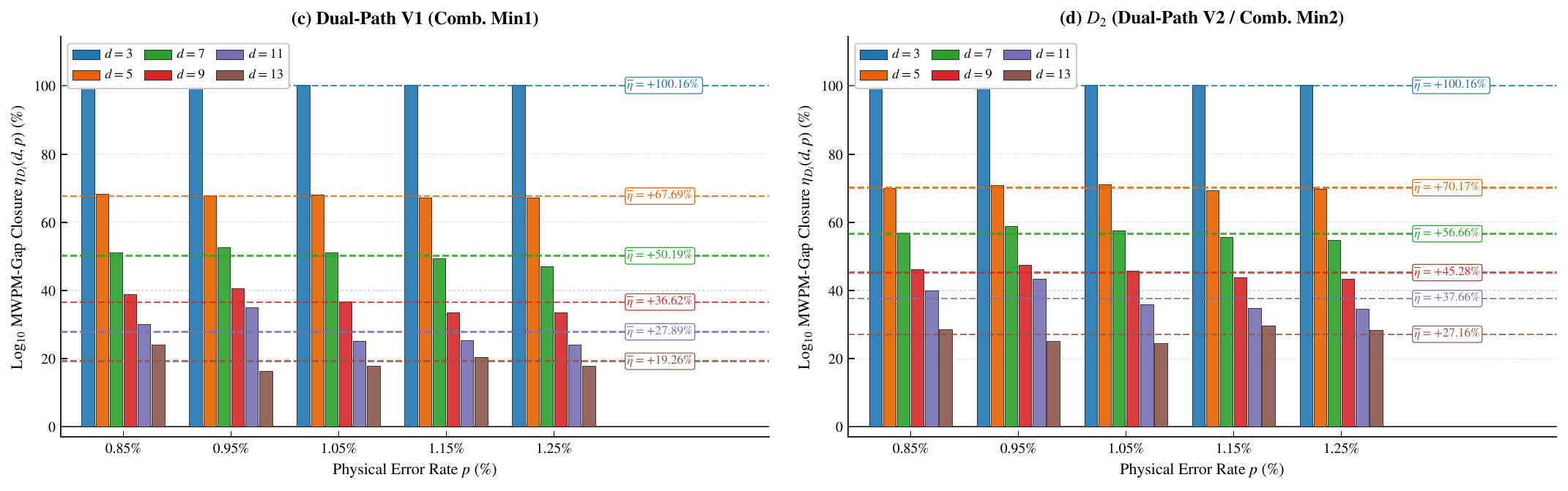}
    \caption{Logarithmic MWPM-gap closure $\eta_{D_i}(d, p)$ (\%) under deep sub-threshold phenomenological noise ($p \in [0.85\%, 1.25\%]$, $M = 10^8$ shots per point); formatting follows Fig.~\ref{fig:circuit_relative_bars}.}
    \label{fig:phenom_sub_pth_bars}
\end{figure*}

\vspace{-1mm}
As shown in Table~\ref{tab:phenom_sub_pth_summary} and Fig.~\ref{fig:phenom_sub_pth_bars}, operating deep below the phenomenological threshold substantially amplifies the performance gains of all proposed decoders ($D_1$, Dual-Path V1, and $D_2$) relative to the near-threshold regime (Table~\ref{tab:phenom_summary}):
\begin{enumerate}
    \item \textbf{Enhanced Sub-Threshold Gap Closure:} Consistent with Section~\ref{subsec:results_circuit_sub_pth}, operating deep below the phenomenological threshold leaves very few defects across the regular degree-6 cubic lattice (without diagonal hook-error clusters), so comparing minimum-weight spanning-tree chains in $D_2$ (and multi-root peeling in $D_1$) substantially increases the likelihood of selecting a minimum-weight chain close to exact MWPM---even though unconditional Extended~UF still over-merges severely ($-719.01\%$ at $d=13$). Across this sweep, $D_2$'s mean $d=13$ closure rises to $+27.16\%$ (nearly double its near-threshold value of $+14.93\%$ and more than double deep sub-threshold circuit-level noise), while $D_1$ improves from $+5.30\%$ to $+14.02\%$ (Table~\ref{tab:phenom_sub_pth_summary}, Fig.~\ref{fig:phenom_sub_pth_bars}).
    \item \textbf{Percolation Immunity of $D_2$ vs.\ Single-Path Extended UF:} While single-path \textbf{Extended UF} achieves strong error suppression at $d \in \{3, 5\}$, it degrades severely for $d \ge 7$, dropping to $\overline{\eta} = -719.01\%$ at $d=13$ (Table~\ref{tab:phenom_sub_pth_summary}, Fig.~\ref{fig:phenom_sub_pth_bars}(b)). By contrast, $D_2$'s dual-path minimum-weight selection dynamically filters out over-grown instances on a per-shot basis, achieving $\overline{\eta}_{D_2}(13) = +27.16\%$ across the sweep and peaking at $\eta_{D_2} = +29.69\%$ at $p=1.15\%$ (Fig.~\ref{fig:phenom_sub_pth_bars}(d)).
\end{enumerate}
\vspace{-1 mm}
\paragraph{Deep Sub-Threshold Validation at $(d=13, p=0.85\%)$}
At the lowest phenomenological error rate and largest code distance ($d = 13, p = 0.85\%$, Fig.~\ref{fig:phenom_sub_pth_bars}(d)), $D_2$ closes $\mathbf{\eta_{D_2}(13, 0.85\%) = +28.46\%}$ of the logarithmic LER gap to MWPM: out of $10^8$ shots, logical failures decrease from $236$ in baseline WUF to $209$ in $D_2$ (toward MWPM's $154$ failures), outperforming both Dual-Path V1 ($\eta = +24.02\%$, $213$ failures) and $D_1$ ($\eta = +18.59\%$, $218$ failures), whereas single-path Extended UF degrades to $16,629$ failures ($\eta = -996.79\%$).

\FloatBarrier

% ============================================================================
% APPENDIX SUBSECTION A.3: PHENOMENOLOGICAL RUNTIME SCALING
% ============================================================================
\subsection{Empirical Peeling Runtime Under Phenomenological Noise}
\label{app:phenom_runtime}

To verify how graph degree affects peeling-workload scaling in the absence of circuit-level hook errors, we repeat the $M = 10^7$ tail analysis (following Section~\ref{subsec:runtime_analysis}) across both the near-threshold ($p \in [2.75\%, 4.25\%]$) and deep sub-threshold ($p \in [0.85\%, 1.25\%]$) phenomenological sweeps.
\vspace{-2mm}
\subsubsection{Near-Threshold Phenomenological Peeling Workload Scaling}
\label{app:phenom_runtime_near_pth}

\begin{figure*}[!htb]
    \centering
    \includegraphics[width=0.80\textwidth]{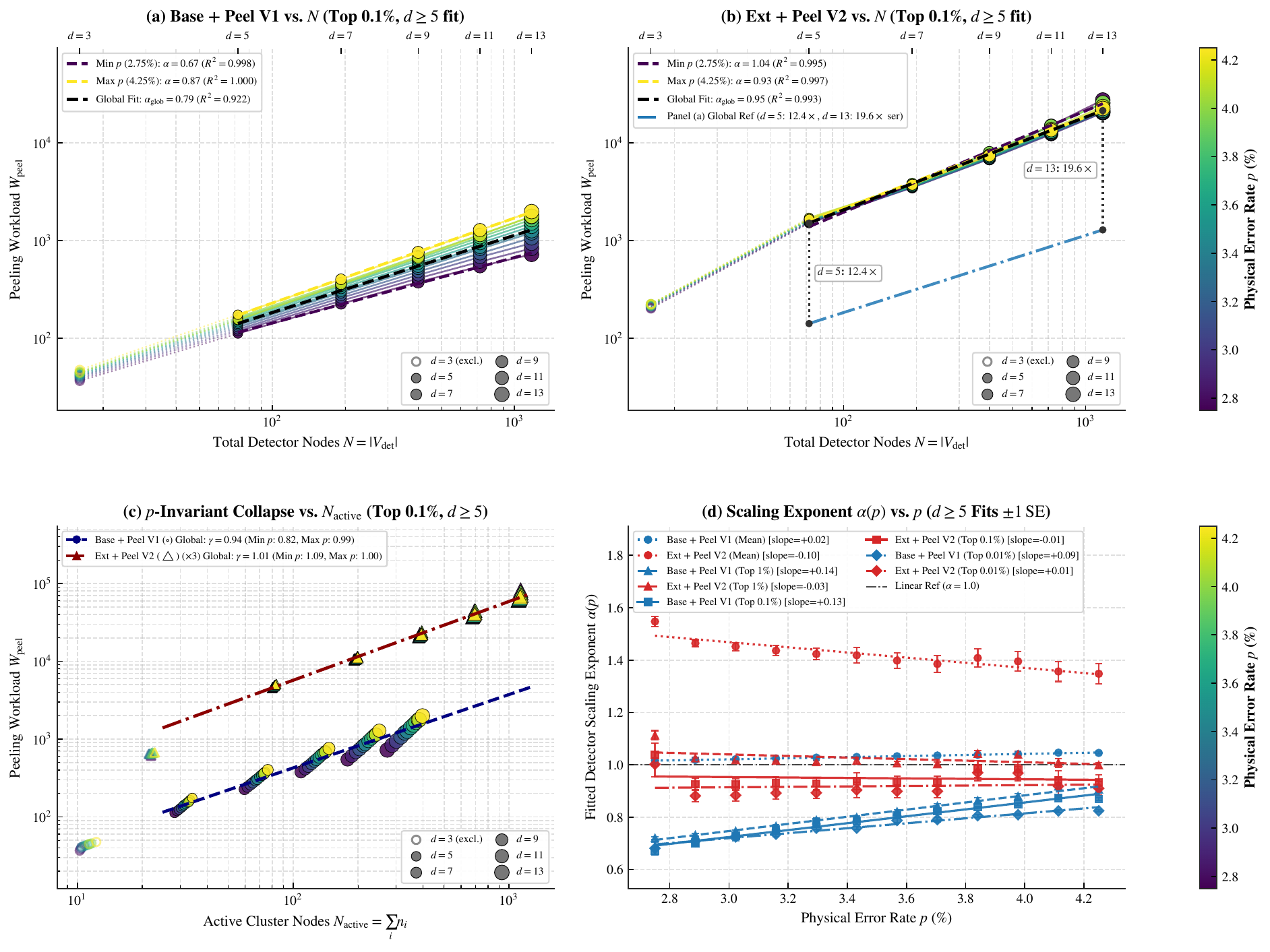}
    \vspace{-1.5mm}
    \caption{Near-threshold phenomenological peeling workload scaling; layout and fitting conventions match Fig.~\ref{fig:runtime_scaling_main}, with full five-tier exponents in Table~\ref{tab:pheno_runtime_scaling_near_pth}.}
    \label{fig:pheno_runtime_near_pth}
\end{figure*}

Figure~\ref{fig:pheno_runtime_near_pth} and Table~\ref{tab:pheno_runtime_scaling_near_pth} confirm the same finite-size scaling structure observed under circuit-level noise, with a lower relative extended-branch multiplier:
\begin{itemize}[itemsep=1pt, topsep=2pt]
    \item \textbf{Near-Linear Tail Scaling and Regime-Dependent Multiplier:} In the $P_{99.9}$ tail, $D_1$ scales sub-linearly ($\alpha_{\mathrm{glob}} = 0.79$) while the extended branch scales near-linearly ($\alpha_{\mathrm{glob}} = 0.95$) with negligible $p$-drift across extreme tails [Fig.~\ref{fig:pheno_runtime_near_pth}(a), (b), (d); Table~\ref{tab:pheno_runtime_scaling_near_pth}]. Although the extended-branch workload at $d=13$ is comparable in magnitude to near-threshold circuit-level noise [Fig.~\ref{fig:pheno_runtime_near_pth}(b) vs.\ Fig.~\ref{fig:runtime_scaling_main}(b)], the higher defect density near the phenomenological threshold ($p \approx 3.5\%$ vs.\ $0.7\%$) raises baseline $D_1$ peeling work, reducing the $p$-averaged extended-branch serial multiplier relative to $D_1$ to $12.4\times$ ($d=5$) and $19.6\times$ ($d=13$).
    \item \textbf{Active-Volume Collapse:} All 12 curves collapse tightly against $N_{\mathrm{active}}$ [Fig.~\ref{fig:pheno_runtime_near_pth}(c), Table~\ref{tab:pheno_runtime_scaling_near_pth}], indicating approximately linear active-volume scaling in the extreme tails ($\gamma_{\mathrm{glob}} = 0.943$ for $D_1$; $1.013$ for the extended branch) over $d \in [5, 13]$.
\end{itemize}

\begin{table*}[!htb]
    \centering
    \caption{Near-threshold phenomenological peeling workload scaling exponents; conventions match Table~\ref{tab:empirical_runtime_scaling}.}
    \label{tab:pheno_runtime_scaling_near_pth}
    \small
    \renewcommand{\arraystretch}{1.05}
    \setlength{\tabcolsep}{4.2pt}
    \resizebox{\textwidth}{!}{%
    \begin{tabular}{l c c cc cc ccc ccc}
    \toprule
    & & & \multicolumn{4}{c}{\textbf{Scaling vs.\ Total Detectors ($N = |V_{\mathrm{det}}|$, $d \ge 5$)}} & \multicolumn{6}{c}{\textbf{Empirical Collapse vs.\ Active Nodes ($N_{\mathrm{active}}$, $d \ge 5$)}} \\
    \cmidrule(lr){4-7} \cmidrule(lr){8-13}
    & & \textbf{Shots/$(d,p)$} & \multicolumn{2}{c}{\textbf{Base + Peel V1 ($D_1$)}} & \multicolumn{2}{c}{\textbf{Ext + Peel V2 ($W_{\mathrm{peel}}^{\mathrm{Ext}}$)}} & \multicolumn{3}{c}{\textbf{Base + Peel V1 ($D_1$)}} & \multicolumn{3}{c}{\textbf{Ext + Peel V2 ($W_{\mathrm{peel}}^{\mathrm{Ext}}$)}} \\
    \cmidrule(lr){4-5} \cmidrule(lr){6-7} \cmidrule(lr){8-10} \cmidrule(lr){11-13}
    \textbf{Tail Regime} & \textbf{Quantile} & $k = q M$ & $[\alpha_{\min}, \alpha_{\max}]$ & $R^2_{\min}$ & $[\alpha_{\min}, \alpha_{\max}]$ & $R^2_{\min}$ & $\gamma_{\mathrm{glob}}$ & $[\gamma_{\min}, \gamma_{\max}]$ & $R^2_{\mathrm{glob}}$ & $\gamma_{\mathrm{glob}}$ & $[\gamma_{\min}, \gamma_{\max}]$ & $R^2_{\mathrm{glob}}$ \\
    \midrule
    Mean ($100\%$) & Full Dist.   & $10^7$          & $[1.02, 1.05]$ & $1.000$ & $[1.35, 1.55]$ & $0.997$ & $0.994$ & $[0.99, 1.00]$ & $1.000$ & $1.081$ & $[1.07, 1.12]$ & $0.999$ \\
    Top $5.0\%$    & $P_{95}$     & $5 \times 10^5$ & $[0.81, 0.92]$ & $0.999$ & $[1.06, 1.21]$ & $0.999$ & $0.973$ & $[0.94, 1.01]$ & $0.984$ & $1.117$ & $[1.09, 1.19]$ & $0.998$ \\
    Top $1.0\%$    & $P_{99}$     & $10^5$          & $[0.72, 0.92]$ & $0.999$ & $[1.00, 1.11]$ & $0.999$ & $0.916$ & $[0.82, 1.00]$ & $0.918$ & $1.070$ & $[1.05, 1.14]$ & $0.998$ \\
    \textbf{Top $\mathbf{0.1\%}$} & $\mathbf{P_{99.9}}$ & $\mathbf{10^4}$ & $\mathbf{[0.67, 0.87]}$ & $\mathbf{0.998}$ & $\mathbf{[0.92, 1.04]}$ & $\mathbf{0.995}$ & $\mathbf{0.943}$ & $\mathbf{[0.82, 0.99]}$ & $\mathbf{0.969}$ & $\mathbf{1.013}$ & $\mathbf{[0.99, 1.09]}$ & $\mathbf{0.996}$ \\
    \textit{Top $0.1\%$ ($d \ge 3$)} & \textit{$P_{99.9}$} & \textit{$10^4$} & \textit{$([0.70, 0.87])$} & \textit{$(0.998)$} & \textit{$([1.04, 1.11])$} & \textit{$(0.992)$} & \textit{$(0.985)$} & \textit{$([0.91, 1.06])$} & \textit{$(0.997)$} & \textit{$(1.152)$} & \textit{$([1.13, 1.21])$} & \textit{$(0.989)$} \\
    Top $0.01\%$   & $P_{99.99}$  & $10^3$          & $[0.68, 0.82]$ & $0.996$ & $[0.88, 1.00]$ & $0.994$ & $0.951$ & $[0.87, 0.98]$ & $0.984$ & $1.005$ & $[0.97, 1.08]$ & $0.995$ \\
    \bottomrule
    \end{tabular}%
    }
\end{table*}
\FloatBarrier

\subsubsection{Deep Sub-Threshold Phenomenological Peeling Workload Scaling}
\label{app:phenom_runtime_sub_pth}

\begin{figure*}[!htb]
    \centering
    \includegraphics[width=0.80\textwidth]{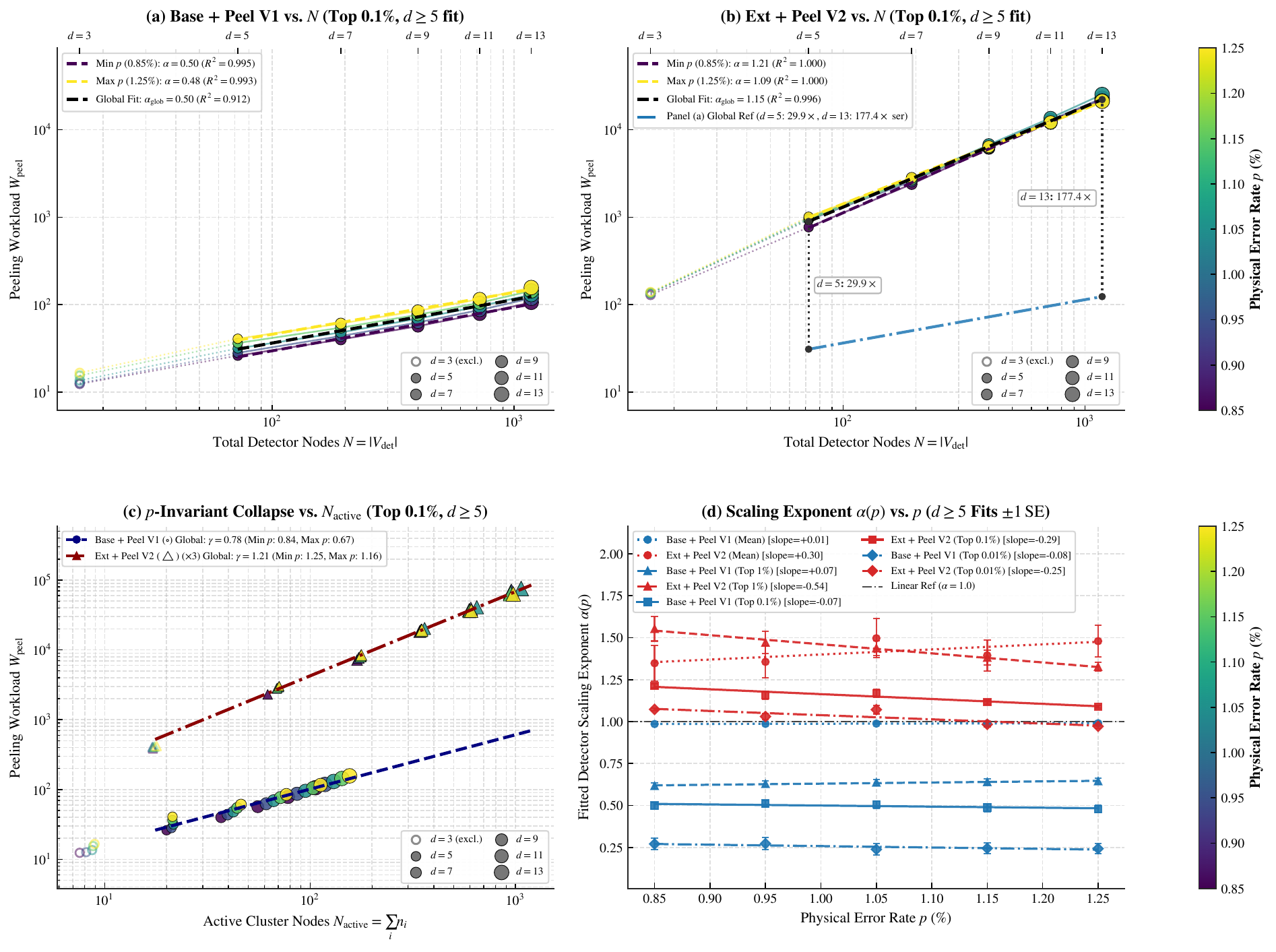}
    \vspace{-1.5mm}
    \caption{Deep sub-threshold phenomenological peeling workload scaling; layout and fitting conventions match Fig.~\ref{fig:runtime_scaling_main}, with full five-tier exponents in Table~\ref{tab:pheno_runtime_scaling_sub_pth}.}
    \label{fig:pheno_runtime_sub_pth}
\end{figure*}

Figure~\ref{fig:pheno_runtime_sub_pth} and Table~\ref{tab:pheno_runtime_scaling_sub_pth} show the corresponding deep sub-threshold behavior:
\begin{itemize}[itemsep=1pt, topsep=2pt]
    \item \textbf{Pre-Asymptotic Sub-Linear Tail Slope for $D_1$:} While $D_1$'s unconditional Mean remains strictly linear ($\alpha(p) = 0.99$, Table~\ref{tab:pheno_runtime_scaling_sub_pth}), sparse deep sub-threshold syndromes confine tail boundary bridging almost exclusively to $d=5$, flattening the $P_{99.9}$ detector slope to $\alpha_{\mathrm{glob}} = 0.50$ (and $\gamma_{\mathrm{glob}} = 0.779$ vs.\ $N_{\mathrm{active}}$) with minimal $p$-dependence ($\mathrm{slope} \in [-0.08, +0.07]$, Fig.~\ref{fig:pheno_runtime_sub_pth}).
    \item \textbf{Extended-Branch Scaling and Low-$p$ Multiplier Growth:} Over $d \in [5, 13]$, the extended branch maintains near-linear $P_{99.9}$ scaling ($\alpha_{\mathrm{glob}} = 1.15$, tapering to $[0.97, 1.07]$ at $P_{99.99}$) and active-volume collapse ($\gamma_{\mathrm{glob}} = 1.207$) closely matching deep sub-threshold circuit-level noise [Fig.~\ref{fig:pheno_runtime_sub_pth}(b)--(c), Table~\ref{tab:pheno_runtime_scaling_sub_pth}], while small baseline clusters push the unoptimized extended-branch serial multiplier relative to $D_1$ to $29.9\times$ ($d=5$) and $177.4\times$ ($d=13$).
\end{itemize}

\begin{table*}[!htb]
    \centering
    \caption{Deep sub-threshold phenomenological peeling workload scaling exponents; conventions match Table~\ref{tab:empirical_runtime_scaling}.}
    \label{tab:pheno_runtime_scaling_sub_pth}
    \small
    \renewcommand{\arraystretch}{1.05}
    \setlength{\tabcolsep}{4.2pt}
    \resizebox{\textwidth}{!}{%
    \begin{tabular}{l c c cc cc ccc ccc}
    \toprule
    & & & \multicolumn{4}{c}{\textbf{Scaling vs.\ Total Detectors ($N = |V_{\mathrm{det}}|$, $d \ge 5$)}} & \multicolumn{6}{c}{\textbf{Empirical Collapse vs.\ Active Nodes ($N_{\mathrm{active}}$, $d \ge 5$)}} \\
    \cmidrule(lr){4-7} \cmidrule(lr){8-13}
    & & \textbf{Shots/$(d,p)$} & \multicolumn{2}{c}{\textbf{Base + Peel V1 ($D_1$)}} & \multicolumn{2}{c}{\textbf{Ext + Peel V2 ($W_{\mathrm{peel}}^{\mathrm{Ext}}$)}} & \multicolumn{3}{c}{\textbf{Base + Peel V1 ($D_1$)}} & \multicolumn{3}{c}{\textbf{Ext + Peel V2 ($W_{\mathrm{peel}}^{\mathrm{Ext}}$)}} \\
    \cmidrule(lr){4-5} \cmidrule(lr){6-7} \cmidrule(lr){8-10} \cmidrule(lr){11-13}
    \textbf{Tail Regime} & \textbf{Quantile} & $k = q M$ & $[\alpha_{\min}, \alpha_{\max}]$ & $R^2_{\min}$ & $[\alpha_{\min}, \alpha_{\max}]$ & $R^2_{\min}$ & $\gamma_{\mathrm{glob}}$ & $[\gamma_{\min}, \gamma_{\max}]$ & $R^2_{\mathrm{glob}}$ & $\gamma_{\mathrm{glob}}$ & $[\gamma_{\min}, \gamma_{\max}]$ & $R^2_{\mathrm{glob}}$ \\
    \midrule
    Mean ($100\%$) & Full Dist.   & $10^7$          & $[0.99, 0.99]$ & $1.000$ & $[1.35, 1.50]$ & $0.982$ & $0.999$ & $[1.00, 1.00]$ & $1.000$ & $1.193$ & $[1.17, 1.22]$ & $0.998$ \\
    Top $5.0\%$    & $P_{95}$     & $5 \times 10^5$ & $[0.69, 0.72]$ & $0.998$ & $[1.57, 1.68]$ & $0.980$ & $0.991$ & $[0.98, 0.99]$ & $1.000$ & $1.288$ & $[1.26, 1.31]$ & $0.998$ \\
    Top $1.0\%$    & $P_{99}$     & $10^5$          & $[0.62, 0.64]$ & $0.997$ & $[1.33, 1.55]$ & $0.994$ & $0.964$ & $[0.94, 0.97]$ & $0.999$ & $1.301$ & $[1.27, 1.31]$ & $0.997$ \\
    \textbf{Top $\mathbf{0.1\%}$} & $\mathbf{P_{99.9}}$ & $\mathbf{10^4}$ & $\mathbf{[0.48, 0.51]}$ & $\mathbf{0.993}$ & $\mathbf{[1.09, 1.21]}$ & $\mathbf{0.999}$ & $\mathbf{0.779}$ & $\mathbf{[0.67, 0.84]}$ & $\mathbf{0.963}$ & $\mathbf{1.207}$ & $\mathbf{[1.16, 1.25]}$ & $\mathbf{0.999}$ \\
    \textit{Top $0.1\%$ ($d \ge 3$)} & \textit{$P_{99.9}$} & \textit{$10^4$} & \textit{$([0.49, 0.51])$} & \textit{$(0.996)$} & \textit{$([1.15, 1.20])$} & \textit{$(0.998)$} & \textit{$(0.794)$} & \textit{$([0.75, 0.82])$} & \textit{$(0.984)$} & \textit{$(1.258)$} & \textit{$([1.24, 1.27])$} & \textit{$(0.998)$} \\
    Top $0.01\%$   & $P_{99.99}$  & $10^3$          & $[0.24, 0.27]$ & $0.942$ & $[0.97, 1.07]$ & $0.998$ & $0.368$ & $[0.31, 0.39]$ & $0.655$ & $1.111$ & $[1.06, 1.16]$ & $0.998$ \\
    \bottomrule
    \end{tabular}%
    }
\end{table*}

% ============================================================================
% REFERENCES
% ============================================================================
\FloatBarrier

\end{document}